\pdfoutput=1
\documentclass[11pt, a4paper]{article}

\usepackage[utf8]{inputenc}
\usepackage[T1]{fontenc}
\usepackage{amsmath}
\usepackage{amssymb}
\usepackage{graphicx}
\usepackage{booktabs}
\usepackage{longtable}
\usepackage{adjustbox}
\usepackage[margin=2.3cm]{geometry}
\usepackage{hyperref}
\usepackage{xurl}  %
\usepackage{setspace}
\usepackage{parskip}
\usepackage{caption}
\usepackage{subcaption}
\usepackage[sort&compress,numbers]{natbib}
\usepackage{xcolor}
\usepackage{array}
\usepackage{tabularx}
\usepackage{placeins}
\usepackage[acronym]{glossaries}

\makeglossaries
\glsdisablehyper

\newacronym{dsm}{DSM}{demand-side management}

\hypersetup{
    colorlinks = true,
    linkcolor  = blue!60!black,
    citecolor  = blue!60!black,
    urlcolor   = blue!60!black,
}


\newcommand{\affil}[1]{\textsuperscript{#1}}
\newcommand{\code}[1]{\nolinkurl{#1}}

\expandafter\def\expandafter\UrlBreaks\expandafter{\UrlBreaks\do\_}

\begin{document}

\begin{center}
{\Large\bfseries
Activity-Associated Appliance-Load Profiles of European Households from
Time-Use Surveys: Multi-Level Clustering, Drivers and Robustness
\par}
\vspace{12pt}
{\large Samuele Lo Piano\affil{1,2}\par}
\vspace{6pt}
{\small
\affil{1}Faculty of Management and Economics, Gdansk University of Technology, Poland\\
\affil{2}Barcelona School of Management, Universitat Pompeu Fabra, Catalonia\par}
\vspace{6pt}
{\small Corresponding author: samuele.lo.piano@pg.edu.pl\quad ORCID: \href{https://orcid.org/0000-0002-2625-483X}{0000-0002-2625-483X}\par}
\end{center}
{\let\thefootnote\relax\footnotetext{Preprint submitted to Energy and Buildings, 9 December 2026.}}

\begin{abstract}
\noindent
Knowing when households use electricity, and which everyday activities set
that timing, matters for grid planning and \acrfull{dsm}.
This study reconstructs 191{,}740 household-day profiles of the
activity-associated appliance load at 10-minute resolution from the at-home
activities of all diarists in the Harmonised European Time-Use Survey (HETUS)
for 15 countries.
A global uncertainty and sensitivity analysis propagates 21 modelling choices
through 4{,}096 runs of the pipeline, which decide which results hold.
Clustered on power alone, the profiles differ above all in when demand peaks.
A flat, low-demand archetype holds a third to three quarters of
household-days, and peak times spread widely within every archetype in every
run.
Estonia, the Netherlands, Norway and the United Kingdom peak later than the
other countries.
On non-working days the sample-coincident peak, the maximum of the mean
profile, rises in most countries, by an amount set mainly by lighting, which
lies outside the activity-associated load.
Sociodemographic characteristics are weak to moderate proxies for the
profiles.
The number of adults is their strongest correlate where several members kept
a diary and negligible where only one did, an effect of adding up the
diarists' activities, and single-diarist profiles hold half to three quarters
of the energy of the others, a design effect that HETUS-based models must
correct for.
With lighting and a base load added, the reconstructed hourly shapes of
Belgium and France correlate at about 0.9 with their standard load profiles
and place the evening peak within two hours in every run.
\end{abstract}


\section{Introduction}
\label{sec:intro}
\glsreset{dsm}

The decarbonisation of the European energy system requires a detailed
understanding of when and how households consume electricity.
Residential demand is the sum of individual appliance-use events, which are in
turn driven by the daily activity schedules of the occupants.
Smart-meter studies offer high temporal resolution, but they are confined to
the countries and periods covered by particular deployments and carry
demographic information only where a linked survey exists
\citep{Haben2016,McLoughlin2015}.
A meter records the load rather than the activities that produce it, whereas
demand-side measures act on those activities, and changes in daily routines,
such as more work from home, alter demand through them.
Bottom-up models \citep{Swan2009,Kavgic2010}, and in particular those built
from time-use diaries \citep{Torriti2014}, address this by reconstructing
demand from what people do, at the cost of requiring a validated mapping from
activities to appliances.

Time-use surveys have informed energy demand research for precisely this
reason, since they record what household members are doing rather than how
much electricity a meter registers.
Wid{\'e}n and W{\"a}ckelg{\aa}rd \citep{Widen2010} and Richardson et al.\
\citep{Richardson2010} used national time-use data to build stochastic models
of occupancy and appliance use for Sweden and the United Kingdom, and showed
that profiles derived from activities reproduce the shape of measured
household load curves well.
Stokes \citep{Stokes2005} built a fine-grained end-use load model for the
analysis of low-voltage networks, Muratori et al.\ \citep{Muratori2013} used
the American Time Use Survey to simulate residential power demand at high
resolution, and Torriti \citep{Torriti2014,Torriti2016} reviewed the use of
time-use models for residential demand and demand response.
More recently, Satre-Meloy et al.\ \citep{SatreMeloy2020} clustered the
evening load profiles of households in the United Kingdom and found that meal-related activities
recorded by the occupants were the best predictors of when a household's
demand peaked.
Common to these studies is the view that the activity, rather than the meter
reading, is the natural unit of analysis.
A television left on, a kettle switched on or a washing machine running are
decisions embedded in a daily schedule, and that schedule is shaped by work,
care responsibilities and culture.
This activity-centred perspective is what connects electricity demand to the
sociodemographic drivers examined in this paper, and it is the lineage on
which the analysis builds.

The Harmonised European Time-Use Survey (HETUS) is well suited to extending
this approach across countries.
It records the primary and secondary activity of each diarist at 10-minute
intervals over a full day, with a coding scheme common to all participating
countries \citep{Eurostat2009}.
Torriti used HETUS diaries to compare the occupancy of single-person
households across 15 European countries and to derive demand curves for
television viewing \citep{Torriti2012}.
These studies stop at occupancy, at a single activity or at a single country.
To our knowledge, no study has reconstructed household-level electricity
profiles from all the diarists of each household across multiple countries,
nor established how far the resulting profiles are explained by the timing of
activities, by day type, by sociodemographic composition and by the design of
the survey itself, or how far they depend on the choices that the
reconstruction requires.

This paper makes four contributions.
First, it reconstructs household-level profiles of the activity-associated
appliance load, the part of household electricity demand that follows the
activities recorded in the diaries, at 10-minute resolution for 191{,}740
household-days in 15 countries.
The profiles combine all diarists of each household, with explicit rules for
coinciding activities and shared appliances whose central assumption is
checked against the diaries themselves.
Second, it clusters the profiles on their power values alone, so that their
associations with sociodemographic variables are measured rather than built
into the clusters, and it characterises the timing of their peaks with
circular statistics.
Third, it compares the reconstructed profiles with the measured standard load
profiles of Belgium and France.
Fourth, it propagates 21 modelling choices, from the power of each appliance
class to the treatment of shared appliances, the survey weights, the number of
clusters and the loads outside the activity-associated one, through the
whole pipeline in a global uncertainty and sensitivity analysis.
The uncertainty analysis gives the range that each result takes over these
choices, and the sensitivity analysis the choices that drive it.
Together, these steps establish which features of the profiles can inform
\gls{dsm} and network studies and which depend on choices that the diaries do
not fix.

The remainder of the paper is organised as follows.
Section~\ref{sec:data} describes the HETUS data, the reconstruction of
electricity demand from the diaries and the measured profiles used for
comparison.
Section~\ref{sec:methods} presents the clustering pipeline, the statistical
tests and the uncertainty and sensitivity analysis, and
Section~\ref{sec:results} reports the
results at the global, day-type and country levels, the associations with
background variables and the robustness of the results.
Section~\ref{sec:discussion} interprets the findings and discusses their
limitations, and Section~\ref{sec:conclusion} concludes.

\section{Data}
\label{sec:data}

Reconstructing electricity demand from diaries requires knowing how the
diaries were collected, which background variables accompany them and how a
recorded activity is turned into a power value.
This section treats these in turn, and ends with an empirical check of how
often members of the same household do the same thing at the same time.

\subsection{Survey design and sample coverage}
\label{sec:survey}

HETUS is coordinated by Eurostat and carried out by the national statistical
institutes of the participating countries under common methodological
guidelines \citep{Eurostat2009}.
Each national survey combines a household questionnaire (dwelling,
composition, income), an individual questionnaire (sex, age, education,
employment) and a self-completed diary in which one or more household members,
the diarists, record their activities over a full day.
This study uses the HETUS 2010 wave, the most recent for which microdata are
available, and covers 15 countries: Belgium (BE), Estonia (EE), Greece (EL),
Spain (ES), Finland (FI), France (FR), Hungary (HU), Italy (IT), Luxembourg
(LU), the Netherlands (NL), Norway (NO), Poland (PL), Romania (RO), Serbia (RS)
and the United Kingdom (UK).
Two further countries are excluded.
Germany is part of the same release, but its microdata lack usable location
records (\texttt{Wherep}), and every step of the reconstruction depends on
knowing whether an activity took place at home
(Equation~\eqref{eq:aggregation}), so German household-days cannot be used at
any level of the analysis.
Austria recorded its diaries in 15-minute rather than 10-minute slots.
Aligning them with the other countries would require strong assumptions about
when activities start and end within each slot, so Austrian diaries are not
used either.
A third wave, HETUS 2020, follows revised guidelines and keeps a diary of 144
ten-minute slots, but its national surveys have been carried out since 2019,
some of them during the COVID-19 pandemic, and data collection is to conclude
in 2026.
Eurostat has so far published aggregate tables for eleven of its countries,
Austria and Germany among them, and does not expect to release its microdata
before 2027 \citep{EurostatTUS2020,EurostatHETUSMicrodata}.
Table~\ref{tab:hetus_coverage} gives, for each country, the years of
fieldwork, the numbers of diary-day records and households, the number of
diary days per person, the share of the population sampled, the number of
household-days analysed, the share of them with two or more diarists, and
whether the kind of day was asked, which decides how working days are defined
(Section~\ref{sec:multilevel}).

\begin{table}[htbp]
\centering
\small
\caption{Sample coverage of the 15 countries used in this study (HETUS 2010
         wave, scientific use files). Fieldwork years are those of the diary
         dates. Germany, which belongs to the same release, and Austria, whose
         diaries use 15-minute slots, are excluded (see text). Diary days per
         person is the ratio of diary-day records to individuals, and the
         population sampled the ratio of individuals to the population
         \citep[][Annex~1]{Eurostat2020SUF}. Household-days are those
         analysed, after the same-day rule of Section~\ref{sec:aggregation},
         and the share with two or more diarists is computed from counts
         rounded to ten. Where the kind of day (\texttt{DDV7}) was asked, it
         decides the day type of diarists in work or education, and the day of
         the week decides it for the others and in the countries where it was
         not asked (Section~\ref{sec:multilevel}).}
\label{tab:hetus_coverage}
\resizebox{\textwidth}{!}{%
\begin{tabular}{lcccccccc}
\toprule
\textbf{Country} & \textbf{Fieldwork} & \textbf{Diary} & \textbf{Diary days} &
\textbf{Households} & \textbf{Pop. sampled} & \textbf{Household-days} &
\textbf{Two or more} & \textbf{Kind of day} \\
 & \textbf{year(s)} & \textbf{records} & \textbf{per person} & & \textbf{(\%)} &
\textbf{analysed} & \textbf{diarists (\%)} & \textbf{asked} \\
\midrule
BE & 2013/2014 & 11{,}118 & 2.0 &  2{,}744 & 0.051 &  5{,}414 & 67 & Yes \\
EE & 2009/2010 &  9{,}946 & 2.0 &  2{,}425 & 0.387 &  4{,}756 & 66 & Yes \\
EL & 2013/2014 & 14{,}274 & 2.0 &  3{,}371 & 0.066 &  6{,}692 & 71 & Yes \\
ES & 2009/2010 & 19{,}295 & 1.0 &  9{,}541 & 0.041 &  9{,}414 & 68 & No \\
FI & 2009/2010 &  7{,}453 & 2.0 &  1{,}981 & 0.070 &  3{,}710 & 62 & Yes \\
FR & 2009/2010 & 27{,}699 & 1.7 & 10{,}655 & 0.025 & 18{,}359 & 46 & Yes \\
HU & 2009/2010 &  8{,}391 & 1.0 &  8{,}391 & 0.084 &  8{,}342 &  0 & Yes \\
IT & 2008/2009 & 38{,}234 & 1.0 & 17{,}633 & 0.064 & 17{,}377 & 68 & No \\
LU & 2014      &  4{,}162 & 2.0 &    954   & 0.370 &  1{,}836 & 66 & No \\
NL & 2011/2012 & 14{,}035 & 7.0 &  2{,}005 & 0.012 & 13{,}786 &  0 & Yes \\
NO & 2010/2011 &  7{,}882 & 2.0 &  3{,}949 & 0.079 &  7{,}491 &  0 & Yes \\
PL & 2013      & 76{,}657 & 2.0 & 27{,}281 & 0.102 & 53{,}383 & 34 & Yes \\
RO & 2011/2012 & 56{,}514 & 2.0 & 14{,}627 & 0.140 & 29{,}243 & 60 & Yes \\
RS & 2010/2011 &  6{,}835 & 2.0 &  1{,}861 & 0.048 &  3{,}708 & 58 & Yes \\
UK & 2014/2015 & 16{,}078 & 2.0 &  4{,}229 & 0.013 &  8{,}229 & 59 & Yes \\
\midrule
\textbf{Total} & 2008--2015 & \textbf{318{,}573} & & \textbf{111{,}647} & &
\textbf{191{,}740} & 44 & \\
\bottomrule
\end{tabular}}
\end{table}

The scientific use files leave out the diaries of persons without a person
weight, that is, diarists without an individual interview in Finland, France
and the United Kingdom, and children under 15 in Poland
\citep{Eurostat2020SUF}.
They therefore hold slightly fewer records than the documentation lists for
these four countries, and Polish household-days, like Serbian ones, whose
diarists are 15 or over, include no diaries of children aged 10 to 14.

Four features of this sample matter for the results that follow.
Fieldwork was not contemporaneous: it spans 2008 to 2015, so the dataset is
best read as a mosaic of national snapshots rather than as a cross-section of
Europe at one point in time.
Most diarists completed one or two diary days, and Dutch diarists seven, so
household-day records are not all independent draws, which matters when
cluster sizes are interpreted in Section~\ref{sec:results} and is why the
tests of Section~\ref{sec:validation} resample households rather than
household-days.
The share of the population sampled is small everywhere (0.01 to 0.39\%), as
expected of surveys designed for national estimates of time use rather than
for fine combinations of activities and sociodemographic traits, and small
clusters and rare combinations therefore call for caution.
Most consequential for comparisons between countries, the number of household
members who kept a diary differs by design.
In Hungary, the Netherlands and Norway exactly one person per household
completed a diary (one individual per household in the Scientific Use File,
\citealp{Eurostat2020SUF}), and none of the multi-diarist household-days
analysed in Section~\ref{sec:coincidence} comes from these countries.
In the other twelve countries, 34 to 71\% of household-days have two or more
diarists.
For Hungary, the Netherlands and Norway, the reconstructed household profile
is therefore the at-home activity profile of a single member, whatever the
size of the household.
In half of the runs of the uncertainty and sensitivity analysis of
Section~\ref{sec:gsa}, every country is put on this design by counting the
first-listed diarist alone, to separate the effect of diary coverage from that
of behaviour.

\subsection{Diary structure and time discretisation}
\label{sec:diary}

Each diary divides the day into 144 consecutive 10-minute slots.
HETUS diary days run from 04:00 on the diary date to 03:59 on the following
calendar day, so that a night's sleep is not split across two diaries, and the
first slot of every record covers 04:00 to 04:09 \citep{Eurostat2020SUF}.
The household energy series constructed below keep this order: position
$t = 0$ is 04:00, and the clock time of position $t$ is 04:00 plus $10t$
minutes, modulo 24 hours.
All times of day reported in this paper are clock times obtained in this way,
and the profile figures show the diary day from 04:00 to 04:00.

In each slot HETUS records a primary activity (\texttt{Mact}, 108 three-digit
categories, aggregated into 51 two-digit categories in \texttt{Pact}) and, if
the diarist was doing more than one thing at once, a secondary activity
(\texttt{Sactn}, with the same 108 categories, aggregated into 22 in
\texttt{Sact}).
It also records the location or mode of transport (\texttt{Wherep}, 13
categories), which is used here to identify the slots spent at home, and
whether the diarist was alone or with a partner, a child or another person
(\texttt{Alone}, \texttt{Wpartner}, \texttt{Wchild}, \texttt{Wotherh},
\texttt{Wotherp}).
Because this structure, with fixed 10-minute slots, a pair of primary and
secondary activities and a location code, is the same in every country, a
directly comparable electricity profile can be reconstructed for every
household-day with the mapping described in Section~\ref{sec:mapping}.
The background variables of Table~\ref{tab:socio_vars} are attached once to
each household-day and apply to all 144 of its slots.

\subsection{Harmonisation across countries and its limitations}
\label{sec:harmonisation}

The activity classification (the HETUS activity coding list, ACL~2008) and the
diary structure are applied identically in all countries, which is what allows
the data to be pooled.
Several background variables, however, deviate from country to country, as
documented in the variable list of the Scientific Use File
\citep{Eurostat2020SUF}.
The cut-offs of the age groups (\texttt{INC2}) differ at the extremes (for
example 10--74 in Luxembourg, 10--80 in Norway, 11--85 in France and 15 and
over in Serbia), and educational attainment (\texttt{IND22\_1}) follows
national codings in several countries.
Several variables are absent from the microdata of some countries: the kind of
day (\texttt{DDV7}) in Spain, Italy and Luxembourg, employment or student
status (\texttt{DDV6}) in Spain and Luxembourg, main activity status
(\texttt{INC4\_1}) in Luxembourg, home ownership (\texttt{HHQ5}) in Belgium,
Spain, Finland and Poland, household income (\texttt{HHQ9\_1}) in Spain,
Hungary, Italy and the Netherlands, educational attainment in the Netherlands
and contract type (\texttt{IND44}) in Norway.

Harmonisation therefore does not mean full comparability of every variable in
every country.
Results that depend on one background variable being available and coded
consistently, such as the country-level analysis of drivers in
Section~\ref{sec:country_drivers}, are more robust within a country than
across all 15 at once.
Together with the spread of fieldwork years, this is one reason why the
analysis treats country-specific clustering as a level in its own right rather
than folding all countries into a single pooled model of drivers.

\subsection{Sociodemographic variables}
\label{sec:socio}

Alongside the diaries, HETUS provides household- and individual-level
background variables.
Table~\ref{tab:socio_vars} lists those used here, with their codes and
categories.
The household-level variables (household size and composition, home
ownership and income, \texttt{HHC1} to \texttt{HHC5}, \texttt{HHQ5} and
\texttt{HHQ9\_1}) and the variables describing the diary date (day of the
week, \texttt{DDV1}, and month, \texttt{DDV3}) are common to all members of a
household-day.
For the individual-level variables (sex, age group, main activity status, job
type, educational attainment and contract type, \texttt{INC1}, \texttt{INC2},
\texttt{INC4\_1}, \texttt{IND6\_1}, \texttt{IND22\_1} and \texttt{IND44}, and
the person-specific employment or student status, \texttt{DDV6}, and kind of
day, \texttt{DDV7}), the aggregation attaches to the household record the
value of the first diarist listed for that household-day.
Person identifiers in the Scientific Use File are randomised
\citep{Eurostat2020SUF}, so this is in effect an arbitrary member.
In households with several diarists these variables describe one person rather
than the household, and their summaries by cluster
(Table~\ref{tab:cluster_summary}) should be read accordingly.
None of these variables is used to form the clusters, which rest on the power
profiles alone (Section~\ref{sec:features}).
They describe the clusters and are tested against them, except the kind of day
(\texttt{DDV7}), which serves only to classify days as working or non-working
(Section~\ref{sec:multilevel}).

\begin{table}[htbp]
\centering
\caption{Background variables used in this study, with HETUS 2010 category
         codes (\citealp{Eurostat2020SUF}, Annex~2, with the categories of
         main activity status confirmed by Eurostat, note~c), and the
         file of the Scientific Use File from which each is taken: the Diary
         Day File (DDFILE) or the Individual File (INDFILE).
         The code $-1$ (not applicable) is recoded to $-98$ and the other
         missing-value codes ($-6$ not asked, $-7$ refusal, $-8$ don't know,
         $-9$ not available) to $-99$ in the present pipeline.}
\label{tab:socio_vars}
\footnotesize
\resizebox{\textwidth}{!}{%
\begin{tabular}{ll>{\raggedright\arraybackslash}p{7.2cm}l}
\toprule
\textbf{Code} & \textbf{Variable} & \textbf{Categories} & \textbf{Source} \\
\midrule
\multicolumn{4}{l}{Diary-day variables (DDFILE)} \\[2pt]
DDV1  & Day of diary week
      & 1=Sun, 2=Mon, 3=Tue, 4=Wed, 5=Thu, 6=Fri, 7=Sat
      & DDFILE \\
DDV3  & Month of diary$^a$
      & Recoded: 1=Q1 (Jan--Mar), 4=Q2 (Apr--Jun),
        7=Q3 (Jul--Sep), 10=Q4 (Oct--Dec)
      & DDFILE \\
DDV6  & Employed or student
      & 1=Yes,\ \ 2=No
      & DDFILE \\
DDV7  & Kind of day$^b$
      & 1=Ordinary work day, 2=Ordinary school day, 3=Day off (weekend,
        holiday, work schedule), 4=Sick leave, 5=Vacation, 6=Other leave
      & DDFILE \\
\midrule
\multicolumn{4}{l}{Individual-level variables (INDFILE)} \\[2pt]
INC1  & Sex
      & 1=Male,\ \ 2=Female
      & INDFILE \\
INC2  & Age group
      & 1=10--17, 2=18--19, 3=20--24, 4=25--29,
        5=30--34, 6=35--39, 7=40--44, 8=45--49,
        9=50--54, 10=55--59, 11=60--64, 12=65--69,
        13=70--74, 14=75--79, 15=80+
      & INDFILE \\
INC4\_1 & Main activity status (self-defined)$^c$
        & 1=FT employed, 2=PT employed, 3=On leave, 4=Unemployed,
          5=Student/trainee, 6=Retired, 7=Domestic tasks, 8=Other
        & INDFILE \\
IND6\_1 & Employment status in main job
        & 1=Self-employed,\ \ 2=Employee
        & INDFILE \\
IND22\_1 & Educational attainment (highest completed)
         & ISCED levels: 01, 11, 21, 22, 31, 32, 39,
           41, 42, 43, 51, 52, 60, with national codes in some countries
           (16 codes occur in the pooled data)
         & INDFILE \\
IND44   & Permanent or fixed-term contract (main job)$^d$
         & 1=Permanent/open-ended, 2=Temporary/fixed-duration
         & INDFILE \\
\midrule
\multicolumn{4}{l}{Household-level variables (INDFILE)} \\[2pt]
COUNTRY & Country of survey
        & BE, EE, EL, ES, FI, FR, HU, IT,
          LU, NL, NO, PL, RO, RS, UK (factorised to integer)
        & INDFILE \\
HHC1  & Household size
      & 1--5 persons (top-coded: $5 = 5+$)
      & INDFILE \\
HHC3  & Persons aged $<7$ in household
      & 0--2 (top-coded: $2 = 2+$)
      & INDFILE \\
HHC4  & Persons aged 7--17 in household
      & 0--2 (top-coded: $2 = 2+$)
      & INDFILE \\
HHC5  & Persons aged 18+ in household
      & 0--2 (top-coded: $2 = 2+$)
      & INDFILE \\
HHQ5  & Home ownership
      & 1=Own home,\ \ 2=Rent home
      & INDFILE \\
HHQ9\_1 & Household net monthly income band
         & 1=$<$P20, 2=P20--P40, 3=P40--P60, 4=P60--P80,
           5=$\geq$P80 (country-specific quintile thresholds)
         & INDFILE \\
\bottomrule
\end{tabular}}

\vspace{4pt}
\begin{minipage}{\textwidth}
\footnotesize
$^a$ Original monthly codes 2 and 3 recoded to 1, 5 and 6 to 4, 8 and 9 to 7,
and 11 and 12 to 10, so that each code stands for a quarter of the year.\\
$^b$ Used only to classify working and non-working days
(Section~\ref{sec:multilevel}), and not tested against the clusters. Asked of persons in work or education
(employment or student status \texttt{DDV6}~$=1$). Not available for Spain,
Italy and Luxembourg. The documentation also lists Greece, but the Greek
microdata contain the variable (for 41\% of diary records). In Estonia code 1
covers both work and
school days \citep{Eurostat2020SUF}.\\
$^c$ The published variable list \citep{Eurostat2020SUF} gives only codes 1 to
5. The eight shown are confirmed by Eurostat (personal communication, 2026),
code 6 covering retirement, early retirement and having given up business.
The only missing codes are $-6$ and $-9$. Not collected in Luxembourg, and only
four categories occur in the Netherlands.\\
$^d$ Asked only of employees (job type \texttt{IND6\_1}~$=2$), hence not applicable for about
two-thirds of household-days. Not collected in Norway \citep{Eurostat2020SUF}.
\end{minipage}
\end{table}

\subsection{Missing values and data quality}
\label{sec:missing}

HETUS codes answers that are missing or not applicable with negative values.
The pipeline recodes the code for an item that does not apply ($-1$) to $-98$
and every other negative code to $-99$ (Table~\ref{tab:socio_vars}), so that
item non-response can be counted among the household-days to which an item
applies.
Two kinds of missingness are present.
Structural missingness arises when a question does not apply, as for the job
type (\texttt{IND6\_1}) of people without a job, or was not asked in a
country, as for the kind of day (\texttt{DDV7}) in Spain, Italy and
Luxembourg
(Section~\ref{sec:harmonisation}).
Incidental missingness arises from non-response.
Missing values play no part in the clustering, which uses the power profiles
alone (Section~\ref{sec:features}), so every household-day is retained.
In the Chi-squared tests of Section~\ref{sec:validation}, records coded $-98$
or $-99$ are excluded from each contingency table, so that each test uses all the
records observed for the variable concerned, and Section~\ref{sec:drivers}
also reports the tests with missing answers as a category of their own.
Removing incomplete records in this way is the default treatment of missing
values in the major statistical packages, and it gives unbiased estimates when
values are missing completely at random \citep{vanBuuren2018,LittleRubin2019}.
That condition is unlikely to hold for structurally missing variables, so the
effect sizes reported in Section~\ref{sec:drivers} describe the part of the
population for which each variable is defined.
Because collection protocols differed between countries, the rates of missing
values also vary by country, and any imputation would need to be designed
country by country.

\subsection{From recorded activities to electricity demand}
\label{sec:mapping}

Electricity demand is not recorded in HETUS and has to be reconstructed from
the activities.
Each three-digit activity code is linked to a representative appliance power
(W) through a lookup table built by matching the HETUS activity descriptions
with typical residential appliance use \citep{Richardson2010}.
The lookup table, with the power of each of the 108 activity codes, is
published with the code (Code and Data Availability) and in Supplementary
Table S1.
Its powers are representative values within ranges reported in the
literature, and the uncertainty and sensitivity analysis of
Section~\ref{sec:gsa} varies the power of each of the six appliance classes that the activity codes leave most
open over its range.

A HETUS activity code does not correspond to a single named appliance.
Watching television, video or DVD, for instance, may involve a television
set, a laptop, a tablet or several of these in different rooms.
The mapping therefore assigns to each activity code one representative power,
meant as the expected household-level draw while the activity is performed,
averaged over the mix of devices likely to be used for it, rather than as the
rated power of a specific appliance.
This choice determines how multiple and shared use of appliances is
represented.
When two or more diarists in a household record the same activity in the same
10-minute slot, for example two people watching television, its appliance
power is counted once (Equation~\eqref{eq:aggregation}), which assumes one
shared device rather than one device per person.
When they record different activities in the same slot, for example one
cooking and one watching television, both powers are added, since these
plausibly draw on different appliances.
The same activity recorded in consecutive slots is treated as continuous use
of the same appliance.
The rule follows from the shared use of the main household appliances.
A household usually has one oven, one washing machine and one main television
set, which serve every member who cooks, washes or watches at the same time.
Section~\ref{sec:gsa} tests the rule against two alternatives, one appliance
per person and the television counted once with every other activity counted
per person.

The resulting errors are asymmetric.
Household-days in which co-present diarists coded with the same activity in
fact used separate devices, each on their own screen for instance, are
underestimated, because only one power is counted.
Conversely, a single representative power per activity ignores differences in
the number and efficiency of the appliances a household actually owns.
HETUS records appliance ownership (for example the numbers of television sets,
computers and dishwashers), and the uncertainty and sensitivity analysis uses
it for the
television, the washing machine and the computer, whose activities then draw
no power in households without the appliance (Section~\ref{sec:gsa}).
What the data do allow is to measure, rather than assume, how often household
members perform the same activity at the same time, because several members
of a household can keep a diary on the same day
(Section~\ref{sec:coincidence}).

\subsection{Household-level aggregation and deduplication}
\label{sec:aggregation}

Appliance power is assigned only to primary and secondary activities performed
at home (\texttt{Wherep}~$= 1$), and activities away from home contribute
nothing to household demand.
The diaries of a household-day are combined only if they were kept on the
same day.
The scientific use files do not give the day of the month, so a household-day
is left out when its diarists kept their diaries on different days of the
week (\texttt{DDV1}), or on the same day of the week in different months or
years.
This rule leaves out 528 of the 192{,}268 household-days, all of them with two
or more diarists, and keeps 191{,}740.
Several diarists of the same household (\texttt{HID}) on the same diary day
(\texttt{DIARY}) may record the same activity in the same slot, and under the
shared-appliance assumption of Section~\ref{sec:mapping} its appliance is
then used once, however many people take part.
The aggregation therefore deduplicates at the level of the activity code.
In each 10-minute slot, the primary and secondary codes of every diarist at
home are pooled into one set, and each code in the set contributes its power
once.
The household's power demand in slot $t$ is
\begin{equation}
P^\text{HH}_t
  = \sum_{a \in \mathcal{A}_t^\text{HH}} w_a \qquad \text{[W]},
  \label{eq:aggregation}
\end{equation}
where $\mathcal{A}_t^\text{HH}$ is the deduplicated set of activity codes
performed at home in slot $t$, pooled across all diarists at home, and $w_a$
is the appliance power (W) of activity $a$.
Equation~\eqref{eq:aggregation} sums powers, so $P^\text{HH}_t$ is the
household's mean power during slot $t$ rather than the energy it consumes in
that slot.
The energy over the diary day follows by multiplying the sum of the 144 powers
by the slot length $\Delta t = 10/60$~h,
\begin{equation}
E^\text{HH}_\text{day}
  = \Delta t \sum_{t=1}^{144} P_t^\text{HH} \qquad \text{[Wh]}.
  \label{eq:daily_energy}
\end{equation}
Since $\Delta t$ is the same for every household-day, it affects neither
cluster assignment under K-means with standardised features
(Section~\ref{sec:features}) nor the F-statistic and $p$-value of the ANOVA
(Section~\ref{sec:validation}), both of which are invariant to a common
positive rescaling.
The profiles are therefore analysed as power in W, and
Equation~\eqref{eq:daily_energy} is applied whenever a daily energy is
reported.

Each household-day is thus described by 144 values, stored as
\texttt{Household\_Energy\_W\_0} to \texttt{\_143}.
Across the 191{,}740 household-days the mean of $P^\text{HH}_t$ is 99~W,
equivalent to 2.38~kWh per day.
The mean lies far below the cluster peaks of Section~\ref{sec:results}
because most slots are dominated by low-power activities such as sleep.
Because only appliance use linked to a recorded activity is counted, the
profiles also exclude loads that run continuously, such as refrigeration and
standby consumption, as well as lighting and space and water heating, and they
are therefore well below metered household consumption.
They describe the activity-associated appliance load, the part of household
demand that follows recorded activities, rather than the total demand of a
household, and the paper speaks of them in these terms.
The uncertainty and sensitivity analysis of Section~\ref{sec:gsa} adds three of
the missing loads, a base load per household, lighting and the run-on of washing machines,
and with them the mean daily energy over its runs is 3.37~kWh per household
(1.82 to 4.99~kWh in nine runs out of ten).

\subsection{Diarist coincidence and activity synchronisation}
\label{sec:coincidence}

The multi-diarist structure of HETUS allows the shared-appliance assumption to
be checked directly.
Of the 191{,}740 household-days, 84{,}412 have two or more diarists.
A slot of such a household-day is comparable when at least two diarists are at
home with a valid activity code, and shared when at least two of them record
the same code, as main or secondary activity, each diarist counting once per
code.
In the 84{,}351 household-days with at least one comparable slot, a mean of
70.4\% of the comparable slots are shared.
The share rises with the number of diarists, from 68.7\% with two diarists to
72.2\% with three, 77.3\% with four and 90.1\% with seven or more.
Most shared codes are recorded as the main activity by every diarist who
shares them (89.8\% of the shared pairs of slot and code), while 7.8\% are
recorded as a secondary activity by all of them and 2.4\% as the main activity
by some and a secondary one by others.
The activities shared most often are sleep (HETUS code 11,
$4.05 \times 10^6$ shared slots), television and video (code 821,
$0.85 \times 10^6$) and eating (code 21, $0.57 \times 10^6$).
Biologically necessary and schedule-anchored activities thus dominate
synchronised household behaviour, which supports the shared-appliance
assumption of Section~\ref{sec:mapping}.
The number of diarists per household also varies widely between countries,
reflecting national collection protocols (Table~\ref{tab:hetus_coverage}) as
much as household size, and this heterogeneity is one of the reasons for the
multi-level clustering strategy described in Section~\ref{sec:methods}.

\subsection{Measured load profiles for comparison}
\label{sec:measured}

No smart-meter data are linked to the HETUS diaries, so the reconstructed
profiles are compared with the standard residential load profiles of two of
the countries, which network operators build from metered panels.
For Belgium, the synthetic load profile S21 of Synergrid for 2012 and 2013
covers residential customers whose ratio of night to day consumption is below
1.3, at quarter-hour resolution over 729 days close to the Belgian fieldwork
\citep{Synergrid}.
For France, the base-tariff residential profile RES1 of Enedis rests on the
dynamic coefficients of metered panels over 1{,}457 days from 2022 to 2025, at
half-hour and, from October 2024, quarter-hour resolution, 12 to 16 years
after the French fieldwork \citep{Enedis}.
Both profiles include loads outside the activity-associated load, such as
refrigeration, standby and lighting, and in some of the households behind
them electric heating and hot water, so the comparison is one of shape.
Each profile, measured or reconstructed, is averaged to clock hours.
The correlation of the 24 hourly values and the ratio of the evening maximum
(16:00 to 24:00) to the midday maximum (10:00 to 15:00) are computed on
hourly shapes reduced by their own minimum and divided by their daily sum,
which removes the night base load of the measured profiles.
The normalised RMSE is the root-mean-square difference of the hourly
profiles divided by their daily sum, with the minimum kept, over the mean of
the measured one, so that it also counts how much of the day's energy falls
at night.
The errors in the hour of the daily maximum and of the evening maximum
complete the metrics.
Section~\ref{sec:gsa_results} reports them for the reconstruction and over
the runs of the uncertainty analysis.

\section{Methods}
\label{sec:methods}

The household profiles of Section~\ref{sec:data} are analysed with four aims.
The first is to condense nearly two hundred thousand household-day profiles
into a small number of interpretable archetypes.
The second is to test whether these archetypes differ in when they peak, in how
much energy they use, or in both.
The third is to identify the sociodemographic characteristics associated with
archetype membership.
The fourth is to establish how far these results depend on the choices that
the reconstruction and the clustering require.
The analysis proceeds in seven steps: preparation of the features
(Section~\ref{sec:features}), dimensionality reduction by principal component
analysis (Section~\ref{sec:pca}), K-means clustering at several levels of
stratification (Sections~\ref{sec:clustering} and~\ref{sec:multilevel}),
statistical validation and stability of the clusters
(Section~\ref{sec:validation}), circular statistics of peak timing
(Section~\ref{sec:circular}), two measures of peak demand that distinguish
individual households from groups of household-days
(Section~\ref{sec:peaks}), and a global uncertainty and sensitivity analysis of
the modelling choices (Section~\ref{sec:gsa}).

\subsection{Feature preparation}
\label{sec:features}

For clustering, each household-day is described by the 144 values of
$P_t^\text{HH}$ (Equation~\eqref{eq:aggregation}), standardised to zero mean
and unit variance in each slot with \texttt{StandardScaler}.
The background variables of Table~\ref{tab:socio_vars} are not clustering
features.
They are attached to the clustered household-days afterwards, to describe each
cluster and to test whether cluster membership is associated with them
(Section~\ref{sec:validation}).
Keeping them out of the feature space means that these tests measure how
strongly each variable is reflected in partitions formed from electricity
demand alone, rather than in partitions that the variable helped to form.
In a run of version 1.0.0 of the pipeline, adding the background
variables to the features changed the effect sizes little
(Section~\ref{sec:global_drivers}).

\subsection{Dimensionality reduction by principal component analysis}
\label{sec:pca}

Principal component analysis (PCA) re-expresses a set of correlated variables
as uncorrelated components, each a weighted sum of the original variables,
ordered so that each captures as much as possible of the variance left by the
previous ones \citep{Jolliffe2002}.
Adjacent slots are strongly autocorrelated, since a household's power at 19:00
predicts its power at 19:10 well, so much of the information in the 144
standardised slots is shared, and a smaller number of components can carry it.
At every level of the analysis, the leading components that together explain
95\% of the variance are retained, and K-means operates on their scores.
For the global solution this reduces the 144 slots to 91 components, whereas
explaining 80\% or 90\% of the variance would require 40 and 66, which shows
how gradually the variance accumulates.
In the stratified solutions of Section~\ref{sec:multilevel}, the same
threshold retains between 68 and 106 components.
The components are not rescaled to unit variance, so Euclidean distances
between household-days in the retained space are close to those between their
standardised profiles.
The reduction therefore discards the 5\% of the variance that is least shared
between slots and lowers the cost of the clustering, but it does not reweight
the slots, and blocks of adjacent slots that vary together weigh in the
distances as much as they do without it.
Its main analytical use is to show along which windows of the day households
differ.

The first five components explain 8.23, 7.22, 4.91, 4.61 and 3.95\% of the
variance.
Each loads most strongly on a contiguous block of slots and can therefore be
read as tracking a window of the day.
Slots whose power co-varies across households, for instance because
households drawing more power than average at 11:40 also tend to do so at
11:50 and 12:00, receive similar large loadings on the same component.
A component's window is taken here as the contiguous block of slots around its
largest absolute loading in which the absolute loadings reach at least half of
that largest one (\path{tools/pca_summary.py} in the repository).
The first component loads on daytime demand (largest loading at 11:40, in a
block from 08:10 to 18:50), the second on night-time demand (02:40, block from
00:00 to 03:50), the third on late-evening demand (22:20, block from 19:20 to
23:50), the fourth on late-afternoon demand (16:40, block from 15:00 to 18:10)
and the fifth on early-afternoon demand (14:40, block from 13:10 to 15:50).

That the leading components track windows of the day rather than an overall
level of consumption follows from standardising each slot before PCA.
Standardisation removes the average level of each slot (mean power is higher
at 19:00 than at 04:00, for example) and scales it to unit variance, so that
PCA measures how unusual a household's power is at time $t$ compared with other
households at the same time, rather than how much power it draws.
Expressed in this way, the largest shared variation across households lies in
when their unusual activity occurs, that is, in the timing of their demand
peaks relative to other households, rather than in the size of those peaks.
Standardisation also gives slots in which almost every household draws no
power the same weight as the busy daytime slots, which is why the second
component tracks the small minority of households active between midnight and
04:00, and why the clustering isolates a few household-days with unusual
night-time demand.
The consequences for the global clustering are discussed in
Section~\ref{sec:global}.

\subsection{Clustering: rationale and algorithm}
\label{sec:clustering}

Clustering serves two purposes in this study.
It segments nearly two hundred thousand profiles into a manageable number of
archetypes that can be visualised, labelled and communicated to stakeholders
such as utilities and regulators.
It also generates hypotheses.
Once households are grouped, chiefly by the shape and magnitude of their
profiles (Section~\ref{sec:features}), testing whether cluster membership is
associated with sociodemographic
variables (Section~\ref{sec:drivers}) or with the timing of peaks
(Section~\ref{sec:circular}) reveals which household characteristics go with
which demand patterns, without specifying those associations in advance.

K-means \citep{MacQueen1967} is applied to the PCA scores
(Section~\ref{sec:pca}), with \texttt{random\_state = 42} and 20
initialisations (\texttt{n\_init}) for the final solution.
The number of clusters $K$ is chosen by the elbow method.
The within-cluster sum of squares (WCSS) is computed with 10 initialisations
for each $K$, from 2 to 15 in the global solution, and the knee of the curve
is located automatically with the \texttt{KneeLocator} algorithm
\citep{Satopaa2011}.
When no knee is found, $K = 8$ is used for the global solution and
$K = \min(4, K_\text{max})$ for the stratified ones, where $K_\text{max}$ is
the largest $K$ tested (Section~\ref{sec:multilevel}).
The fallback is lower for the stratified solutions because a stratum holds
fewer household-days than the pooled data, down to 918 on each day type in
Luxembourg, and less of their variation, since stratifying removes the
differences between day types, between countries or both.
Fewer clusters then suffice to summarise a stratum, and fewer of them fall
below the 50 household-days that the publication rules require
(Section~\ref{sec:multilevel}).
The same procedure is applied separately at each level of the analysis
described next, and the log of the run records for every solution whether the
knee was found or the fallback value used.
The knee is found in the global solution, at $K = 8$, and in 31 of the 47
stratified solutions, and the fallback $K = 4$ is used in the other 16
(Supplementary Section S9.4).
The uncertainty and sensitivity analysis of Section~\ref{sec:gsa} varies $K$
from 6 to 12 in
the global solution and from 3 to 8 in the stratified ones, the share of
variance kept by PCA from 0.80 to 0.99, and the seed of K-means, and the
number of clusters of the stratified solutions carries a total index of 0.001
or less on every output.

\subsection{Multi-level clustering strategy}
\label{sec:multilevel}

Clustering is applied to the pooled data and to three stratifications of it,
because day type and country are distinct and partly independent sources of
behavioural variation that a single global clustering cannot separate.
A global solution mixes national differences in time-use culture with the
difference between working and non-working days within each country, and, as
Section~\ref{sec:global} shows, its PCA structure is dominated by the timing
of peaks.
Every level, the global one included, produces clusters that differ
significantly in energy (Section~\ref{sec:results}), so the case for
stratifying does not rest on a failure of the global solution.
It rests on the fact that stratifying by day type, by country and by both
isolates each source of variation in turn and reveals sociodemographic
associations whose effect size is diluted when the data are pooled
(Section~\ref{sec:drivers}).

The global level clusters all household-days jointly and provides a European
baseline.
At the day-type level, each household-day is first classified as a working or
a non-working day.
Where the kind-of-day variable (\texttt{DDV7}) is available, ordinary work and
school days (codes 1 and 2) are working days, and days off for a weekend,
holiday or work schedule, sick leave, vacation and other leave (codes 3 to 6)
are non-working days.
Where the kind of day does not apply, because the person neither works nor
studies, was not collected (Spain, Italy and Luxembourg) or is missing, the
day of the week (\texttt{DDV1}) decides: Monday to Friday (codes 2 to 6) are
working days and Saturday and Sunday (codes 1 and 7) non-working days.
The kind of day is recorded for each person, so the household's day type is
that of the first-listed diarist (Section~\ref{sec:socio}).
Weekend work and weekday leave are therefore recognised for diarists in work or
education, whereas for other households, and in the three countries without
the kind of day, the classification remains a split between weekdays and
weekends.
A working day thus means a day of work or school for diarists in work or
education in the twelve countries that asked the kind of day, and a weekday
for everyone else and in Spain, Italy and Luxembourg
(Table~\ref{tab:hetus_coverage}), and Greek diarists in work or education
without a valid answer are classified by the weekday as well.
The uncertainty and sensitivity analysis applies the weekday rule to every
country in half of its runs (Section~\ref{sec:gsa}).
Clustering within each day type removes the day-type effect, so that the
variation within a day type determines the cluster structure.

At the country level, household-days are clustered separately for each
country.
This controls for national differences in culture, climate and housing stock
and can reveal drivers that pooling would mask, subject to the comparability
caveats of Section~\ref{sec:harmonisation}.
At the most detailed level, household-days are clustered separately for each
combination of country and day type.

A stratum is clustered only if it holds at least 50 household-days, the size
below which Eurostat's rules flag a result, and all 47 strata do.
In the stratified solutions the largest $K$ tested by the elbow method in a
stratum of $n$ household-days is $\min(10, \lfloor n/10 \rfloor)$, so that
clusters cannot average fewer than 10 household-days.
For the global solution $K$ runs from 2 to 15 (Section~\ref{sec:clustering}).
The 15 countries give 30 combinations of country and day type.
With the global solution, the analysis therefore has 48 solutions: the global
one, two by day type, 15 by country and 30 by country and day type.

Results are reported under Eurostat's rules for publishing results from these
microdata \citep{EurostatSUFPublication}.
Nothing is reported about a group of fewer than 20 household-days, and results
for groups of 20 to 49 household-days would have to be flagged.
Because the mean profile of every stratum is published, the profile of a small
cluster could be recovered by subtracting the other clusters of its solution,
so every cluster of fewer than 50 household-days is reported together with
the largest cluster of its solution, and every published group holds at least
50 household-days.
This merges 45 of the 233 clusters of the stratified solutions and none of the
eight global clusters.
The rules extend to item non-response, counted here among the household-days
of the countries that collected a variable: a test is not reported where more
than half of them have no answer, and is flagged where more than a fifth have
none.
This withholds the tests for household income in Serbia and flags those for
household income in the United Kingdom and on Polish working days and for
educational attainment on British working days, none of which is discussed in
the text.
Household-days to which an item does not apply, such as the job items of
people without a job, are left out of both the test and the count
(Section~\ref{sec:missing}).

\subsection{Statistical validation and stability}
\label{sec:validation}

Each clustering solution is assessed with two complementary tests: a one-way
ANOVA of daily energy across clusters, and Chi-squared tests of independence
between cluster membership and each background variable.
The main text reports selected strata, and the complete results for every
stratum, including the 15 country solutions and the 30 combinations of
country and day type, are in the \texttt{outputs} folder of the repository
(Code and Data Availability, Supplementary Section S10).
The global and the stratified solutions are also tested for stability under
resampling, and the global one against other clustering methods.

The ANOVA is computed on the sum of the 144 powers of each household-day,
$\sum_{t=1}^{144} P_t^\text{HH}$, which differs from the daily energy
$E^\text{HH}_\text{day}$ of Equation~\eqref{eq:daily_energy} only by the
constant factor $\Delta t$ and therefore gives the same F-statistic and
$p$-value.
The test serves as a diagnostic of interpretability rather than as an
inferential test of population structure.
The clusters are formed from the same power values whose daily sum it
compares, and testing differences between clusters on the data from which they
were formed inflates significance \citep{ChenWitten2023}.
A significant result ($p < 0.05$) shows that the clusters differ in energy,
which is a precondition for their use in demand forecasting, but it does not
establish that K-means has recovered a true underlying structure.

For each background variable, a Chi-squared test of independence is computed
on a contingency table with one row per cluster and one column per category of
the variable, each cell counting the household-days of that cluster in that
category.
The test asks whether the distribution of categories differs across clusters
more than would be expected if cluster membership and the variable were
independent.
With samples of this size, even small departures from independence that are
of no practical importance are significant, so significance alone does not
show how strongly a variable separates the clusters.
Cram\'er's V,
\begin{equation}
V = \sqrt{\frac{\chi^2}{n \cdot \min(r-1,\, c-1)}},
\label{eq:cramers_v}
\end{equation}
where $n$ is the number of household-days in the table and $r$ and $c$ are its
numbers of rows (clusters) and columns (categories), provides a normalised
effect size between 0 and 1.
Variables are classified by the conventional bands: negligible ($V < 0.1$),
weak ($0.1 \leq V < 0.2$), moderate ($0.2 \leq V < 0.3$), relatively strong
($0.3 \leq V < 0.4$) and strong ($V \geq 0.4$).
The sample estimate of $V$ is biased upwards, the more so the more cells a
table has, and $V$ is reported with the bias correction of
\citet{bergsma2013}, which changes it by less than 0.002 on the global
partition.
Household-days from the same household are not independent, so 95\%
intervals come from 200 resamples of households, each with all its
household-days, and $V$ is also computed on one household-day per household
(mean over 50 draws).
Two further checks concern the way the household records are formed: $V$ with
missing answers as a category of their own, and the association of the number
of adults (\texttt{HHC5}) with the clusters within each number of diarists of
the household-day, which separates the number of adults from the number of
diaries combined in a profile.
Records coded $-98$ or $-99$ are excluded from every table, at every level of
stratification (Section~\ref{sec:missing}).
Because the background variables play no part in forming the clusters
(Section~\ref{sec:features}), these tests do not share the circularity of the
ANOVA.
Their $p$-values are nonetheless optimistic, because household-days from the
same household are not independent (Section~\ref{sec:survey}), and some tables
contain cells with expected counts below five, mostly in the smallest
clusters, so $V$ is read as a descriptive measure of association, and the
variable with the largest $V$ in a stratum is called its strongest driver
whatever its band.
The analysis of drivers is descriptive: an association says that a
characteristic predicts cluster membership, however weakly, and not that it
causes it.

The stability of the global solution and of the 47 stratified solutions is
assessed by resampling, in the subsetting scheme of \citet{Hennig2007}.
K-means is refitted with the same $K$ on ten random half-samples of the
household-days of a solution, each with five initialisations, and each refit
is compared with the full-data solution restricted to the same household-days.
Agreement over the whole partition is measured by the adjusted Rand index
(ARI).
The Rand index \citep{Rand1971} is the share of all pairs of household-days
that two partitions treat alike, placing the two members of a pair in the same
cluster in both partitions or in different clusters in both.
Two unrelated partitions already agree on many pairs, so the adjusted index of
\citet{HubertArabie1985} subtracts the agreement expected by chance and
rescales the difference, so that it is 1 for identical partitions and close to
0 for partitions that agree no more than chance would.
The stability of each cluster is measured by its Jaccard similarity
\citep{Jaccard1912} with the most similar cluster of the refit.
For two clusters $A$ and $B$ the similarity is
$J(A,B) = |A \cap B| / |A \cup B|$, the number of household-days that belong
to both divided by the number that belong to either, which is 1 when the two
clusters coincide and 0 when they have no household-day in common, and it is
averaged over the half-samples.
Following \citet{Hennig2007}, a mean Jaccard similarity of 0.75 or more
indicates a stable cluster and one of 0.85 or more a highly stable cluster,
values between 0.6 and 0.75 indicate a pattern whose exact membership is
doubtful, and a cluster whose mean similarity is below 0.5 is counted as
dissolved.
How well the clusters are separated is summarised by the mean silhouette width
\citep{Rousseeuw1987}, computed on a random subsample of 10{,}000
household-days, which ranges from $-1$ to 1 and is close to 0 when clusters
overlap.
Three other methods are applied to the profiles of the global solution and
compared with its K-means partition by the ARI: K-means on the standardised
slots without PCA, Ward's agglomerative clustering \citep{Ward1963} of a
random subsample of 8{,}000 household-days, and a Gaussian mixture with
diagonal covariances on the PCA scores.
Each comparison changes one choice of the canonical run, the PCA step or the
algorithm, and keeps the others.
Such one-at-a-time comparisons show whether the partition depends on that
choice but not how the dependence combines with the factors of the sensitivity
analysis (Section~\ref{sec:gsa}), which keeps K-means on the PCA scores in
every run.
The checks on the drivers and on the stability of the stratified solutions run
on the microdata with scripts of the repository
(\path{tools/driver_robustness.py} and
\path{tools/clustering_robustness.py}).

\subsection{Circular statistics for peak-time characterisation}
\label{sec:circular}

The time of peak demand is a circular quantity, defined modulo 24 hours.
A linear mean and standard deviation would be distorted for households whose
peaks fall on either side of the point where the day wraps around.
The peak time $t_i$ of each household-day, converted to clock time
(Section~\ref{sec:diary}), is therefore mapped to an angle
$\theta_i = 2\pi t_i / 24$, and the circular mean $\bar{\mu}$ and circular
standard deviation $\sigma_\mathrm{circ}$ of each cluster are computed as in
SciPy \citep{Virtanen2020}.
The power of an activity is constant over its slots, so a daily maximum is
often reached in several slots, among which the unit weight of the
household-day is shared equally, and household-days without any demand have no
peak and are left out.
A small $\sigma_\mathrm{circ}$, expressed in hours for interpretability,
indicates a cluster whose members peak at a consistent time.
The mean of $\sigma_\mathrm{circ}$ over the clusters of a solution, weighted
by their household-days, summarises how widely peak times spread within its
clusters whatever their number.
Clusters whose $\sigma_\mathrm{circ}$ is two hours or less, the scale at which
demand-response signalling windows are usually defined, have concentrated peak
times, and the share of household-days in such clusters and the weighted mean
of $\sigma_\mathrm{circ}$ are two of the outputs of the uncertainty and
sensitivity analysis (Section~\ref{sec:gsa}).

\subsection{Peak demand of households and of groups of households}
\label{sec:peaks}

Two measures of peak demand are used, because they answer different
questions.
For a group $G$ of $n$ household-days, such as a cluster or the working days of
a country, the mean daily peak
\begin{equation}
\bar{P}^\text{max}_G = \frac{1}{n} \sum_{i \in G} \max_t P^\text{HH}_{i,t}
\qquad \text{[W]}
\label{eq:mean_daily_peak}
\end{equation}
averages the highest 10-minute power that each household-day reaches, and
describes the load that a household places on its own connection.
The sample-coincident peak
\begin{equation}
P^\text{coin}_G = \max_t \frac{1}{n} \sum_{i \in G} P^\text{HH}_{i,t}
\qquad \text{[W]}
\label{eq:coincident_peak}
\end{equation}
is the maximum of the mean profile of a group of household-days observed on
different dates.
It measures how far the activities of the sample align in time on an average
day of the given type, for the appliance loads modelled, and it is not the
coincident peak of a feeder or a network, which would need households observed
on the same dates, under the same weather and the same events
(Section~\ref{sec:limitations}).
The sample-coincident peak cannot exceed the mean daily peak, and the two are
equal only if every member of the group peaks in the same slot.
Their ratio, the coincidence factor of the sample,
$\text{CF}_G = P^\text{coin}_G / \bar{P}^\text{max}_G$, therefore measures how
far individual peaks coincide in time within the sample.

The comparison of working and non-working days sets two groups of
household-days side by side, which in most countries hold partly different
households.
Where households kept diaries on both day types, the comparison is repeated
among the same households (\path{tools/paired_day_types.py}): each of them
contributes its mean profile on each day type, the changes of the
sample-coincident peak, the mean daily peak and the daily energy come with
95\% intervals from 1{,}000 resamples of the households, and Wilcoxon's
signed-rank test is applied to their paired differences of daily peak and
energy.

\subsection{Uncertainty and sensitivity analysis}
\label{sec:gsa}

The reconstruction and the clustering involve choices that the data do not
fix, and 21 of them are treated as uncertain factors
(Table~\ref{tab:factors}).
The uncertainty analysis propagates them through the whole pipeline and gives
the distribution of each output over the runs, from which the ranges reported
with the results are taken.
The sensitivity analysis apportions the variance of each output among the
factors and so names the choices that drive it.
Six factors set the powers of the appliance classes that the activity codes
leave most open (cooking, laundry and ironing, cleaning, audiovisual, computing and
household management), each over a range from the literature.
A power is uncertain by a factor rather than by a fixed number of watts, so the
powers are log-uniform on their ranges, which span factors of 2.8 to 7.5, and
within a factor every activity code sits at the same quantile of its own
range.
Two factors give each country a multiplier of all powers, through the spread
of their logarithms (0 to 0.3) and a random draw of which country gets which
multiplier.
The others are the rule for shared appliances, ownership as recorded in the
household questionnaire, the weight of activities recorded only as secondary,
three loads outside the activity-associated load (a base load, lighting while lit in
darkness, from the activities that need light and the sunset times of each
capital and month, and the run-on of washing machines), diarist coverage,
survey weights, the definition of the day type, and the number of clusters of
the global and stratified solutions, the share of variance kept by PCA and the
seed of K-means.
The reconstruction reported in Sections~\ref{sec:global}
to~\ref{sec:drivers}, called the canonical run below, is the pipeline as
published, with every added load at zero.

\begin{table}[htbp]
\centering
\caption{Factors of the uncertainty and sensitivity analysis. Powers are
         log-uniform on their
         ranges, except ranges that start at zero, which are uniform, and
         within a factor every activity code sits at the same quantile of its
         own range. The other continuous factors are uniform on their ranges,
         and the discrete ones take their levels with equal probability.
         Activity codes in parentheses.}
\label{tab:factors}
\footnotesize
\begin{tabular}{>{\raggedright\arraybackslash}p{1.1cm}>{\raggedright\arraybackslash}p{5.4cm}>{\raggedright\arraybackslash}p{5.0cm}>{\raggedright\arraybackslash}p{2.7cm}}
\toprule
\textbf{ID} & \textbf{Factor} & \textbf{Range or levels} & \textbf{Canonical run} \\
\midrule
X1 & Cooking (311) & 400 to 1{,}200 W & 810 W \\
X2 & Laundry (331), ironing (332) & 250 to 800 W, 1{,}000 to 2{,}800 W & 530 W, 2{,}800 W \\
X3 & Cleaning (321) & 300 to 1{,}000 W & 620 W \\
X4 & Television (821), radio (831) & 50 to 200 W, 5 to 30 W & 71 W, 5 W \\
X5 & Computing (721 to 729), games (733) & 40 to 250 W & 201 W, 210 W \\
X6 & Household management (371), 16 codes at 5 W & 20 to 150 W, 0 to 20 W & 70 W, 5 W \\
X7, X8 & Country multipliers of power: standard deviation of their logarithms, and the seed of their draw & 0 to 0.3 & 0 \\
X9 & Shared-appliance rule & one appliance per household, one per person, television once & one per household \\
X10 & Ownership of television, washing machine and computer (\texttt{HHQ6}) & ignored, applied & ignored \\
X11 & Weight of codes recorded only as secondary & 0 to 1 & 1 \\
X12 & Base load per household & 0 to 100 W & 0 \\
X13 & Diarist coverage & every diarist, first listed & every diarist \\
X14 & Day type & \texttt{DDV7} then \texttt{DDV1}, \texttt{DDV1} only & \texttt{DDV7} then \texttt{DDV1} \\
X15 & Survey weight & none, first listed, mean of the diarists & none \\
X16 & $K$ of the global solution & 6 to 12 & knee (8) \\
X17 & $K$ of the stratified solutions & 3 to 8 & knee, or 4 \\
X18 & Share of variance kept by PCA & 0.80 to 0.99 & 0.95 \\
X19 & Lighting, per household while lit in darkness & 0 to 150 W & 0 \\
X20 & Laundry run-on & 0 to 120 min & 0 \\
X21 & Seed of K-means & integer & 42 \\
\bottomrule
\end{tabular}
\end{table}

Twelve outputs summarise the statements of the paper: the share of
household-days in the global cluster with the lowest daily energy (Y1), the
share in clusters whose peak times spread by two hours or less (Y2) and the
weighted mean spread (Y2b), the median over the countries of the change of the
sample-coincident peak from working to non-working days (Y3) and the largest
change of the mean daily peak (Y4), the largest bias-corrected $V$ of the
global solution, country aside (Y5) and the number of the 48 solutions of
Section~\ref{sec:multilevel} led by the number of adults (Y6), the ratio of the daily energy of the three single-diarist
countries to that of the others (Y7), the agreement of the global partition of
a run with the canonical one (adjusted Rand index, Y8), the correlations of
the hourly shapes of Belgium and France with the measured profiles of
Section~\ref{sec:measured} (Y9, Y10), and the ratio of the evening to the
midday maximum of the French shape (Y11).
Y11 is computed for France, whose sample is more than three times the Belgian
one (Table~\ref{tab:hetus_coverage}), to keep the outputs few, and the same
ratio for Belgium, computed from the mean profiles of the runs, follows the
same leading factors (Supplementary Section S2).
The model was run on the microdata at the first 4{,}096 points of a scrambled
Sobol' sequence over the factors and five dummy factors that enter the
analysis but not the model, with 20 K-means initialisations, and the first
256 points were run again with the two seeds redrawn.

First-order Sobol' indices $S_i$ \citep{Sobol1993}, the share of the variance
of an output that a factor carries alone, and optimal-transport indices
$\iota_i$ \citep{borgonovo2025ot} are computed from the runs by classes of each
factor \citep{Plischke2013}.
Total indices $T_i$, the share of the variance of an output that a factor
carries alone and through its interactions, need conditioning on all factors
but one, which a fixed sample supports only through a fitted function.
They are computed with the pick-freeze estimators of \citet{saltelli2010} and
\citet{jansen1999} on a gradient-boosting surrogate of each output
\citep{friedman2001} fitted to the runs, which reproduces 73 to 99.6\% of the
variance.
Shapley effects \citep{owen2014,song2016}, which give each factor the variance
it carries alone and an equal part of every interaction it takes part in, are
computed on the same surrogate, and for independent factors such as these they
lie between its first-order and total indices.
The seeds carry no order that a class or a surrogate could use, so their total
index is measured on the model itself from the reruns
\citep{jansen1999,marrel2012}.
Intervals come from 500 bootstrap resamples of the runs and 50 refits of the
surrogate, an index is read as non-zero when it clears its matched dummy
factor, and convergence is judged on the nested designs of 128 to 4{,}096 runs
\citep{sarrazin2016}.
Supplementary Sections S3 to S8 give the details.

\section{Results}
\label{sec:results}

The results are presented from the most aggregated level to the most
detailed.
The global solution is described first, together with the profile shapes and
peak timing of its clusters, followed by the solutions for working and
non-working days and for each country, and the sociodemographic variables
associated with cluster membership at each level.
Sections~\ref{sec:global} to~\ref{sec:drivers} describe the canonical run, and
Section~\ref{sec:gsa_results} reports how far its results depend on the
modelling choices and how the profiles compare with measured ones.

\subsection{Global clustering}
\label{sec:global}

The elbow method places the knee of the WCSS curve of the global dataset at
$K = 8$ (Supplementary Figure S11), and the log of the run confirms that the
knee was detected rather than imposed, although it coincides with the
fallback value of Section~\ref{sec:clustering}.
The curve has no sharp bend, however, and WCSS falls steadily, from 24.8 to
18.5 million, as $K$ rises from 2 to 15.
The eight clusters differ widely in size, from 53 to more than 110{,}000
household-days, and in demand, from 1.2~kWh per day in the largest cluster to
7.8~kWh in the smallest (Table~\ref{tab:cluster_summary}).

\begin{table}[htbp]
\centering
\small
\caption{Size, electricity demand and modal categories of the eight global
         clusters ($K = 8$). Daily energy and peak power are means over the
         household-days of each cluster, the peak being the highest 10-minute
         mean power of the day (the mean daily peak of
         Section~\ref{sec:peaks}). Each modal category is followed, in
         parentheses, by the percentage of the cluster's household-days that
         it covers. Not appl.\ denotes the code $-98$, an item that does not
         apply (Section~\ref{sec:missing}). The person-level variables
         (employment or student status, main activity status and job type)
         describe the first-listed diarist (Section~\ref{sec:socio}).}
\label{tab:cluster_summary}

\vspace{4pt}
(a) Size, demand, country and diary date
\vspace{4pt}

\resizebox{\textwidth}{!}{%
\begin{tabular}{crccccc}
\toprule
\textbf{Cl.} & \textbf{Size (\%)} &
\textbf{Energy} & \textbf{Peak} &
\textbf{Country} &
\textbf{DDV1} & \textbf{DDV3} \\
 & & (kWh/day) & (kW) & & Day of week & Season \\
\midrule
0 & 2{,}210 (1.2) & 3.16 & 1.14 & FR (19) & Saturday (27) & Q2 (26) \\
1 & 3{,}362 (1.8) & 6.88 & 2.86 & RO (25) & Saturday (31) & Q1 (26) \\
2 & 27{,}307 (14.2) & 3.96 & 1.41 & PL (25) & Saturday (28) & Q1 (26) \\
3 & 114{,}663 (59.8) & 1.20 & 0.77 & PL (27) & Sunday (24) & Q2 (26) \\
4 & 33{,}903 (17.7) & 3.41 & 1.27 & PL (39) & Saturday (29) & Q1 (27) \\
5 & 2{,}127 (1.1) & 5.71 & 2.72 & PL (19) & Sunday (23) & Q2 (27) \\
6 & 8{,}115 (4.2) & 6.42 & 2.70 & RO (28) & Saturday (30) & Q1 (26) \\
7 & 53 ($<$0.1) & 7.77 & 1.52 & FR (57) & Saturday (36) & Q4 (32) \\
\bottomrule
\end{tabular}}

\vspace{10pt}
(b) Employment of the first-listed diarist and household composition
\vspace{4pt}

\resizebox{\textwidth}{!}{%
\begin{tabular}{cllllll}
\toprule
\textbf{Cl.} &
\textbf{DDV6} & \textbf{INC4\_1} & \textbf{IND6\_1} &
\textbf{HHC1} & \textbf{HHC3} & \textbf{HHC5} \\
 & Employed or student & Main activity & Job type &
   Household size & Aged $<$7 & Aged 18+ \\
\midrule
0 & Yes (56) & Employed FT (34) & Not appl. (53) & 2 (26) & 0 (87) & 2+ (77) \\
1 & No (49) & Retired (36) & Not appl. (55) & 2 (37) & 0 (86) & 2+ (86) \\
2 & No (57) & Retired (42) & Not appl. (61) & 2 (38) & 0 (86) & 2+ (82) \\
3 & Yes (57) & Employed FT (41) & Not appl. (47) & 1 (31) & 0 (87) & 2+ (66) \\
4 & No (51) & Retired (37) & Not appl. (59) & 2 (36) & 0 (86) & 2+ (80) \\
5 & Yes (57) & Employed FT (46) & Employee (48) & 2 (28) & 0 (79) & 2+ (87) \\
6 & Yes (47) & Employed FT (39) & Not appl. (53) & 2 (35) & 0 (88) & 2+ (86) \\
7 & Yes (51) & Retired (38) & Not appl. (53) & 2 (36) & 0 (85) & 2+ (75) \\
\bottomrule
\end{tabular}}

\vspace{6pt}
\begin{minipage}{\textwidth}
\scriptsize
Codes as in Table~\ref{tab:socio_vars}. DDV1, day of the diary. DDV3, month
of the diary grouped into quarters (Q1 January to March, Q2 April to June, Q4
October to December). DDV6, employed or student. INC4\_1, self-defined main
activity status (FT, full time). IND6\_1, employment status in the main job,
asked only of those in work. HHC1, persons in the household (top-coded at 5).
HHC3, persons aged under 7 (top-coded at 2). HHC5, persons aged 18 and over,
top-coded at 2 in the Scientific Use File, so that 2+ covers every household
with two or more adults.
\end{minipage}

\end{table}

The modal country, day of the week, season, main activity and household size
in Table~\ref{tab:cluster_summary} cover less than half of a cluster's
household-days, except for the country of the very small Cluster 7, so they
describe the most frequent profile within a cluster rather than a typical
member.
The modes of the remaining variables are generally larger, either because the
variable has only two categories, as for employment or student status, or
because one category dominates the whole sample, as for households without
young children or with two or more adults, or for the job type, which does
not apply to people not in work.
Household composition varies little between clusters, with one exception.
In every cluster the modal number of young children is zero and the modal
number of adults two or more, and in all but one the modal household size is
two persons.
The exception is Cluster 3, the largest and least demanding, whose modal
household has a single member (31\%) and in which two or more adults are
present in 66\% of household-days, against 75 to 87\% in the other clusters, a
first sign of the role of the number of adults examined in
Section~\ref{sec:drivers}.
The clusters differ more in the situation of the first-listed diarist.
In Clusters 2 and 4, whose moderate peaks fall in the late morning and around
midday, the modal diarist neither works nor studies and is retired.
Cluster 5, whose demand peaks in the late evening, is the only cluster whose
modal job type is a valid code (employee, 48\%), and its modal diarist is in
full-time employment and its modal day a Sunday.
The diarists of Clusters 1 and 6, with sharp afternoon peaks, are mixed: in
Cluster 1 the modal diarist neither works nor studies (49\%) and is retired
(36\%), in Cluster 6 the modal diarist works or studies (47\%) and is in
full-time employment (39\%).

Items that do not apply or have no answer play no part in forming the
clusters, but they shape some of the modal categories.
Among the variables of Table~\ref{tab:cluster_summary}, the code for an item
that does not apply is the modal value only for the job type
(\texttt{IND6\_1}), in seven of the eight clusters, and its share, from 47 to
61\%, is highest in Clusters 2 and 4, whose modal diarist is retired.
Among the variables not shown, it is also modal in every cluster for contract
type (\texttt{IND44}), likewise asked only of employees.
The missing code is modal in every cluster except Cluster 7 for household
income (\texttt{HHQ9\_1}), mainly because income is absent for Spain, Hungary,
Italy and the Netherlands, and in Cluster 4 for home ownership
(\texttt{HHQ5}), since 39\% of that cluster's household-days come from Poland,
where home ownership is not available (Section~\ref{sec:harmonisation}).
In each case the codes are structural or follow from the national
questionnaire, and they repeat information already carried by employment and
country.

\begin{figure}[htbp]
    \centering
    \includegraphics[width=0.95\textwidth]{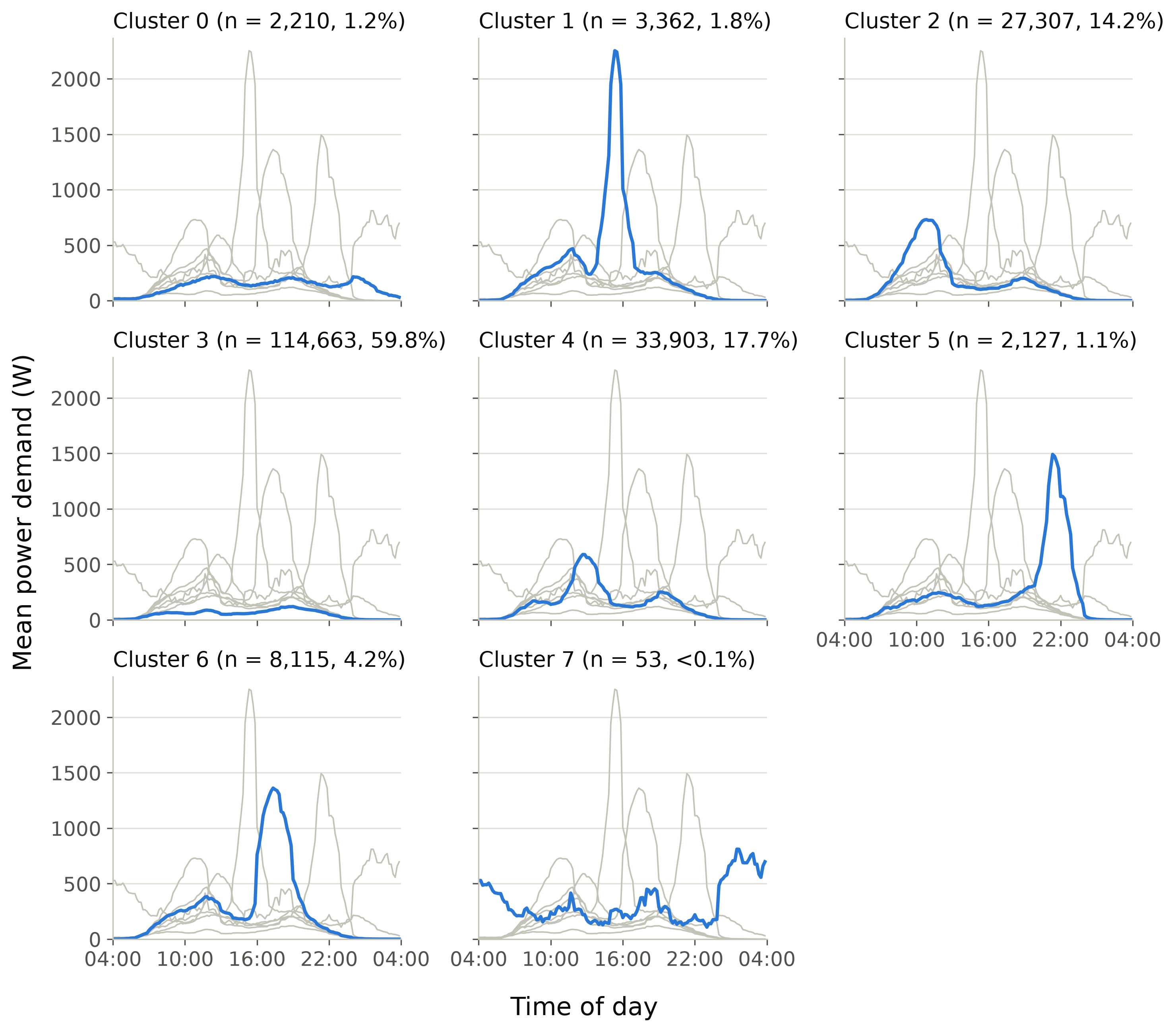}
    \caption{Mean 10-minute activity-associated appliance load of the eight
             global clusters over the HETUS diary day, which runs from 04:00
             to 04:00 on the next day. Each panel shows one cluster (blue)
             against the mean profiles of the other seven (grey), with its
             size and share of household-days in the title.}
    \label{fig:energy_profiles}
\end{figure}

Figure~\ref{fig:energy_profiles} shows the mean profile of each cluster over
the diary day, and four kinds of profile stand out.
The largest cluster (Cluster 3, 60\% of household-days) has a low, flat
profile and the lowest daily energy (1.2~kWh).
The mean profiles of Clusters 4 and 2 (together 32\%) have moderate peaks of
0.59 and 0.73~kW around midday and in the late morning, near 12:40 and 10:50,
and these clusters use 3.4 and 4.0~kWh per day.
Three smaller clusters (together 7.1\%) combine high daily energy, 5.7 to
6.9~kWh, with a single pronounced peak in the mean profile: 2.25~kW near 15:20
in Cluster 1, 1.36~kW near 17:20 in Cluster 6 and 1.49~kW near 21:20 in
Cluster 5, which stay above half their maximum for 70, 180 and 140 minutes.
Two small clusters stand apart: Cluster 0 (1.2\%), whose moderate demand is
spread over the day and continues past midnight, staying above half its
maximum for 1{,}010 minutes, and Cluster 7 (53 household-days), whose demand
is highest at night, with a mean of 0.67~kW between midnight and 04:00, and
whose daily energy, 7.8~kWh, is the highest of all.
Because individual household-days peak at different times, the peaks of the
mean profiles, which are the sample-coincident peaks of the clusters
(Section~\ref{sec:peaks}), are lower than the mean daily peaks of
Table~\ref{tab:cluster_summary}.
The mean profile reaches 79\% of the mean daily peak in Cluster 1, so the
peaks of its members largely coincide, against 46 to 55\% in Clusters 2, 4,
5, 6 and 7, 19\% in Cluster 0 and 16\% in Cluster 3.
The times of these maxima need not match the circular mean peak times in
Table~\ref{tab:circular_stats}, which describe when individual household-days
peak and quantify the differences in timing.

\begin{table}[htbp]
    \centering
    \caption{Circular statistics of the peak time in the eight global
             clusters, with the maximum of each cluster's mean profile (its
             sample-coincident peak, Section~\ref{sec:peaks}), the time at
             which it occurs, and its ratio to the mean daily peak (the
             coincidence factor of the sample, CF). Mean peak times are clock
             times, and $\sigma_\mathrm{circ}$ is given in hours and minutes.}
    \label{tab:circular_stats}
    \small
    \begin{adjustbox}{max width=\textwidth}
    \begin{tabular}{cccccc>{\raggedright\arraybackslash}p{4.6cm}}
        \toprule
        \textbf{Cl.} & \textbf{Size} & \textbf{Mean peak} &
        \textbf{$\sigma_\mathrm{circ}$} &
        \textbf{Sample-coincident} & \textbf{CF} &
        \textbf{Profile} \\
         & & \textbf{time} & & \textbf{peak} & & \\
        \midrule
        0 & 2{,}210 & 16:22 & 5~h 43~min & 219~W at 12:30 & 0.19 &
            Moderate demand spread over the day and continuing past midnight \\
        1 & 3{,}362 & 15:21 & 1~h 07~min & 2{,}253~W at 15:20 & 0.79 &
            High demand, sharp mid-afternoon peak \\
        2 & 27{,}307 & 11:42 & 3~h 43~min & 731~W at 10:50 & 0.52 &
            Moderate demand, late-morning peak \\
        3 & 114{,}663 & 15:20 & 5~h 33~min & 120~W at 19:00 & 0.16 &
            Lowest demand, flat profile, largest cluster \\
        4 & 33{,}903 & 13:59 & 3~h 47~min & 590~W at 12:40 & 0.46 &
            Moderate demand, midday peak \\
        5 & 2{,}127 & 21:33 & 1~h 56~min & 1{,}492~W at 21:20 & 0.55 &
            High demand, late-evening peak \\
        6 & 8{,}115 & 17:22 & 1~h 39~min & 1{,}362~W at 17:20 & 0.50 &
            High demand, late-afternoon peak \\
        7 & 53 & 23:26 & 8~h 09~min & 811~W at 01:30 & 0.53 &
            Highest daily energy, peaking at night, very small cluster \\
        \bottomrule
    \end{tabular}
    \end{adjustbox}
\end{table}

Peak times spread widely within the clusters (Table~\ref{tab:circular_stats}).
The circular standard deviation of the peak time ranges from 1~h 07~min in
Cluster 1 to 5~h 43~min in Cluster 0 and 8~h 09~min in the 53 household-days
of Cluster 7, and its mean weighted by household-days is 4.69~h, dominated by
the 5~h 33~min of the largest cluster.
Three clusters, 1, 5 and 6, have peak times that spread by two hours or less,
and together they hold 7.1\% of household-days.
Whether such clusters appear at all depends on the modelling choices,
however.
In 71\% of the runs of the uncertainty analysis no global cluster meets the
two-hour threshold, and where one does it holds at most 16\% of
household-days, whereas the weighted mean spread lies between 4.7 and 5.1~h
in nine runs out of ten (Section~\ref{sec:gsa_results}).
Peak times are therefore widely spread within the clusters under every
setting, and the paper draws no conclusion from the clusters whose peaks are
concentrated at the canonical settings.
The 469 household-days without any at-home demand, all in Cluster 3 (0.4\% of
it), have no peak and are left out of its circular statistics.

The eight clusters account for about 21\% of the variance retained by the
principal components, so most of the variation between household-days lies
within clusters rather than between them, and the mean silhouette width of
0.16 confirms that the clusters overlap.
They summarise a continuum of profiles rather than separating distinct types.
The partition is nevertheless reproducible at fixed settings.
Over the ten half-samples, the adjusted Rand index (Section~\ref{sec:validation})
between the refitted and
the full-data solutions averages 0.82 (0.67 to 0.92).
By the criteria of Section~\ref{sec:validation}, Cluster 3 is highly stable
(mean Jaccard similarity 0.92), Clusters 2 and 7 are stable (0.82 and 0.84),
Clusters 0, 4 and 6 lie between 0.63 and 0.74, where a cluster indicates a
pattern in the data but its exact membership is doubtful, and Clusters 1 and 5
fall below 0.6 (0.57 and 0.41), Cluster 5 below the 0.5 at which a cluster
counts as dissolved.
Every cluster except Clusters 2 and 3 also falls to a Jaccard similarity of
0.5 or less in at least one half-sample.
The smaller high-demand profiles therefore recur under resampling, but which
household-days belong to them depends on the sample.
The stratified solutions are about as stable.
Over their half-samples the mean adjusted Rand index ranges from 0.60 to 0.95
(median 0.81, at least 0.70 in 41 of the 47), the silhouette width from 0.06
to 0.44 (median 0.20), and of their 233 clusters 100 are stable and 46
dissolve (Supplementary Section S9.3).

Other methods divide the same profiles differently.
K-means without the PCA step reproduces the global partition (adjusted Rand
index 0.90), Ward's clustering reproduces it in part (0.40) and the Gaussian
mixture hardly at all (0.04).
The profiles therefore form a continuum that K-means divides reproducibly but
in which no grouping stands out that every method would find.
Over the runs of the uncertainty analysis, moreover, the global partition of a
run agrees with the canonical one at a median adjusted Rand index of 0.32
(0.13 to 0.60 in nine runs out of ten), and the sensitivity analysis
attributes most of the disagreement to diarist coverage
(Section~\ref{sec:gsa_results}).
The archetypes therefore describe the reconstruction at its reported settings
rather than a classification of households that the data fix.
What recurs across the choices is the low-demand cluster, which holds 60\% of
household-days in the canonical run and 35 to 73\% in nine runs out of ten,
the wide spread of peak times within every cluster, and the timing of the
evening peak (Section~\ref{sec:gsa_results}).

The global clusters differ strongly in daily energy, with a one-way ANOVA
giving $F = 45{,}629.2$ ($p \approx 0$).
At the same time, the PCA structure of the profiles
(Section~\ref{sec:pca}) shows that the dominant mode of variation across
households is the timing of their peaks rather than their overall level of
consumption, which is why the cluster boundaries mainly follow when
households peak.
The two observations are compatible.
The axis of variation that K-means responds to and the separation of the
resulting clusters on another metric, total energy, are different questions,
and with this many household-days even a difference in magnitude that is
secondary to the main organising structure is highly significant.
The global clusters are therefore informative on both counts: they separate
households primarily by timing, and they also differ significantly in
magnitude.

For this reason the case for stratifying the analysis by day type and country
does not rest on a failure of the global solution.
It rests on two other considerations.
Stratifying removes day type and country as confounders that the global
solution pools together, so that the dominant variation within each stratum
reflects behavioural differences within it.
More concretely, the stratified solutions reveal sociodemographic associations
with larger effect sizes, modestly so by day type and clearly so by country.
The strongest association at the global level, with the number of adults
(\texttt{HHC5}, $V = 0.177$, Section~\ref{sec:global_drivers}), stays within
the weak band, whereas employment or student status reaches the moderate band
on working days and the number of adults the relatively strong band in two
individual countries
(Sections~\ref{sec:daytype_drivers} and~\ref{sec:country_drivers}).

\subsection{Working and non-working days}
\label{sec:daytype_results}

Separating working days (100{,}046 household-days) from non-working days
(91{,}694), which together cover all 191{,}740 household-days, and repeating
the elbow procedure gives $K = 4$ for working days, the fallback value, and
$K = 5$, a detected knee, for non-working days.
Both solutions separate clusters that differ strongly in energy, with
$F = 45{,}863.6$ for working days and $F = 38{,}214.8$ for non-working days.
The numbers of clusters are not read as measures of behavioural diversity.
Within countries, working days have more clusters than non-working days in
five countries, fewer in four and as many in six, and the fallback $K = 4$ is
used in 11 of the 30 combinations of country and day type.

\begin{figure}[htbp]
    \centering
    \includegraphics[width=0.95\textwidth]{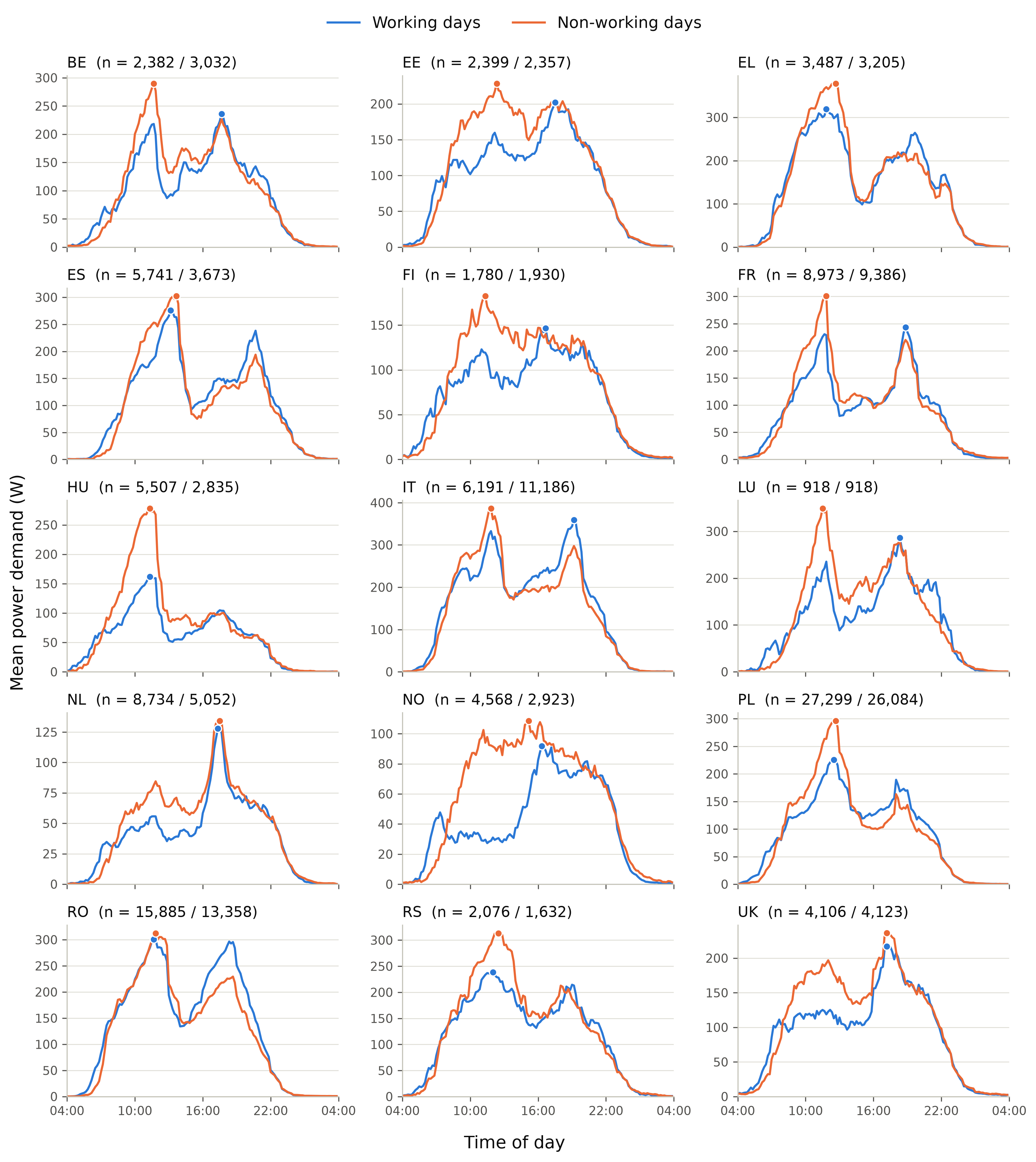}
    \caption{Mean activity-associated appliance load per household on working
             days (blue) and non-working days (orange) in each country, over
             the HETUS diary day from 04:00 to 04:00. Dots mark the maximum of
             each mean profile, the sample-coincident peak of
             Section~\ref{sec:peaks}. Each
             panel has its own vertical scale, and $n$ gives the numbers of
             working and non-working household-days.}
    \label{fig:daytype_profiles}
\end{figure}

Comparing the two day types tests an intuitive assumption about occupancy and
peak demand.
Occupancy-based reasoning holds that more people at home means more
simultaneous appliance use and therefore a higher peak, so non-working days,
which typically bring more time at home, should show higher peaks than working
days.
Occupancy can act, however, on three quantities that need not move together:
the energy used over the day, the peak of each household, and the
sample-coincident peak of a group of household-days, which measures how far
their demand aligns in time (Section~\ref{sec:peaks}).
Table~\ref{tab:daytype_peaks} compares them country by country, and
Figure~\ref{fig:daytype_profiles} shows the mean profiles behind them.

Daily energy is higher on non-working days in 12 of the 15 countries, by 2 to
43\% (Supplementary Figure S12), with the largest increases in Norway (43\%), Hungary (33\%), Estonia
(20\%) and Finland (19\%).
The mean daily peak changes much less.
It is higher on non-working days in nine countries, by no more than 8\%, and
lower in the other six (Greece, Spain, France, Italy, Poland and Romania), by
2 to 8\%, and in Norway, for instance, energy rises by 43\% but the mean daily
peak by only 4\%.
On average, households' own peaks thus do not rise on non-working days, even
where their energy use does.
Over the runs of the uncertainty analysis, however, the largest change of the
mean daily peak over the countries is 7 to 20\% (5th to 95th percentile), and
the sensitivity analysis attributes it mostly to diarist coverage and to the
power of laundry and ironing (Section~\ref{sec:gsa_results}), so the stability
of households' own peaks belongs to the canonical settings rather than to
every choice.

\begin{table}[htbp]
\centering
\small
\caption{Peak demand on working (WD) and non-working days (NWD) by country.
         The sample-coincident peak is the maximum of the mean profile per
         household (Equation~\eqref{eq:coincident_peak}), given with its clock
         time, and CF is the coincidence factor of the sample
         (Section~\ref{sec:peaks}). The last two columns give the change from
         working to non-working days in the mean daily peak
         (Equation~\eqref{eq:mean_daily_peak}) and in daily energy. Country
         codes as in Table~\ref{tab:hetus_coverage}.}
\label{tab:daytype_peaks}
\begin{adjustbox}{max width=\textwidth}
\begin{tabular}{lccrccrr}
\toprule
 & \multicolumn{3}{c}{\textbf{Sample-coincident peak}} &
   \multicolumn{2}{c}{\textbf{CF}} &
   \multicolumn{2}{c}{\textbf{Change (\%)}} \\
\cmidrule(lr){2-4}\cmidrule(lr){5-6}\cmidrule(lr){7-8}
 & \textbf{WD} & \textbf{NWD} & \textbf{Change} & & &
   \textbf{Mean daily} & \textbf{Daily} \\
\textbf{Country} & \textbf{W (time)} & \textbf{W (time)} & \textbf{(\%)} &
\textbf{WD} & \textbf{NWD} & \textbf{peak} & \textbf{energy} \\
\midrule
BE & 236 (17:40) & 290 (11:40) & $+$22.5 & 0.185 & 0.215 & $+$5.4 & $+$9.4 \\
EE & 202 (17:30) & 228 (12:20) & $+$13.0 & 0.201 & 0.211 & $+$7.8 & $+$20.3 \\
EL & 319 (11:50) & 378 (12:40) & $+$18.5 & 0.226 & 0.274 & $-$2.0 & $+$2.3 \\
ES & 276 (13:10) & 302 (13:40) & $+$9.6 & 0.229 & 0.268 & $-$6.4 & $-$2.7 \\
FI & 147 (16:40) & 182 (11:20) & $+$24.4 & 0.148 & 0.174 & $+$5.9 & $+$19.5 \\
FR & 243 (18:50) & 301 (11:50) & $+$23.7 & 0.231 & 0.293 & $-$2.2 & $+$7.7 \\
HU & 162 (11:20) & 278 (11:20) & $+$71.6 & 0.219 & 0.358 & $+$5.2 & $+$33.2 \\
IT & 359 (19:10) & 386 (11:50) & $+$7.5 & 0.261 & 0.299 & $-$6.1 & $-$4.2 \\
LU & 287 (18:20) & 349 (11:30) & $+$21.8 & 0.196 & 0.223 & $+$6.8 & $+$14.1 \\
NL & 128 (17:20) & 134 (17:30) & $+$5.0 & 0.187 & 0.192 & $+$2.5 & $+$18.1 \\
NO & 92 (16:20) & 109 (15:10) & $+$18.3 & 0.121 & 0.137 & $+$4.3 & $+$43.3 \\
PL & 226 (12:30) & 296 (12:40) & $+$31.3 & 0.207 & 0.291 & $-$6.4 & $+$1.7 \\
RO & 301 (11:40) & 312 (11:50) & $+$3.9 & 0.231 & 0.261 & $-$8.2 & $-$9.1 \\
RS & 238 (12:00) & 313 (12:30) & $+$31.6 & 0.199 & 0.260 & $+$0.8 & $+$9.5 \\
UK & 217 (17:10) & 236 (17:10) & $+$8.8 & 0.182 & 0.189 & $+$5.2 & $+$16.5 \\
\bottomrule
\end{tabular}
\end{adjustbox}
\end{table}

The sample-coincident peak tells a different story.
It is higher on non-working days in all 15 countries, by 4\% in Romania to
72\% in Hungary, with a median of 18.5\%, and it rises even in Spain, Italy and
Romania, where daily energy falls.
Since the mean daily peak changes little, the coincidence factor rises with
the sample-coincident peak in every country, by less than 5\% in Estonia, the
Netherlands and the United Kingdom and by 13 to 63\% elsewhere, from 0.12 to
0.26 on working days to 0.14 to 0.36 on non-working days.
Figure~\ref{fig:daytype_profiles} shows where the difference arises.
On non-working days demand rises mainly between the late morning and the early
afternoon, while the evening is little changed or lower, and in 12 of the 15
countries the main peak falls around midday.
The largest increase, in Hungary, comes from a single-diarist country, where
the profile follows the presence of one person (Section~\ref{sec:survey}), but
rises of 22 to 32\% in Belgium, Finland, France, Luxembourg, Poland and Serbia
show that the effect is not confined to that survey design.

The two day types of a country hold partly different households, and in
Spain, Hungary and Italy, where each diarist kept a single diary day, entirely
different ones.
Among the households that kept diaries on both day types, 57{,}850 in the
other twelve countries, the sample-coincident peak rises from working to
non-working days in all twelve, with a 95\% interval above zero in nine.
In the Netherlands, Romania and the United Kingdom it rises by 0.5 to 4.3\%,
and the interval includes zero.
In every country the change among all household-days lies within the interval
of the paired change, and the medians over the countries agree (20.2 and
20.3\%), so the difference between the households of the two samples does not
drive the result (Supplementary Section S9.1).
The mean daily peak of the same households changes far less, by $-7.9$\% in
Romania to $+8.1$\% in Estonia, and in Belgium, Estonia, Finland and
Luxembourg the sample-coincident peak of the paired households moves from the
evening of working days (16:40 to 18:20) to midday on non-working days (11:20
to 12:20).
Pooled over the twelve countries, the paired rise is 22.8\% (20.7 to 25.1\%),
below the 30.8\% of all household-days, because the pooled samples hold the
countries in different proportions on the two day types, so the rise is
stated here by country.
With the weekday rule for every country, the paired rise is positive in ten
countries, with an interval above zero in nine.

In the canonical run, the occupancy-based expectation therefore holds for the
sample-coincident peak of the activity-associated load but not for the daily peaks of the
households themselves, which change little on average.
The difference lies in coincidence rather than intensity: households' own
peaks do not rise, but their demand at the time of the sample's peak does,
mostly around midday.
In 11 of the 15 countries the sample-coincident peak also rises more than
daily energy, so that demand on non-working days is more concentrated in time,
whereas in Estonia, the Netherlands, Norway and the United Kingdom it rises
less than energy, and the additional demand is spread over the day.
The day type stands in for time at home, which is not measured directly.

The result belongs to the activity-associated appliance load.
Lighting, which lies outside it, draws in the evening on every day,
so it lifts the evening of working days as much as that of non-working days
and dilutes the midday rise that the appliance load carries.
Over the runs of the uncertainty analysis, which add lighting, a base load and
the run-on of washing machines, the median rise of the sample-coincident peak
is 4\% ($-4$ to $+15$\% in nine runs out of ten), the rise is positive in 74\%
of the runs, and the sensitivity analysis attributes half of its variance to
lighting (Section~\ref{sec:gsa_results}).
With up to 15~W per household while lit the median rise is 11\%, and with 100
to 150~W it is $-0.5$\%.
The rise of 18.5\% of the canonical run, which leaves lighting out, lies at the
99th percentile of the runs.
By country, the sample-coincident peak rises in a median of 10 of the 15
countries per run (3 to 14 in nine runs out of ten), and in all 15 in 4.5\% of
the runs, 18\% of those with up to 15~W of lighting.
It rises in 98 and 93\% of the runs in Hungary and Greece, and in a quarter to
a half of them in Estonia, Italy, the Netherlands, Norway and Romania
(\path{tools/findings_over_runs.py} in the repository).

The day type also moves the peak.
On working days the mean profile of a country peaks in the late afternoon or
evening (16:20 to 19:10) in nine of the 15, whereas on non-working days it
peaks between 11:20 and 13:40 in twelve.
In Belgium, Estonia, Finland, France, Italy and Luxembourg the peak moves from
between 16:40 and 19:10 on working days to between 11:20 and 12:20 on
non-working days.
Greece, Hungary, Poland, Romania, Serbia and Spain peak around midday on both
day types, and the Netherlands, Norway and the United Kingdom in the
afternoon, between 15:10 and 17:30.
Over the runs the move persists most in France, whose peak lies in the late
afternoon or evening of working days and at midday on non-working days in
81\% of the runs, against 52 to 65\% in Belgium, Italy and Luxembourg and about
a third in Estonia and Finland, and the Netherlands and the United Kingdom
peak after 17:00 on both day types in 96\% of the runs or more.
In the canonical run, non-working days thus bring a higher sample-coincident
peak of the
activity-associated load, and in most countries more energy, in several of
them at a different time of day, while households' own peaks change little on
average.
Models of household demand should therefore treat day type as a question of
timing as well as of magnitude.

\subsection{Country-specific clustering}
\label{sec:country_results}

\begin{figure}[htbp]
    \centering
    \includegraphics[width=0.9\textwidth]{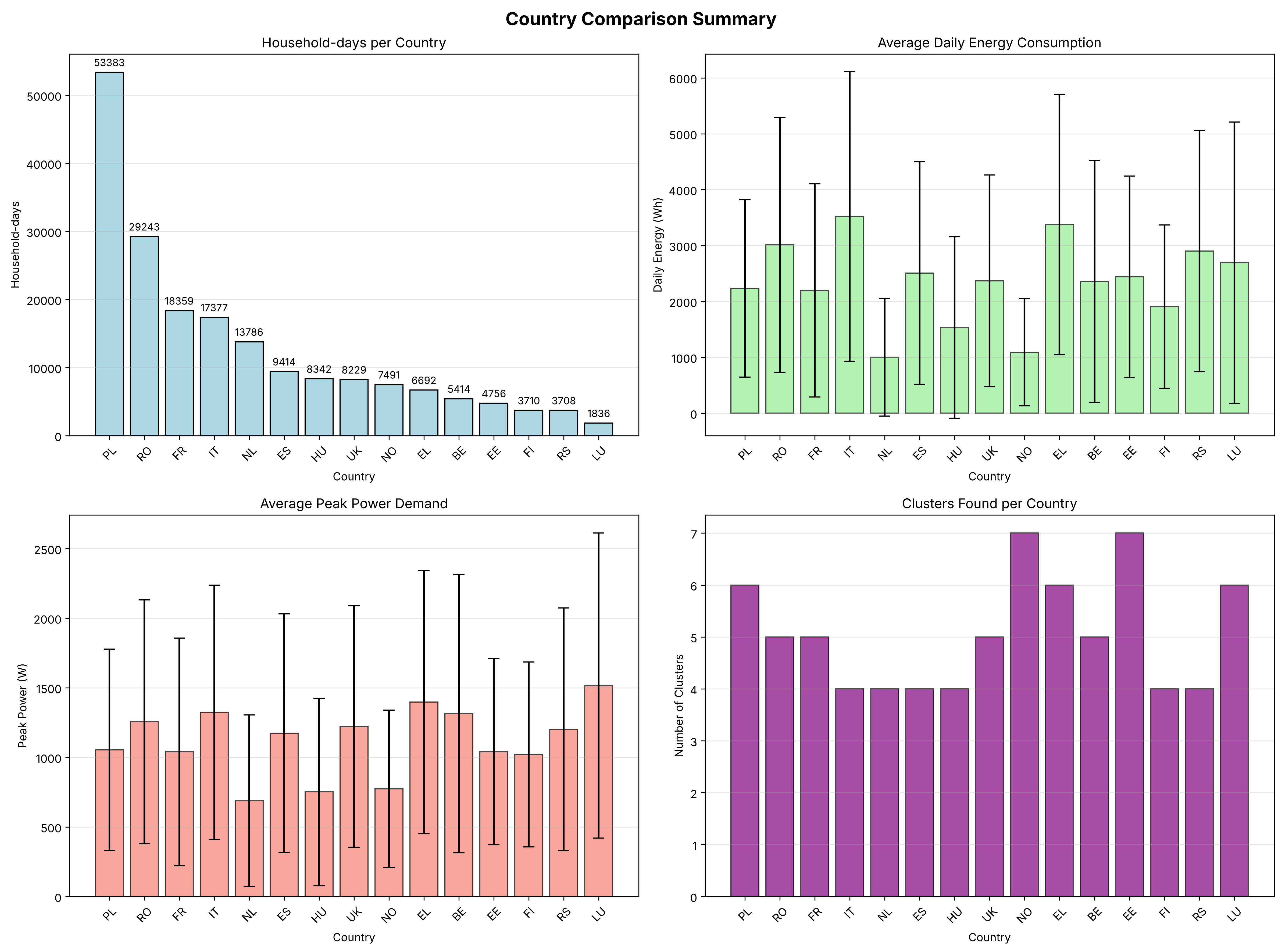}
    \caption{Country comparison: number of household-days, mean daily energy
             and mean daily peak of the activity-associated load, with error
             bars of one standard deviation, which extend below zero where the
             distribution is skewed, and the number of clusters $K$ of each
             country. Country codes as in Table~\ref{tab:hetus_coverage}.}
    \label{fig:country_comparison}
\end{figure}

Clustering each of the 15 countries separately gives $K$ between 4 and 7
(Figure~\ref{fig:country_comparison}), and every country solution separates
clusters that differ strongly in energy (for Poland, for example,
$F = 13{,}243.5$).
Six countries have $K = 4$ (Spain, Finland, Hungary, Italy, the Netherlands
and Serbia, where it is the fallback value in all but Finland and Hungary),
four have $K = 5$, Greece, Luxembourg and Poland have $K = 6$, and Estonia and
Norway $K = 7$.
As for the day types, these numbers are not read as measures of behavioural
diversity.
K-means also isolates small groups of outlying household-days: 45 of the 233
clusters of the stratified solutions contain fewer than 50 household-days, two
of the seven Estonian and two of the seven Norwegian clusters among them.
Such clusters are counted in $K$ but reported together with the largest
cluster of their solution (Section~\ref{sec:multilevel}).
Average daily energy varies by a factor of about 3.5 between countries, from
1.0~kWh in the Netherlands to 3.5~kWh in Italy, with Greece second at
3.4~kWh.
Peak power varies less, from 0.69~kW in the Netherlands to 1.52~kW in
Luxembourg, a factor of 2.2.

The low end of this range has an explanation in survey design that must be
considered before any behavioural one.
The three countries with the lowest daily energy, the Netherlands
(1.0~kWh), Norway (1.1~kWh) and Hungary (1.5~kWh), also have the three lowest
peak powers (0.69, 0.77 and 0.75~kW), and they are exactly the three in which
only one household member kept a diary (Section~\ref{sec:survey}).
In every other country, daily energy is at least 1.9~kWh and peak power at
least 1.02~kW.
Because the household profile in these three countries contains the at-home
activities of one person, its magnitude is not comparable with that of the
multi-diarist countries, and the factor of 3.5 overstates the behavioural
variation between countries.
Among the twelve multi-diarist countries the spread is narrower, from
1.9~kWh in Finland to 3.5~kWh in Italy, a factor of about 1.8.
The uncertainty and sensitivity analysis separates diary coverage from
behaviour.
With every diarist counted, the daily energy of the three single-diarist
countries is 0.45 of that of the others in the canonical run and 0.50 to 0.76
over the runs, most of which add a base load per household, whereas with the
first-listed diarist alone in every country it is 0.81 to 1.03
(Section~\ref{sec:gsa_results}), so most of the gap is diary coverage.
Because the mapping assigns the same power to an activity in every country
(Section~\ref{sec:mapping}), these differences arise only from what household
members record doing at home, when and for how long, and from how many of them
kept a diary, which varies between countries (34 to 71\% of household-days
have two or more diarists, Section~\ref{sec:survey}).
Differences in housing stock, in the ownership and efficiency of appliances
and in climate-driven heating and cooling are not represented
(Section~\ref{sec:limitations}).
Country multipliers of all powers, which give the countries different
appliances in the runs, carry at most 0.10 of the variance of
any output (Section~\ref{sec:gsa_results}).
The national magnitudes therefore reflect time use and survey design rather
than the national stock of appliances, and they are differences in the
activity-associated load of the survey samples, with the fieldwork years,
diary design and number of diarists of Table~\ref{tab:hetus_coverage}, which
the paper does not extrapolate to national populations.
Assessing the role of climate would require coupling the activity-based
profiles to a separate thermal model.

Table~\ref{tab:country_bands} gives the mean daily energy and the
sample-coincident peak per household of every country with their bands over
the runs of the uncertainty analysis.
The canonical run, the activity-associated load alone, gives 2.38~kWh per
household and day over all countries, and the runs give a median of
3.37~kWh (1.82 to 4.99~kWh), since most of them add a base load, lighting and
the run-on of washing machines.
The sample-coincident peak per household is 236~W in the canonical run and 145
to 355~W over the runs (median 237~W).
For the three single-diarist countries the canonical energy lies below the 5th
percentile of the runs, since a base load per household weighs more against
the activities of one diarist.

\begin{table}[htbp]
\centering
\caption{Mean daily energy and sample-coincident peak per household of every
         country over all days: the canonical run, and the median and 5th to
         95th percentile of the 4{,}096 runs of the uncertainty analysis,
         which add lighting, a base load and the run-on of washing machines
         to the activity-associated load and vary the other factors of
         Table~\ref{tab:factors}.}
\label{tab:country_bands}
\footnotesize
\begin{tabular}{lrrrrrr}
\toprule
 & \multicolumn{3}{c}{\textbf{Mean daily energy (kWh)}} & \multicolumn{3}{c}{\textbf{Sample-coincident peak (W)}} \\
\cmidrule(lr){2-4}\cmidrule(lr){5-7}
\textbf{Country} & \textbf{Canonical} & \textbf{Median} & \textbf{5th to 95th} & \textbf{Canonical} & \textbf{Median} & \textbf{5th to 95th} \\
\midrule
BE & 2.36 & 3.23 & 1.69 to 4.87 & 258 & 240 & 145 to 385 \\
EE & 2.44 & 3.14 & 1.59 to 4.85 & 200 & 214 & 125 to 335 \\
EL & 3.37 & 4.33 & 2.63 to 6.27 & 343 & 336 & 216 to 506 \\
ES & 2.51 & 3.42 & 1.77 to 5.31 & 284 & 264 & 156 to 448 \\
FI & 1.91 & 3.01 & 1.57 to 4.58 & 152 & 201 & 119 to 305 \\
FR & 2.20 & 3.11 & 1.77 to 4.63 & 266 & 252 & 158 to 392 \\
HU & 1.53 & 2.91 & 1.66 to 4.20 & 201 & 236 & 155 to 338 \\
IT & 3.52 & 3.65 & 1.65 to 6.29 & 367 & 288 & 152 to 555 \\
LU & 2.69 & 3.09 & 1.41 to 5.09 & 290 & 242 & 131 to 419 \\
NL & 1.00 & 2.51 & 1.32 to 3.70 & 130 & 194 & 121 to 273 \\
NO & 1.09 & 2.65 & 1.44 to 3.90 & 97 & 184 & 113 to 258 \\
PL & 2.23 & 3.32 & 1.88 to 4.88 & 260 & 252 & 157 to 390 \\
RO & 3.01 & 3.56 & 1.58 to 6.46 & 306 & 274 & 135 to 527 \\
RS & 2.90 & 3.85 & 2.19 to 5.78 & 268 & 271 & 168 to 420 \\
UK & 2.37 & 3.27 & 1.66 to 5.11 & 227 & 233 & 131 to 376 \\
\midrule
All countries & 2.38 & 3.37 & 1.82 to 4.99 & 236 & 237 & 145 to 355 \\
\bottomrule
\end{tabular}
\end{table}

The sample-coincident peak per household differs more between countries than
the mean daily peak.
It ranges from 97~W in Norway to 367~W in Italy, a factor of 3.8, against 2.2
for the mean daily peak, because the coincidence factor of the sample itself
varies between countries, from 0.13 in Norway and 0.15 in Finland to 0.27 in
Hungary and 0.28 in Italy.
The sample-coincident peak is thus between 13 and 28\% of the mean daily
peak, depending on the country, and a single coincidence factor would misstate
the alignment of demand in many of them.

The timing of the national peaks varies as much as their size.
Eleven countries peak between 11:20 and 13:10, whereas Estonia, the
Netherlands, Norway and the United Kingdom peak in the late afternoon,
between 16:20 and 17:30.
These pooled peak times combine working and non-working days, whose timing
differs in several countries (Section~\ref{sec:daytype_results}), but the
contrast persists within each day type for Hungary, which peaks at 11:20 on
both, and for the Netherlands and the United Kingdom, which peak after 17:00 on
both, possibly reflecting national differences in when the main meal is
prepared.
Over the runs of the uncertainty analysis only part of this division holds
(\path{tools/findings_over_runs.py}).
Estonia, the Netherlands, Norway and the United Kingdom peak between 15:00 and
23:00 in 99 to 100\% of the runs, at a median of 18:40, and in 94\% of the runs
the median peak time of the four is later than that of the other eleven.
Belgium, Greece, Hungary, Poland, Serbia and Spain peak between 10:00 and
14:00 in 93 to 100\% of the runs with less than 50~W of lighting per household
while lit, but in 43 to 80\% of those with more.
Finland, Italy and Luxembourg, by contrast, peak in the late afternoon or
evening in most runs even with little lighting (68 to 79\% of those below
50~W), and France and Romania peak at midday in 65 and 47\% of them, so the
midday peaks of these five countries belong to the canonical settings rather
than to every choice.
National time-use cultures thus appear to shape the daily curve of the
activity-associated load, most clearly in the late peaks of Estonia, the
Netherlands, Norway and the United Kingdom, and a single European profile
would misrepresent the timing of demand in several countries.

\subsection{Sociodemographic drivers of cluster separation}
\label{sec:drivers}

The clusters found at each level can now be related to the background
variables.
This subsection reports the bias-corrected Cram\'er's $V$
(Equation~\eqref{eq:cramers_v}, Section~\ref{sec:validation}) for every
variable at every level of stratification, with records coded $-98$ or $-99$
excluded (Section~\ref{sec:missing}).
The plain $V$ differs from it by less than 0.002 on the global partition and
gives the same strongest variable in all 48 solutions.

\subsubsection{Global level}
\label{sec:global_drivers}

At the global level, no variable reaches the moderate band.
The number of adults (\texttt{HHC5}, $V = 0.177$), employment or student
status (\texttt{DDV6}, $V = 0.167$) and country ($V = 0.139$) are weak, and
home ownership (\texttt{HHQ5}) and job type (\texttt{IND6\_1}) fall just below
the weak band ($V = 0.099$ and $0.094$) (Table~\ref{tab:global_chi2}).
All 16 variables are significant ($p < 0.001$, given the sample size), so
significance alone cannot distinguish between them.
That no variable reaches even a moderate effect is consistent with a global
solution organised mainly by the timing of peaks rather than by
sociodemographic composition (Section~\ref{sec:global}), and it motivates the
stratified analysis.

\begin{table}[htbp]
\centering
\caption{Association of the background variables with the global $K = 8$
         solution, ranked by the bias-corrected Cram\'er's $V$
         \citep{bergsma2013}, with records coded $-98$ or $-99$ excluded:
         Chi-squared statistic and degrees of freedom, corrected $V$ with its
         95\% interval from resampling households (their household-days
         together), its mean over 50 draws of one household-day per
         household, and $V$ with missing answers as a category of their own.
         All $p$-values of the background variables are below 0.001. The
         number of diarists of the
         household-day is entered as a variable of its own, and the number of
         adults is tested again within each number of diarists (the pooled
         value weights the three by their household-days).}
\label{tab:global_chi2}
\resizebox{\textwidth}{!}{%
\begin{tabular}{lrrrcrrl}
\toprule
\textbf{Variable} & \textbf{$\chi^2$} & \textbf{dof} & \textbf{Corrected} &
\textbf{95\% interval,} & \textbf{One day per} & \textbf{Missing as} &
\textbf{Effect size} \\
 & & & \textbf{$V$} & \textbf{households} & \textbf{household} &
\textbf{a category} & \\
\midrule
Number of adults (HHC5) & 5{,}983 & 7 & 0.177 & 0.172 to 0.181 & 0.195 & -- & Weak \\
Employment or student status (DDV6) & 4{,}979 & 7 & 0.167 & 0.161 to 0.172 & 0.166 & 0.124 & Weak \\
Country & 26{,}040 & 98 & 0.139 & 0.137 to 0.141 & 0.130 & -- & Weak \\
Home ownership (HHQ5) & 1{,}179 & 7 & 0.099 & 0.092 to 0.107 & 0.078 & 0.111 & Negligible \\
Job type (IND6\_1) & 817 & 7 & 0.094 & 0.086 to 0.101 & 0.084 & 0.067 & Negligible \\
Household size (HHC1) & 6{,}087 & 28 & 0.089 & 0.087 to 0.092 & 0.100 & -- & Negligible \\
Main activity status (INC4\_1) & 9{,}539 & 49 & 0.085 & 0.084 to 0.087 & 0.076 & 0.085 & Negligible \\
Educational attainment (IND22\_1) & 7{,}407 & 105 & 0.078 & 0.077 to 0.080 & 0.078 & 0.104 & Negligible \\
Age group (INC2) & 6{,}604 & 98 & 0.070 & 0.068 to 0.072 & 0.070 & -- & Negligible \\
Sex (INC1) & 452 & 7 & 0.048 & 0.043 to 0.054 & 0.046 & -- & Negligible \\
Day of the week (DDV1) & 2{,}633 & 42 & 0.047 & 0.046 to 0.049 & 0.046 & 0.044 & Negligible \\
Household income (HHQ9\_1) & 1{,}011 & 28 & 0.044 & 0.042 to 0.048 & 0.045 & 0.035 & Negligible \\
Contract type (IND44) & 103 & 7 & 0.038 & 0.032 to 0.046 & 0.038 & 0.116 & Negligible \\
Persons aged 7--17 (HHC4) & 489 & 14 & 0.035 & 0.032 to 0.040 & 0.042 & -- & Negligible \\
Persons aged under 7 (HHC3) & 190 & 14 & 0.021 & 0.019 to 0.028 & 0.022 & -- & Negligible \\
Season (DDV3) & 123 & 21 & 0.013 & 0.012 to 0.018 & 0.012 & 0.011 & Negligible \\
\addlinespace
Number of diarists, not a background variable & -- & -- & 0.261 & 0.258 to 0.264 & 0.258 & -- & Moderate \\
\multicolumn{8}{l}{Number of adults (HHC5) within each number of diarists} \\
\quad one diarist (107{,}330 household-days) & -- & -- & 0.021 & 0.014 to 0.028 & 0.011 & -- & Negligible \\
\quad two diarists (60{,}150 household-days) & -- & -- & 0.034 & 0.026 to 0.043 & 0.033 & -- & Negligible \\
\quad three or more (24{,}260 household-days) & -- & -- & 0.020 & 0.005 to 0.039 & 0.009 & -- & Negligible \\
\quad pooled & -- & -- & 0.025 & -- & -- & -- & Negligible \\
\bottomrule
\end{tabular}}
\end{table}

The associations do not depend on treating household-days as independent
(Table~\ref{tab:global_chi2}).
Resampling households gives narrow intervals, and $V$ on one household-day per
household keeps the order of the variables.
Over all 48 solutions, the strongest variable is the same with the plain $V$,
the corrected $V$ and $V$ on one household-day per household, and the rank
correlation of the plain and the corrected $V$ over the variables is 0.87 or
more (median 0.99).
Missing answers as a category of their own change the strongest variable in 4
of the 48 solutions, and raise $V$ for home ownership, which four countries did
not collect (from 0.099 to 0.111), and for contract type, which Norway did not
collect (from 0.038 to 0.116), so that the missing category partly stands for
country.
The number of diarists of the household-day, a feature of the survey design
rather than of the household, is associated with the global partition more
strongly than any background variable ($V = 0.261$), and within each number of
diarists the association of the number of adults nearly vanishes (0.021 with
one diarist, 0.034 with two and 0.020 with three or more, 0.025 pooled).
Section~\ref{sec:country_drivers} takes this up.

In a run of version 1.0.0 of the pipeline in which the 16
variables were added to the clustering features as one-hot columns, the effect
sizes were very similar at every level: across the 684 combinations of stratum
and variable the median ratio of $V$ without and with the variables in the
features was 0.97 (interquartile range 0.92 to 1.03), and the strongest
variable was the same in 46 of the 48 strata.
The corrections of version 1.1.0 changed the global effect sizes by at most
0.02, so this conclusion is unlikely to change, but the run has not been
repeated on the present version.

\subsubsection{Day-type level}
\label{sec:daytype_drivers}

Table~\ref{tab:daytype_chi2} reports the same analysis for the working-day
and non-working-day solutions, and the pattern is markedly asymmetric.
Employment or student status (\texttt{DDV6}) is the strongest driver on
working days ($V = 0.206$, moderate) but negligible on non-working days
($V = 0.062$).
Whether someone works or studies shapes the constraints on their working-day
schedule, and it carries little information once that constraint is absent.
The job type (\texttt{IND6\_1}) and main activity (\texttt{INC4\_1}) of the
first-listed diarist follow the same pattern, weak on working days
($V = 0.157$ and $0.144$) and negligible on non-working days, as do
educational attainment (\texttt{IND22\_1}) and age group (\texttt{INC2}),
which are weak on working days ($V = 0.115$ and $0.103$) and negligible on
non-working days.
The number of adults (\texttt{HHC5}) is more stable, weak on both day types
($V = 0.177$ and $0.198$), and it is the strongest driver on non-working
days.
Country is the second-strongest driver on both, and household size
(\texttt{HHC1}) is just weak on both ($V = 0.104$ and $0.103$).
All 16 variables are significant in the global and non-working-day solutions
($p < 0.001$), and on working days all but sex ($p = 0.011$) and contract type
($p = 0.42$).

\begin{table}[htbp]
\centering
\small
\caption{Bias-corrected Cram\'er's $V$ for the working-day and
         non-working-day solutions, ranked by the working-day effect size, with
         $-98$ and $-99$ excluded throughout. The table shows the variables
         that reach at least the weak band on one of the two day types. Results
         for all 16 variables are available from the repository.}
\label{tab:daytype_chi2}
\begin{tabular}{lrlrl}
\toprule
\textbf{Variable} & \multicolumn{2}{c}{\textbf{Working days}} & \multicolumn{2}{c}{\textbf{Non-working days}} \\
 & \textbf{$V$} & \textbf{Effect size} & \textbf{$V$} & \textbf{Effect size} \\
\midrule
Employment or student status (DDV6) & 0.206 & Moderate & 0.062 & Negligible \\
Country & 0.184 & Weak & 0.142 & Weak \\
Number of adults (HHC5) & 0.177 & Weak & 0.198 & Weak \\
Job type (IND6\_1) & 0.157 & Weak & 0.036 & Negligible \\
Main activity status (INC4\_1) & 0.144 & Weak & 0.070 & Negligible \\
Educational attainment (IND22\_1) & 0.115 & Weak & 0.069 & Negligible \\
Household size (HHC1) & 0.104 & Weak & 0.103 & Weak \\
Age group (INC2) & 0.103 & Weak & 0.075 & Negligible \\
\bottomrule
\end{tabular}
\end{table}

\subsubsection{Country level}
\label{sec:country_drivers}

Across the 15 country-specific solutions the picture sharpens further
(complete results in the repository, Code and Data Availability).
The number of adults (\texttt{HHC5}) is the most consistent driver.
It is the strongest variable in 11 of the 12 countries in which several
household members kept a diary, and second in France, by 0.001, with a median
$V$ of 0.189 over all 15, ranging from negligible in Norway ($V = 0.000$ after
the bias correction, 0.026 without it, not significant) to relatively strong
in Italy ($V = 0.345$) and Greece ($V = 0.342$), and it reaches at least the
moderate band in 7 of the 15 (Italy, Greece, Romania, Serbia, Finland, Spain
and France).
It is negligible only in Hungary, the Netherlands and Norway, the three
countries in which one household member kept a diary.
Where several members keep diaries, a household with more adults usually
contributes more diaries, and so more at-home activities, to its profile, and
the checks of Section~\ref{sec:global_drivers} show that this is what the
association measures.
Within each number of diarists the association of the number of adults nearly
vanishes on the global partition, and over the 39 solutions with households of
several diarists its pooled value has a median of 0.037 and is at most 0.090,
against a median of 0.204 overall.
The sensitivity analysis gives the same answer: with the first-listed diarist
alone, the number of adults leads none of the 48 solutions, against 26 to 39
with every diarist counted (Section~\ref{sec:gsa_results}).
The association of the number of adults with the profiles is therefore an
effect of adding up the activities of the members of a household rather than
a sign of a different daily schedule.

The role of employment or student status (\texttt{DDV6}) varies widely
between countries.
It is relatively strong in Hungary ($V = 0.336$, second only to sex there) and
moderate in Norway ($V = 0.238$, the strongest driver there) and France
($V = 0.224$, narrowly ahead of the number of adults at 0.223), weak in
Greece, Finland, the Netherlands, Poland and Serbia, and negligible in
Belgium, Estonia, Italy, Romania and the United Kingdom, while it is not
available for Spain and Luxembourg.
Two of the three countries in which it is at least moderate are single-diarist
countries, where a person-level attribute describes the whole profile, as for
sex below.
Separating the two day types within each country shows that the effect
belongs to working days.
On working days employment or student status reaches at least the moderate
band in 7 of the 13 countries (median $V = 0.247$), among them the
multi-diarist Greece, Finland, France and Poland, whereas on non-working days
it does so only in Hungary (median $V = 0.088$).
Household size (\texttt{HHC1}) and age group (\texttt{INC2}) are again weak.
Household size reaches the moderate band only in Italy ($V = 0.213$), with a
median $V$ of 0.117, and age group in none of the 15 countries (median
$V = 0.109$).
Home ownership (\texttt{HHQ5}) has valid data in only 11 of the 15 countries
and is negligible in all of them except France ($V = 0.141$), with a median
$V$ of 0.066.

Sex (\texttt{INC1}) is at most weakly associated with cluster membership in
most countries (median $V = 0.084$) but moderate or strong in three: Hungary
($V = 0.423$, strong, the strongest driver of any variable there), the
Netherlands ($V = 0.232$, moderate, also the strongest there) and Norway
($V = 0.218$, moderate).
Of the remaining 12 countries, it is weak in four (Serbia, Greece, Italy and
France) and negligible in eight.
These three are exactly the countries in which only one household member kept
a diary (Section~\ref{sec:survey}).
There the household profile is one person's activity profile, so a personal
attribute such as sex can shape it directly, whereas in multi-diarist
countries the profile pools several members while sex is recorded for the
first-listed one only (Section~\ref{sec:socio}), which dilutes any
association.
The pattern is therefore at least as consistent with this difference in survey
design as with a gendered division of domestic activity specific to these
countries, and the data cannot separate the two explanations.
The sensitivity analysis points the same way: with the first-listed diarist
alone in every country, sex becomes the strongest correlate of the global
solution in 2{,}046 of 2{,}048 runs, with $V$ between 0.33 and 0.42
(Section~\ref{sec:gsa_results}).
The profile of one person is associated with that person's sex more strongly
than any household characteristic is with the profile of a household.

Taken together, the number of adults (\texttt{HHC5}) is the variable most
consistently associated with cluster membership across levels of
stratification.
Of the 48 strata analysed, it is at least weak in all 39 that are pooled or
come from multi-diarist countries (the 12 country solutions and their 24
combinations with day type among them), and at least moderate in 20, against
3 for household size and none for age group, and the association is that of
the number of diaries combined in a household profile.
Employment or student status (\texttt{DDV6}) matters where and when it
constrains the diarist's schedule, reaching a moderate effect on working days,
both in the pooled solution and within most countries, and at most a weak one
on non-working days, Hungary excepted.
Household size and age group are weak to negligible in most strata, home
ownership is not a meaningful driver on this evidence, and sex reaches a
moderate or strong effect only in the three single-diarist countries, where it
coincides with survey design.

\subsection{Robustness and sources of variability}
\label{sec:gsa_results}

Table~\ref{tab:outputs} gives the twelve outputs of Section~\ref{sec:gsa} at
the canonical settings and over the 4{,}096 runs.
The outputs are far from Gaussian (Supplementary Section S4).
Diarist coverage splits the results on drivers into two modes, the share of
household-days in clusters whose peak times spread by two hours or less is
zero in 71\% of the runs, and the comparisons with the measured profiles have
long tails.
Leaving aside the agreement of the canonical partition with itself, the
canonical run lies outside the central 90\% of the runs for six of the
outputs, mostly because it adds no load to the activity-associated one.
Its rise of the sample-coincident peak exceeds that of 99\% of the runs, and
its strongest association, its ratio of single- to multi-diarist energy and
its three agreements with the measured profiles fall below those of 98\% of
the runs or more.

\begin{table}[htbp]
\centering
\caption{Outputs of the uncertainty analysis (Section~\ref{sec:gsa}) at the
         canonical settings and over the 4{,}096 runs. The percentile of the
         canonical value is the share of runs below it, ties counted half.}
\label{tab:outputs}
\footnotesize
\setlength{\tabcolsep}{4pt}
\begin{tabular}{lrrrr}
\toprule
\textbf{Output} & \textbf{Canonical} & \textbf{Percentile} & \textbf{Median} & \textbf{5th to 95th} \\
 & & \textbf{of canonical} & & \textbf{percentile} \\
\midrule
Y1 Share in the low-demand cluster & 0.598 & 64 & 0.554 & 0.353 to 0.728 \\
Y2 Share in clusters with concentrated peaks & 0.071 & 91 & 0.000 & 0.000 to 0.093 \\
Y2b Weighted mean spread of peak time (h) & 4.69 & 7 & 4.88 & 4.67 to 5.09 \\
Y3 Change in sample-coincident peak (\%) & 18.53 & 99 & 4.19 & $-$3.75 to 15.11 \\
Y4 Largest change in mean daily peak (\%) & 8.23 & 11 & 11.15 & 6.75 to 20.16 \\
Y5 Strongest association ($V$) & 0.177 & 2 & 0.283 & 0.186 to 0.411 \\
Y6 Solutions led by the number of adults & 33 & 70 & 13 & 0 to 36 \\
Y7 Single- to multi-diarist energy & 0.452 & 1 & 0.773 & 0.528 to 1.003 \\
Y8 Agreement with the canonical partition & 1.000 & 100 & 0.318 & 0.130 to 0.598 \\
Y9 Shape correlation, Belgium & 0.772 & 2 & 0.917 & 0.805 to 0.947 \\
Y10 Shape correlation, France & 0.812 & 2 & 0.906 & 0.830 to 0.937 \\
Y11 Evening to midday maximum, France & 0.786 & 2 & 1.000 & 0.812 to 1.322 \\
\bottomrule
\end{tabular}
\end{table}

\begin{figure}[htbp]
    \centering
    \includegraphics[width=\textwidth]{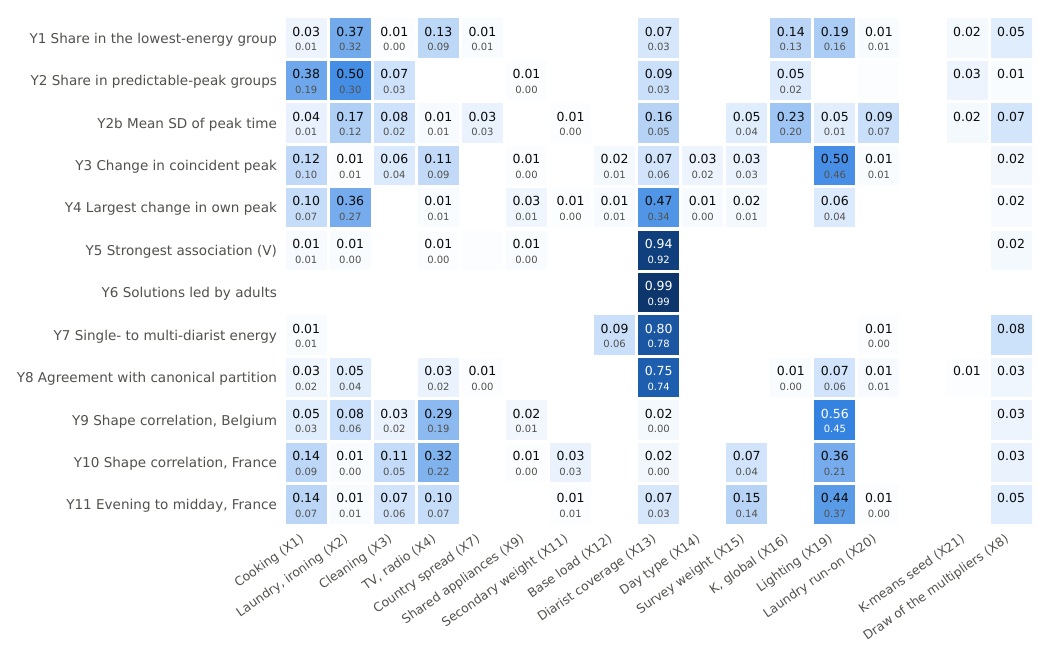}
    \caption{Total index of the surrogate of every factor whose total index
             reaches 0.02 and reads as non-zero on some output (large
             figures), with the first-order index of the surrogate below it
             (small figures), and the total indices of the seed of K-means and
             of the draw of the country multipliers on the model from the
             reruns (last two columns), as shares of the variance of each
             output at 4{,}096 runs. Blank below 0.005. Factors as in
             Table~\ref{tab:factors}.}
    \label{fig:totals}
\end{figure}

Four modelling choices carry most of the variance (Figure~\ref{fig:totals}).
The appliance powers set the shares of the clusters, with laundry and ironing
leading (total index up to 0.50) and cooking acting jointly with them on the
share of clusters with concentrated peaks (0.38).
Diarist coverage sets every result on drivers and the agreement of the
partitions with the canonical one (0.75 to 0.99).
Lighting sets the change of the sample-coincident peak between the day types
(0.50) and the agreement with the measured profiles (0.36 to 0.56), and the
number of global clusters sets the share of the low-demand cluster and the
spread of peak times (0.14 and 0.23).
The country multipliers of the powers, spread and draw together, carry up to
0.10, through which country happens to get the higher powers, and the seed of
K-means 0.03 at most.
The rule for shared appliances, ownership, secondary activities, the day type,
the number of stratified clusters and the share of variance kept by PCA have
total indices of 0.033 or less on every output.
The families of indices agree.
First-order, optimal-transport and total indices name the same leading factor
for 11 of the 12 outputs, the variance of every output splits on the model
itself into first-order effects of the factors (59 to 99\%), interactions
among them (1 to 37\%) and the seeds (0.1 to 8\%), and from 2{,}048 to 4{,}096
runs no index of a factor other than the seeds changed by more than 0.021
(Supplementary Sections S5 to S8).

Interactions among the factors matter for some outputs and hardly for others.
They take 1 to 7\% of the variance of the outputs on drivers and on the
agreement of the partitions (Y5 to Y8), where diarist coverage acts on its
own, and 12 to 37\% of that of the others.
They are largest for the two outputs that respond to the factors through a
threshold, the share of household-days in clusters with concentrated peaks
(Y2, 37\%) and the spread of peak times (Y2b, 31\%).
On Y2 the total indices of cooking and of laundry and ironing, 0.38 and 0.50,
exceed their first-order indices, 0.19 and 0.30, by about 0.2 each, since a
cluster with concentrated peaks forms mostly where laundry and ironing draw
much power and cooking little: it forms in 79\% of the runs with laundry and
ironing in the upper half of their range and cooking in the lower half, and in
0 to 24\% of the others.
On Y2b diarist coverage acts mostly through interactions, with a total index of
0.16 against a first-order index of 0.05.
On the agreement with the measured shapes (Y9, Y10), lighting and television,
which together set the evening, carry the largest interaction terms (total
less first-order index 0.09 to 0.14), and on the largest change of
households' own peaks (Y4) diarist coverage and laundry and ironing (0.12 and
0.08).
The surrogate reproduces 47 to 86\% of these interactions and so apportions
them among the factors, and Supplementary Section S8.2 gives the
full budget.
For the factors with a Shapley effect or total index of 0.05 or more, the
Shapley effects of the surrogate, which split each interaction equally among
the factors that take part in it, lie between the first-order and total
indices within their Monte Carlo error and order the factors as the total
indices do on every output (Supplementary Section S8.1).
On the French shape (Y10), where the first-order index puts television first
and the total index lighting, they put the two level at 0.29.

\begin{figure}[htbp]
    \centering
    \includegraphics[width=\textwidth]{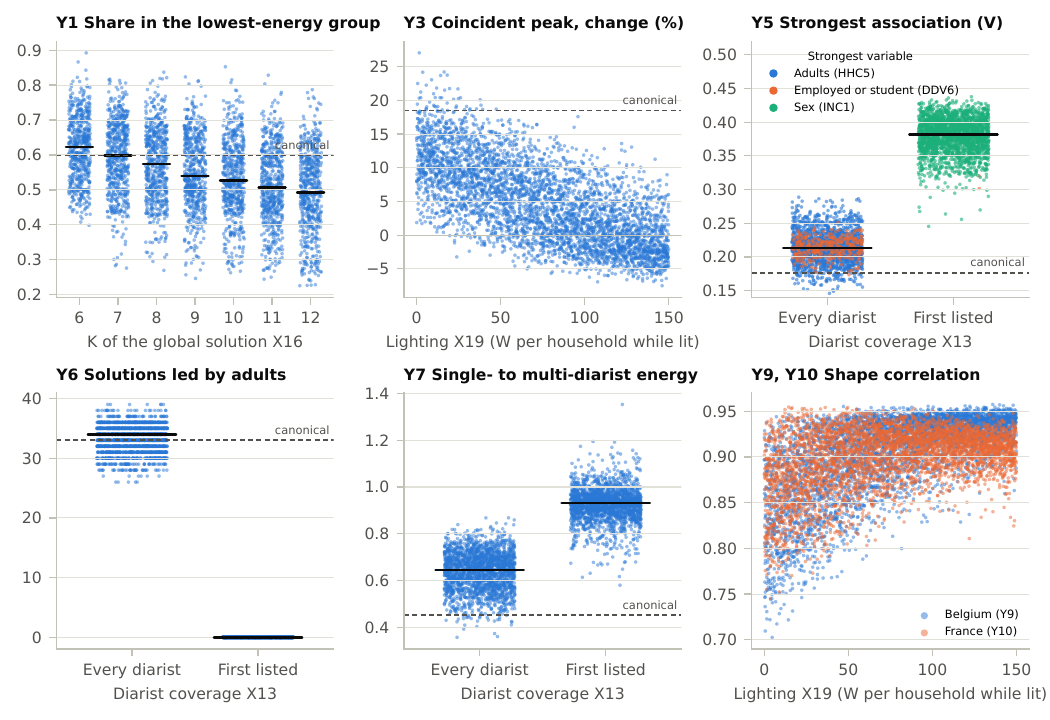}
    \caption{Outputs of the 4{,}096 runs against their leading factors, one
             point per run, with the median of each level as a black bar and
             the canonical value as a dashed line. In the panel of Y5 the
             colour gives the variable with the strongest association in each
             run.}
    \label{fig:drivers}
\end{figure}

Figure~\ref{fig:drivers} shows how the outputs follow their leading factors, in
the order of the outputs.
The share of the low-demand cluster falls as the number of global clusters
rises, from a median of 62\% at $K = 6$ to 49\% at $K = 12$.
The rise of the sample-coincident peak falls steadily as lighting grows, from a
median of 11\% with up to 15~W per household while lit to $-0.5$\% with 100 to
150~W.
Diarist coverage switches the results on drivers.
With every diarist counted the strongest association lies between 0.18 and
0.25, its variable is the number of adults in 1{,}700 of 2{,}048 runs, and the
number of adults leads 26 to 39 of the 48 solutions.
With the first-listed diarist alone the strongest association lies between
0.33 and 0.42, its variable is sex in 2{,}046 runs, and the number of adults
leads no solution.
The ratio of single- to multi-diarist energy moves with it from 0.50 to 0.76 to
0.81 to 1.03.
The correlations with the measured shapes rise with lighting, from medians of
0.84 for Belgium and 0.87 for France with up to 15~W to 0.94 and 0.91 with 100
to 150~W.

\begin{figure}[htbp]
    \centering
    \includegraphics[width=\textwidth]{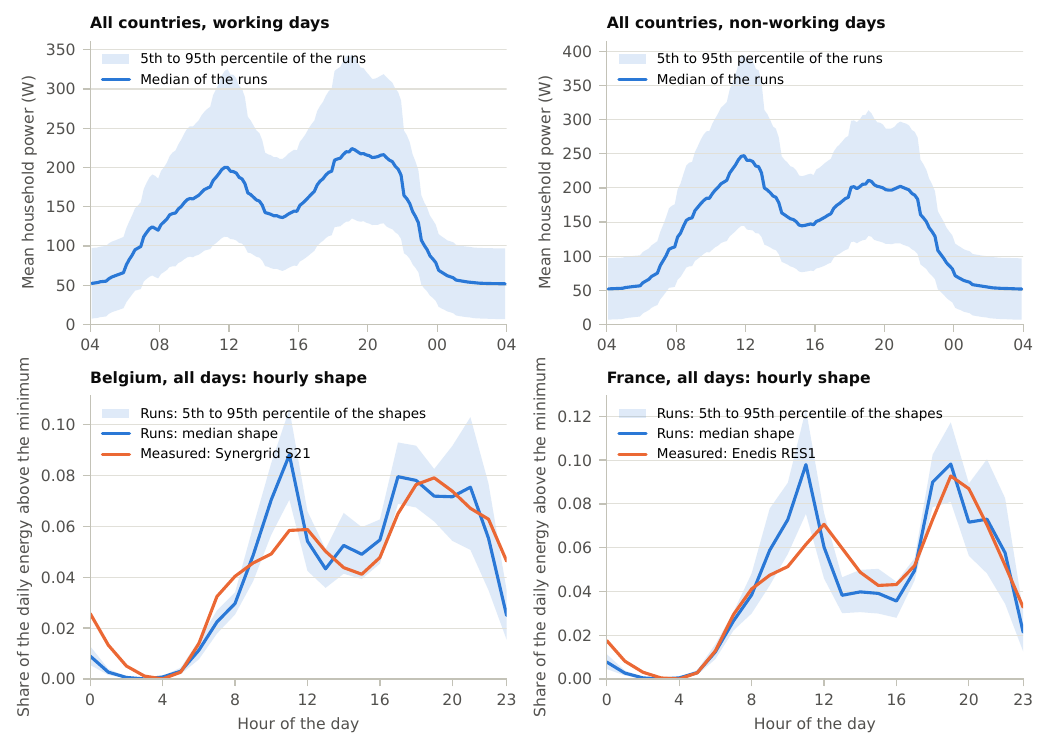}
    \caption{Top: pooled mean profile of all countries by day type, median and
             5th to 95th percentile over the 4{,}096 runs. Bottom: hourly
             shapes of Belgium and France, all days (hourly means, minimum
             removed, sum one), median and 5th to 95th percentile over the
             runs, against the Synergrid S21 and Enedis RES1 profiles.}
    \label{fig:profiles}
\end{figure}

Figure~\ref{fig:profiles} shows the pooled mean profile over the runs and the
hourly shapes of Belgium and France against the measured profiles of
Section~\ref{sec:measured}.
The band of the pooled profile is wide: at 12:00 the 5th to 95th percentile
spans 105 to 307~W on working days and 135 to 378~W on non-working days, and at
20:00 128 to 316~W and 118 to 290~W.
At night it is the base load and little else (8 to 98~W at 02:00).
Table~\ref{tab:validation} gives the agreement in the metrics of
Section~\ref{sec:measured}.
The canonical run puts the daily maximum at 11:00 in both countries, eight
hours before the measured one at 19:00, because without lighting the midday
maximum of the diaries exceeds the evening one, and its hourly shapes
correlate with the measured ones at 0.77 and 0.81, with a normalised RMSE of
0.58 and 0.60.
Over the runs, most of which add lighting and a base load, the correlations
reach medians of 0.92 and 0.91 and the normalised RMSE falls to medians of
0.23 and 0.25.
The daily maximum falls in the evening in 35\% of the runs for Belgium and
50\% for France, so the error in its hour is either eight or nine hours or at
most two.
The evening maximum is placed well: its error lies between $-2$ and $+2$~h in
Belgium and between $-1$ and $+2$~h in France in every run.
Three features of the measured shapes lie outside the band of the runs, so
that no setting of the factors reproduces them.
The midday maximum is too sharp and an hour early in both countries: at 11:00
the median shape holds 0.088 of the daily energy above the minimum in Belgium
and 0.098 in France, against measured maxima of 0.059 and 0.071 at 12:00.
After 22:00 the modelled demand falls too fast: at 23:00 the median shapes hold
0.025 and 0.021, against 0.046 and 0.033 measured.
The cooking and laundry of the diaries carry the midday excess, and what the
late evening lacks is demand that no diary activity carries.

\begin{table}[htbp]
\centering
\caption{Agreement of the hourly shape of all days with the measured standard
         load profiles of Section~\ref{sec:measured}: the canonical run and
         the 4{,}096 runs of the uncertainty analysis. Hour errors are
         circular, model less measurement (both measured profiles peak at
         19:00), and the evening maximum is the largest hourly share from
         16:00. The normalised RMSE is the root-mean-square difference of the
         hourly profiles divided by their daily sum, with the minimum kept,
         over the mean of the measured one.}
\label{tab:validation}
\footnotesize
\resizebox{\textwidth}{!}{%
\begin{tabular}{lrrrr}
\toprule
\textbf{Metric} & \textbf{Canonical} & \textbf{Median} & \textbf{5th to 95th} & \textbf{Mean absolute} \\
 & \textbf{run} & \textbf{of the runs} & \textbf{percentile} & \textbf{error} \\
\midrule
\multicolumn{5}{l}{Belgium, against Synergrid S21} \\
\quad Correlation of the hourly shapes & 0.77 & 0.92 & 0.80 to 0.95 &  \\
\quad Error in the hour of the daily maximum (h) & $-8$ & $-8$ & $-8$ to $+2$ & 5.9 \\
\quad Error in the hour of the evening maximum (h) & $-2$ & $-1$ & $-2$ to $+2$ & 1.9 \\
\quad Normalised RMSE of the hourly profile & 0.58 & 0.23 & 0.11 to 0.44 &  \\
\quad Runs with the daily maximum in the evening & & 35\% & & \\
\addlinespace
\multicolumn{5}{l}{France, against Enedis RES1} \\
\quad Correlation of the hourly shapes & 0.81 & 0.91 & 0.83 to 0.94 &  \\
\quad Error in the hour of the daily maximum (h) & $-8$ & $-1$ & $-8$ to $+2$ & 4.2 \\
\quad Error in the hour of the evening maximum (h) & $-1$ & $0$ & $-1$ to $+2$ & 0.3 \\
\quad Normalised RMSE of the hourly profile & 0.60 & 0.25 & 0.12 to 0.48 &  \\
\quad Runs with the daily maximum in the evening & & 50\% & & \\
\bottomrule
\end{tabular}}
\end{table}

The activity-associated load therefore places the evening peak of the
measured profiles to within an hour or two, while the daily maximum and the
shape of the day depend on the loads outside it, lighting first.
Of the results of Sections~\ref{sec:global} to~\ref{sec:drivers}, the
low-demand cluster, the wide spread of peak times within the clusters, the
timing of the evening peak, the late peaks of Estonia, the Netherlands, Norway
and the United Kingdom, the role of the number of diarists in the drivers and
the design effect of the single-diarist countries hold across the modelling
choices.
The rise of the sample-coincident peak on non-working days holds in most
countries, but its size depends on lighting.
The midday peaks of Finland, France, Italy, Luxembourg and Romania, the
stability of households' own peaks between the day types and the share of
household-days in clusters with concentrated peaks belong to the canonical
settings and do not survive across the choices.

\section{Discussion}
\label{sec:discussion}

Four findings hold across the levels of analysis and, in the form stated
here, across the 4{,}096 runs of the uncertainty analysis.
First, households differ above all in when they use electricity: the leading
principal components track windows of the day, the global archetypes are
distinguished mainly by the timing of their peaks, peak times spread widely
within every archetype under every setting, and Estonia, the Netherlands,
Norway and the United Kingdom peak in the late afternoon or evening under every
setting, later than the other countries.
Second, non-working days raise the sample-coincident peak of the
activity-associated load in most countries, in a median of 10 of the 15 per
run, and the rise shrinks as more lighting is added to that load, from a median
of 11\% with little lighting to none with the most.
Third, sociodemographic composition is a weak to moderate proxy for household
profiles.
The number of adults is the most informative variable because it sets how many
diaries add up in a household's profile, and employment, which structures the
working-day schedule, comes next, whereas household size, age and home
ownership carry little information.
Fourth, the design of the survey leaves a measurable imprint on the profiles
through the number of household members who kept a diary, most visibly in
Hungary, the Netherlands and Norway, where only one did.
Three results of the canonical run do not hold across the runs: the midday
peaks of Finland, France, Italy, Luxembourg and Romania, the stability of
households' own peaks between the day types, and the clusters with
concentrated peak times.
This section considers what the shared structure of the profiles implies, what
the dispersion and coincidence of their peaks can and cannot say about
\gls{dsm}, and which limitations qualify the findings.

\subsection{Shared profiles and national timing}
\label{sec:disc_archetypes}

Despite the large differences in magnitude and timing between countries,
similar profile shapes recur across the national clustering solutions
(Supplementary Figure S13).
In every country the largest cluster is also the one with the lowest demand
(54 to 85\% of household-days), and one or more clusters have a mean profile
that peaks in the afternoon or evening.
Every country except the Netherlands also has a cluster peaking in the late
morning or around midday, and Norway has a small cluster, of 82
household-days, whose demand peaks after midnight.
This convergence is consistent with the structure of the drivers.
The number of adults is the most consistent correlate of cluster membership,
at least weakly associated in every pooled and multi-diarist stratum, the
strongest variable in 11 of the 12 multi-diarist countries and moderately or
more strongly associated in 20 of the 48 strata, far more often than household
size or age group.
The checks of Section~\ref{sec:drivers} show what it measures: within each
number of diarists it keeps little of its association with the clusters, and
with one diarist per household it leads no solution.
What the profiles share across countries is therefore the way the activities
of several people add up in a household's demand, rather than a schedule tied
to the number of adults.
What varies between countries is the prevalence of each profile and the timing
of the associated appliance use, both shaped by national time-use cultures and
possibly by climate, as the late-afternoon peaks of the Netherlands and the
United Kingdom, on working and non-working days alike and under every
modelling choice, illustrate (Sections~\ref{sec:daytype_results}
and~\ref{sec:country_results}).
These contrasts extend to the electricity demand of whole households the
cross-country differences in peak occupancy that Torriti found for
single-person households \citep{Torriti2012}, and they agree with evidence
from the United Kingdom that meal-related activities are the best predictors
of when households peak in the evening \citep{SatreMeloy2020}.
The apparent role of sex in three countries coincides with their
single-diarist survey design, which the data cannot separate from a gendered
division of domestic activity (Section~\ref{sec:country_drivers}).
For studies of \gls{dsm}, the timing of each kind of profile should therefore
be calibrated country by country, since a single European profile would place
it wrongly in several countries.

The archetypes are best read as typical positions in a continuum of profiles
rather than as distinct types of household.
Only about a fifth of the variance of the standardised profiles lies between
the global clusters, and they overlap.
The partition is reproduced in most half-samples, and the stratified solutions
are about as stable, but other methods divide the same profiles differently,
and across the modelling choices the partition agrees with the canonical one
at a median adjusted Rand index of 0.32 (Sections~\ref{sec:global}
and~\ref{sec:gsa_results}).
The archetypes thus describe the reconstruction at its reported settings.
What can be relied on is what recurs across the choices: a low-demand group
that holds a third to three quarters of household-days, the wide spread of
peak times within every group, and the timing of the evening peak.

\subsection{Implications for \texorpdfstring{\acrshort{dsm}}{DSM}}
\label{sec:disc_dsm}

The circular standard deviation $\sigma_\mathrm{circ}$ of the peak time can in
principle single out groups of households whose peaks are concentrated enough
in time for automated demand-response signals to reach them at the right
moment.
At the canonical settings three global clusters, holding 7\% of
household-days, have peak times that spread by two hours or less, but in 71\%
of the runs of the uncertainty analysis no cluster does, and where one does it
holds at most 16\% of household-days (Section~\ref{sec:global}).
The paper therefore does not propose such clusters as targets for automated
\gls{dsm}.
The robust result points the other way: within the clusters, at every setting,
peak times spread by 4.7 to 5.1 hours on average, so a typology of profiles
does not tell when a given household will peak.

What the profiles can support is a description of when the
activity-associated loads of the survey samples coincide, and of the appliance
classes that carry their peaks.
Cooking and laundry carry the midday maximum, which on non-working days sets
the sample-coincident peak in most countries unless much lighting is added,
and television and lighting carry the evening (Sections~\ref{sec:daytype_results}
and~\ref{sec:gsa_results}).
The time at which demand aligns differs between working and non-working days
in several countries, and the alignment is higher on non-working days in most
countries under most modelling choices, so studies of demand response built on working-day evening peaks
would miss when the activity-associated loads of the sample coincide most.
Whether that coincidence survives in a network depends on the loads
outside the activity-associated ones, lighting first, and on households
observed on the same dates.

What the profiles cannot show without metered data and tested constraints is
that the loads are controllable, that they can be shifted, or that an
intervention would reduce a network peak.
Assessing these would require measured loads of the appliance classes
concerned, realistic constraints on shifting them, and a comparison of
targeted programmes with simpler alternatives such as time-of-use tariffs or
national demand-response schedules, which this study does not attempt.
Since sociodemographic characteristics predict cluster membership only weakly,
programmes that act on timing, such as time-of-use signals, suit these
profiles better than programmes that select households by their
characteristics.

\subsection{Limitations and future work}
\label{sec:limitations}

Several limitations qualify these findings and point to further work.
The first concerns missing values in the background variables.
They do not affect the clusters, which are formed from the power profiles
alone, but the tests exclude records coded $-98$ or $-99$, so each effect size
describes only the part of the population for which the variable is defined
(Section~\ref{sec:missing}), and treating missing answers as a category of
their own changes the strongest variable in 4 of the 48 solutions
(Section~\ref{sec:global_drivers}).
A multivariate model of cluster membership would need a two-stage strategy,
separating structurally inapplicable values, which can be excluded from the
relevant dimension, from incidental non-response, which can be handled by
multiple imputation \citep{vanBuuren2018}.

The mapping from activity codes to appliance power applies one representative
power to each activity in every country, so differences in magnitude between
countries reflect activity patterns and survey design rather than differences
in appliances.
The uncertainty and sensitivity analysis varies the powers over their ranges,
gives the
countries different powers through multipliers, which carry at most 0.10 of
the variance of any output, and applies the ownership recorded in HETUS, which
carries 0.002 at most, but country-specific distributions of appliance power,
where available, would improve the magnitudes.
The comparison with measured profiles covers the shapes of two countries,
whose standard profiles include loads outside the activity-associated load,
and it
shows where the reconstruction departs from them under every setting of the
factors: the midday maximum is too sharp and early and the late evening too
low (Section~\ref{sec:gsa_results}).
Smart-meter data linked to time-use diaries would allow a test at the level of
households.
The surveys were also conducted in different years, between 2008 and 2015,
and long-run trends in appliance ownership and time use, including the spread
of working from home since 2020, may have moved current consumption away from
the profiles derived here, working-day profiles in particular.
Once the microdata of the 2020 wave are released (Section~\ref{sec:survey}),
repeating the reconstruction on them, after mapping its activity codes to
appliance power, would show how far the profiles have moved.

The uncertainty and sensitivity analysis varies the number of clusters, the
share of variance
kept by PCA and the seed of K-means, and the stability of every solution is
assessed (Sections~\ref{sec:global} and~\ref{sec:gsa_results}), but some
choices remain fixed.
K-means with Euclidean distances between standardised slots treats two
household-days that perform the same activity half an hour apart as
different, so the clusters separate timing at the resolution of the slots, and
distances that tolerate small shifts in time could merge some of them.
The uncertainty and sensitivity analysis does not vary the mapping of
activity codes to
appliance classes, the 10-minute resolution or the clustering algorithm, and
other algorithms divide the profiles differently (Section~\ref{sec:global}).

HETUS provides sampling weights that correct for survey design and
non-response.
They are not used in the canonical run, and the sensitivity analysis shows
that they carry 0.15 of the variance of the French ratio of evening to midday
maximum, 0.07 of the agreement with the French shape and 0.05 or less of the
other outputs, but they would be needed for any statistically valid
reconstruction of national aggregates.
The profiles also cover only the activity-associated appliance load.
Lighting, a base load and the run-on of washing machines are added in the
uncertainty and sensitivity analysis and change several results
(Sections~\ref{sec:daytype_results} and~\ref{sec:gsa_results}), whereas space
heating, cooling and water heating, which make up a large share of residential
electricity use in many European countries, are not captured by the activity
codes and would have to be added from a separate thermal model.
The sample-coincident peaks are computed from household-days observed on
different dates.
They describe how the activities of the survey sample align in time, a
property of the survey design that no reconstruction can remove, and not the
coincidence that weather, public holidays or broadcast events impose on
households supplied by the same network on the same day, nor the higher peaks
per household of small groups, whose coincidence factor is larger.

In Hungary, the Netherlands and Norway only one household member kept a
diary, so their profiles describe one person rather than a household
(Section~\ref{sec:survey}), and elsewhere the individual-level attributes of a
household record are those of the first-listed diarist
(Section~\ref{sec:socio}).
Both limit what person-level variables can say about households, and the first
makes the magnitudes of these three countries not directly comparable with
those of the other twelve: their daily energy is 0.50 to 0.76 of that of the
others over the runs with every diarist counted, and 0.81 to 1.03 with the
first-listed diarist alone (Section~\ref{sec:country_results}), a caveat that
also applies to any scaling of the profiles to national household counts.
In the other twelve countries, conversely, the number of diaries rises with
the number of adults, which ties the association with that variable to the
reconstruction itself (Section~\ref{sec:country_drivers}).
Finally, the day type uses the kind-of-day variable only for diarists in work
or education and only in the countries that collected it
(Section~\ref{sec:multilevel}).
For other households, and in Spain, Italy and Luxembourg, working and
non-working days are distinguished by weekday and weekend, so public holidays
and leave are not identified, and a working day does not mean the same in
every country.
Applying the weekday rule to every country changes the rise of the
sample-coincident peak little (total index 0.029), and under it the paired
rise remains positive in ten of the twelve countries
(Section~\ref{sec:daytype_results}).

\section{Conclusion}
\label{sec:conclusion}

Time-use diaries can supply comparable, activity-based profiles of the
appliance load of whole households across countries, linked to the activities
and characteristics of the people who generate them.
Applied to 191{,}740 household-days in 15 European countries, and tested
against 21 modelling choices in 4{,}096 runs of the whole pipeline, this
reconstruction supports five conclusions, each stated as it holds across those
runs.

First, households differ above all in when they use electricity.
Eight archetypes summarise the pooled profiles of the reconstruction, from a
flat low-demand profile covering 60\% of household-days (35 to 73\% across the
modelling choices) to pronounced afternoon and evening peaks, and they divide
a continuum of profiles reproducibly rather than separating natural groups.
Estonia, the Netherlands, Norway and the United Kingdom peak in the late
afternoon or evening under every modelling choice, later than the other
countries, whereas which of the others peak around midday depends on lighting
and on the appliance powers, so a single European profile would misrepresent
the timing of demand in several countries.
Against the measured profiles of Belgium and France, the reconstruction places
the evening peak within two hours under every setting, and with lighting and a
base load its hourly shapes correlate with them at about 0.9, while it
overstates the midday maximum and misses late-evening demand.

Second, non-working days raise the sample-coincident peak of the
activity-associated load in most countries.
Across the modelling choices the rise appears in a median of 10 of the 15
countries, in more than nine runs out of ten in Hungary and Greece, and its
size depends on the lighting added to the activity-associated load: its
median over the countries is 11\% with up to 15~W per household while lit and vanishes with 100
to 150~W.
Day type is thus a matter of timing as much as of magnitude, and in France it
moves the peak from the evening of working days to midday on non-working days
in four runs out of five.

Third, sociodemographic composition is a weak to moderate proxy for household
profiles.
With every diarist counted, the bias-corrected Cram\'er's $V$ of the variable
most strongly associated with the clusters of all household-days is 0.18 to
0.25 across the modelling choices, and no variable separates the clusters
strongly across countries.
The number of adults is that variable in 1{,}700 of the 2{,}048 runs that count
every diarist, yet it leads no solution when one diarist per household is
counted, and within each number of diarists it keeps little of its
association: it measures how many people's activities add up in a household
profile, not a different daily schedule.
Employment or student status matters on working days, and household size, age
and home ownership carry little information.

Fourth, peak times spread widely within every archetype, by 4.7 to 5.1 hours on
average across the modelling choices, whereas groups of household-days with
concentrated peaks appear in 29\% of the runs and hold at most 16\% of
household-days.
A typology of profiles therefore does not tell when a household will peak, and
the profiles cannot show that loads are controllable or that an intervention
would reduce a network peak.
What they can inform is when the activity-associated loads of a sample align,
and which appliance classes carry that alignment: cooking and laundry at
midday, television and lighting in the evening.

Fifth, survey design leaves an imprint that HETUS-based energy models must
correct for.
Where only one household member kept a diary, as in Hungary, the Netherlands
and Norway, profiles hold half to three quarters of the energy of the others
across the modelling choices that count every diarist (0.45 in the canonical
run), and 0.81 to 1.03 when every country counts one diarist, so most of the
gap is diary coverage.
They also track the diarist's sex and employment rather than household
composition, so magnitudes from these countries can be neither compared with
nor scaled like those of the others.

\section*{Code and Data Availability}
The processing pipeline behind this paper, from the raw HETUS diaries to the
clustering, statistical validation and circular statistics reported here, is
available as a version-controlled repository organised in eleven numbered
stages, with an explicit input and output contract for each
(\texttt{docs/PIPELINE.md} in the repository), together with the code of the
uncertainty and sensitivity analysis (\path{gsa/}), the scripts of the checks
on the microdata and of the findings over the runs (\path{tools/}) and the
mapping table of activity
codes to appliance power (\path{data/HETUS_mapped_data.csv}).
It is available at
\url{https://github.com/Confareneoclassico/appliance_metabolism}, and the
version used in this paper (v1.1.0) is archived on Zenodo
\citep{LoPiano2026Pipeline}.
Its \texttt{outputs} folder holds the aggregate results behind the tables and
figures, and the outputs of the 4{,}096 runs of the uncertainty and
sensitivity analysis are
archived with it, so that the main results can be checked without access to
the microdata.
All of them follow the same publication rules (Section~\ref{sec:multilevel}).
The HETUS microdata are Eurostat Scientific Use Files under restricted access
and are not redistributed in the repository.
Interested parties must obtain them from Eurostat under the conditions
described in \citet{Eurostat2020SUF}.

\section*{Acknowledgements}
This paper is based on data from Eurostat, Harmonised European Time Use
Surveys (HETUS), 2010 wave, scientific use files, release of November 2020.
SLP thanks the colleagues from the School of the Built Environment and the
Department of Meteorology of the University of Reading for their comments on an
earlier draft of this paper, and the reviewers for their useful suggestions.
The responsibility for all conclusions drawn from the data lies entirely with
the author.
SLP acknowledges funding from the Canon Foundation in Europe.

\section*{Declaration of Competing Interest}
The author declares no competing interests.

\section*{Declaration of Generative AI and AI-Assisted Technologies in the
Manuscript Preparation Process}
During the preparation of this work the author used Claude (Anthropic) in
order to edit and restructure the text, check the reported numbers against
the outputs of the analysis, review and revise the analysis code.
After using this tool, the author reviewed and edited the content as needed
and takes full responsibility for the content of the published article.

\bibliographystyle{unsrtnat}
\bibliography{refs_all}

\begin{thebibliography}{51}
\providecommand{\natexlab}[1]{#1}
\providecommand{\url}[1]{\texttt{#1}}
\expandafter\ifx\csname urlstyle\endcsname\relax
  \providecommand{\doi}[1]{doi: #1}\else
  \providecommand{\doi}{doi: \begingroup \urlstyle{rm}\Url}\fi

\bibitem[Haben et~al.(2016)Haben, Singleton, and Grindrod]{Haben2016}
Stephen Haben, Colin Singleton, and Peter Grindrod.
\newblock Analysis and clustering of residential customers energy behavioral
  demand using smart meter data.
\newblock \emph{IEEE Transactions on Smart Grid}, 7\penalty0 (1):\penalty0
  136--144, 2016.
\newblock \doi{10.1109/TSG.2015.2409786}.

\bibitem[McLoughlin et~al.(2015)McLoughlin, Duffy, and Conlon]{McLoughlin2015}
Fintan McLoughlin, Aidan Duffy, and Michael Conlon.
\newblock A clustering approach to domestic electricity load profile
  characterisation using smart metering data.
\newblock \emph{Applied Energy}, 141:\penalty0 190--199, 2015.
\newblock \doi{10.1016/j.apenergy.2014.12.039}.

\bibitem[Swan and Ugursal(2009)]{Swan2009}
Lukas~G. Swan and V.~Ismet Ugursal.
\newblock Modeling of end-use energy consumption in the residential sector: {A}
  review of modeling techniques.
\newblock \emph{Renewable and Sustainable Energy Reviews}, 13\penalty0
  (8):\penalty0 1819--1835, 2009.
\newblock \doi{10.1016/j.rser.2008.09.033}.

\bibitem[Kavgic et~al.(2010)Kavgic, Mavrogianni, Mumovic, Summerfield,
  Stevanovic, and Djurovic-Petrovic]{Kavgic2010}
Miroslava Kavgic, Anna Mavrogianni, Dejan Mumovic, Alex Summerfield,
  Z.~Stevanovic, and M.~Djurovic-Petrovic.
\newblock A review of bottom-up building stock models for energy consumption in
  the residential sector.
\newblock \emph{Building and Environment}, 45\penalty0 (7):\penalty0
  1683--1697, 2010.
\newblock \doi{10.1016/j.buildenv.2010.01.021}.

\bibitem[Torriti(2014)]{Torriti2014}
Jacopo Torriti.
\newblock A review of time use models of residential electricity demand.
\newblock \emph{Renewable and Sustainable Energy Reviews}, 37:\penalty0
  265--272, 2014.
\newblock \doi{10.1016/j.rser.2014.05.034}.

\bibitem[Wid{\'e}n and W{\"a}ckelg{\aa}rd(2010)]{Widen2010}
Joakim Wid{\'e}n and Ewa W{\"a}ckelg{\aa}rd.
\newblock A high-resolution stochastic model of domestic activity patterns and
  electricity demand.
\newblock \emph{Applied Energy}, 87\penalty0 (6):\penalty0 1880--1892, 2010.
\newblock \doi{10.1016/j.apenergy.2009.11.006}.

\bibitem[Richardson et~al.(2010)Richardson, Thomson, Infield, and
  Clifford]{Richardson2010}
Ian Richardson, Murray Thomson, David Infield, and Conor Clifford.
\newblock Domestic electricity use: {A} high-resolution energy demand model.
\newblock \emph{Energy and Buildings}, 42\penalty0 (10):\penalty0 1878--1887,
  2010.
\newblock \doi{10.1016/j.enbuild.2010.05.023}.

\bibitem[Stokes(2005)]{Stokes2005}
Melody Stokes.
\newblock \emph{Removing barriers to embedded generation: {A} fine-grained load
  model to support low voltage network performance analysis}.
\newblock PhD thesis, Institute of Energy and Sustainable Development, De
  Montfort University, Leicester, UK, 2005.

\bibitem[Muratori et~al.(2013)Muratori, Roberts, Sioshansi, Marano, and
  Rizzoni]{Muratori2013}
Matteo Muratori, Matthew~C. Roberts, Ramteen Sioshansi, Vincenzo Marano, and
  Giorgio Rizzoni.
\newblock A highly resolved modeling technique to simulate residential power
  demand.
\newblock \emph{Applied Energy}, 107:\penalty0 465--473, 2013.
\newblock \doi{10.1016/j.apenergy.2013.02.057}.

\bibitem[Torriti(2016)]{Torriti2016}
Jacopo Torriti.
\newblock \emph{Peak Energy Demand and Demand Side Response}.
\newblock Routledge Explorations in Environmental Studies. Routledge, Abingdon,
  UK, 2016.
\newblock ISBN 978-1-138-01625-5.
\newblock \doi{10.4324/9781315781099}.

\bibitem[Satre-Meloy et~al.(2020)Satre-Meloy, Diakonova, and
  Gr{\"u}newald]{SatreMeloy2020}
Aven Satre-Meloy, Marina Diakonova, and Philipp Gr{\"u}newald.
\newblock Cluster analysis and prediction of residential peak demand profiles
  using occupant activity data.
\newblock \emph{Applied Energy}, 260:\penalty0 114246, 2020.
\newblock \doi{10.1016/j.apenergy.2019.114246}.

\bibitem[{Eurostat}(2009)]{Eurostat2009}
{Eurostat}.
\newblock {Harmonised European Time Use Surveys: 2008 Guidelines}.
\newblock Eurostat methodologies and working papers, Office for Official
  Publications of the European Communities, Luxembourg, 2009.
\newblock Cat. No. KS-RA-08-014-EN-N.

\bibitem[Torriti(2012)]{Torriti2012}
Jacopo Torriti.
\newblock Demand side management for the {European} {Supergrid}: Occupancy
  variances of {European} single-person households.
\newblock \emph{Energy Policy}, 44:\penalty0 199--206, 2012.
\newblock \doi{10.1016/j.enpol.2012.01.039}.

\bibitem[{Eurostat}(2026{\natexlab{a}})]{EurostatTUS2020}
{Eurostat}.
\newblock Time use survey, 2020 wave ({tus\_20}): Reference metadata,
  2026{\natexlab{a}}.
\newblock URL
  \url{https://ec.europa.eu/eurostat/cache/metadata/en/tus_20_esms.htm}.
\newblock Last updated 30 July 2026, accessed 15 October 2026.

\bibitem[{Eurostat}(2026{\natexlab{b}})]{EurostatHETUSMicrodata}
{Eurostat}.
\newblock Harmonised {European} time use surveys: Microdata,
  2026{\natexlab{b}}.
\newblock URL
  \url{https://ec.europa.eu/eurostat/web/microdata/harmonised-european-time-use-surveys}.
\newblock Accessed 15 October 2026.

\bibitem[{Eurostat}(2020)]{Eurostat2020SUF}
{Eurostat}.
\newblock Anonymisation guide of {HETUS} wave 2010 data, including {Annex}~2:
  Variables description list.
\newblock Technical documentation F4 HETUS 2010 SUF, 23.01.2020, European
  Commission, Eurostat, Directorate F: Social Statistics, Unit F-4, Luxembourg,
  2020.

\bibitem[{van Buuren}(2018)]{vanBuuren2018}
Stef {van Buuren}.
\newblock \emph{Flexible Imputation of Missing Data}.
\newblock Chapman \& Hall/CRC, Boca Raton, FL, 2nd edition, 2018.
\newblock ISBN 978-1-138-58831-8.

\bibitem[Little and Rubin(2019)]{LittleRubin2019}
Roderick J.~A. Little and Donald~B. Rubin.
\newblock \emph{Statistical Analysis with Missing Data}.
\newblock Wiley, Hoboken, NJ, 3rd edition, 2019.
\newblock ISBN 978-0-470-52679-8.

\bibitem[{Synergrid}(2013)]{Synergrid}
{Synergrid}.
\newblock Synthetic load profiles {SLPU} 2012 and {SLPU} 2013, electricity.
\newblock
  \url{https://www.synergrid.be/nl/documentencentrum/statistieken-gegevens/profielen-slp-spp-rlp},
  2013.
\newblock Accessed 19 November 2026.

\bibitem[{Enedis}(2025)]{Enedis}
{Enedis}.
\newblock Coefficients des profils.
\newblock \url{https://www.data.gouv.fr/datasets/coefficients-des-profils},
  2025.
\newblock Dynamic coefficients 2022 to 2025, accessed 19 November 2026.

\bibitem[Jolliffe(2002)]{Jolliffe2002}
Ian~T. Jolliffe.
\newblock \emph{Principal Component Analysis}.
\newblock Springer, New York, 2nd edition, 2002.
\newblock \doi{10.1007/b98835}.

\bibitem[MacQueen(1967)]{MacQueen1967}
James MacQueen.
\newblock Some methods for classification and analysis of multivariate
  observations.
\newblock In \emph{Proceedings of the Fifth Berkeley Symposium on Mathematical
  Statistics and Probability}, volume~1, pages 281--297, Berkeley, CA, 1967.
  University of California Press.

\bibitem[Satopaa et~al.(2011)Satopaa, Albrecht, Irwin, and
  Raghavan]{Satopaa2011}
Ville Satopaa, Jeannie Albrecht, David Irwin, and Barath Raghavan.
\newblock Finding a ``{K}needle'' in a haystack: {Detecting} knee points in
  system behavior.
\newblock In \emph{31st International Conference on Distributed Computing
  Systems Workshops (ICDCSW)}, pages 166--171, 2011.
\newblock \doi{10.1109/ICDCSW.2011.20}.

\bibitem[{Eurostat}(2026{\natexlab{c}})]{EurostatSUFPublication}
{Eurostat}.
\newblock Access to confidential data for scientific purposes (scientific use
  files): Guidelines for publication.
\newblock Technical report, European Commission, Eurostat, Luxembourg,
  2026{\natexlab{c}}.
\newblock URL
  \url{https://ec.europa.eu/eurostat/documents/203647/771732/Guidelines+for+publication/0fff8d48-4bb4-4567-ba8e-eceb65ef5bc5}.
\newblock Last updated 3 September 2026, accessed 15 October 2026.

\bibitem[Chen and Witten(2023)]{ChenWitten2023}
Yiqun~T. Chen and Daniela~M. Witten.
\newblock Selective inference for k-means clustering.
\newblock \emph{Journal of Machine Learning Research}, 24\penalty0
  (152):\penalty0 1--41, 2023.
\newblock URL \url{http://jmlr.org/papers/v24/22-0371.html}.

\bibitem[Bergsma(2013)]{bergsma2013}
Wicher Bergsma.
\newblock A bias-correction for {Cram\'er's} {V} and {Tschuprow's} {T}.
\newblock \emph{Journal of the Korean Statistical Society}, 42\penalty0
  (3):\penalty0 323--328, 2013.
\newblock \doi{10.1016/j.jkss.2012.10.002}.

\bibitem[Hennig(2007)]{Hennig2007}
Christian Hennig.
\newblock Cluster-wise assessment of cluster stability.
\newblock \emph{Computational Statistics \& Data Analysis}, 52\penalty0
  (1):\penalty0 258--271, 2007.

\bibitem[Rand(1971)]{Rand1971}
William~M. Rand.
\newblock Objective criteria for the evaluation of clustering methods.
\newblock \emph{Journal of the American Statistical Association}, 66\penalty0
  (336):\penalty0 846--850, 1971.
\newblock \doi{10.1080/01621459.1971.10482356}.

\bibitem[Hubert and Arabie(1985)]{HubertArabie1985}
Lawrence Hubert and Phipps Arabie.
\newblock Comparing partitions.
\newblock \emph{Journal of Classification}, 2\penalty0 (1):\penalty0 193--218,
  1985.
\newblock \doi{10.1007/BF01908075}.

\bibitem[Jaccard(1912)]{Jaccard1912}
Paul Jaccard.
\newblock The distribution of the flora in the alpine zone.
\newblock \emph{New Phytologist}, 11\penalty0 (2):\penalty0 37--50, 1912.
\newblock \doi{10.1111/j.1469-8137.1912.tb05611.x}.

\bibitem[Rousseeuw(1987)]{Rousseeuw1987}
Peter~J. Rousseeuw.
\newblock Silhouettes: {A} graphical aid to the interpretation and validation
  of cluster analysis.
\newblock \emph{Journal of Computational and Applied Mathematics}, 20:\penalty0
  53--65, 1987.
\newblock \doi{10.1016/0377-0427(87)90125-7}.

\bibitem[Ward(1963)]{Ward1963}
Joe~H. Ward.
\newblock Hierarchical grouping to optimize an objective function.
\newblock \emph{Journal of the American Statistical Association}, 58\penalty0
  (301):\penalty0 236--244, 1963.
\newblock \doi{10.1080/01621459.1963.10500845}.

\bibitem[Virtanen et~al.(2020)Virtanen, Gommers, Oliphant, Haberland, Reddy,
  Cournapeau, Burovski, Peterson, Weckesser, Bright, {van der Walt}, Brett,
  Wilson, Millman, Mayorov, Nelson, Jones, Kern, Larson, Carey, Polat, Feng,
  Moore, {VanderPlas}, Laxalde, Perktold, Cimrman, Henriksen, Quintero, Harris,
  Archibald, Ribeiro, Pedregosa, {van Mulbregt}, and {SciPy 1.0
  Contributors}]{Virtanen2020}
Pauli Virtanen, Ralf Gommers, Travis~E. Oliphant, Matt Haberland, Tyler Reddy,
  David Cournapeau, Evgeni Burovski, Pearu Peterson, Warren Weckesser, Jonathan
  Bright, St{\'e}fan~J. {van der Walt}, Matthew Brett, Joshua Wilson, K.~Jarrod
  Millman, Nikolay Mayorov, Andrew R.~J. Nelson, Eric Jones, Robert Kern, Eric
  Larson, C~J Carey, {\.I}lhan Polat, Yu~Feng, Eric~W. Moore, Jake
  {VanderPlas}, Denis Laxalde, Josef Perktold, Robert Cimrman, Ian Henriksen,
  E.~A. Quintero, Charles~R. Harris, Anne~M. Archibald, Ant{\^o}nio~H. Ribeiro,
  Fabian Pedregosa, Paul {van Mulbregt}, and {SciPy 1.0 Contributors}.
\newblock {SciPy} 1.0: {Fundamental} algorithms for scientific computing in
  {Python}.
\newblock \emph{Nature Methods}, 17:\penalty0 261--272, 2020.
\newblock \doi{10.1038/s41592-019-0686-2}.

\bibitem[Sobol'(1993)]{Sobol1993}
Ilya~M. Sobol'.
\newblock Sensitivity estimates for nonlinear mathematical models.
\newblock \emph{Mathematical Modelling and Computational Experiments},
  1\penalty0 (4):\penalty0 407--414, 1993.

\bibitem[Borgonovo et~al.(2025)Borgonovo, Figalli, Plischke, and
  Savar{\'e}]{borgonovo2025ot}
Emanuele Borgonovo, Alessio Figalli, Elmar Plischke, and Giuseppe Savar{\'e}.
\newblock Global sensitivity analysis via optimal transport.
\newblock \emph{Management Science}, 71\penalty0 (5):\penalty0 3809--3828,
  2025.
\newblock \doi{10.1287/mnsc.2023.01796}.

\bibitem[Plischke et~al.(2013)Plischke, Borgonovo, and Smith]{Plischke2013}
Elmar Plischke, Emanuele Borgonovo, and Curtis~L. Smith.
\newblock Global sensitivity measures from given data.
\newblock \emph{European Journal of Operational Research}, 226\penalty0
  (3):\penalty0 536--550, 2013.
\newblock \doi{10.1016/j.ejor.2012.11.047}.

\bibitem[Saltelli et~al.(2010)Saltelli, Annoni, Azzini, Campolongo, Ratto, and
  Tarantola]{saltelli2010}
Andrea Saltelli, Paola Annoni, Ivano Azzini, Francesca Campolongo, Marco Ratto,
  and Stefano Tarantola.
\newblock Variance based sensitivity analysis of model output. {D}esign and
  estimator for the total sensitivity index.
\newblock \emph{Computer Physics Communications}, 181\penalty0 (2):\penalty0
  259--270, 2010.
\newblock \doi{10.1016/j.cpc.2009.09.018}.

\bibitem[Jansen(1999)]{jansen1999}
Michiel J.~W. Jansen.
\newblock Analysis of variance designs for model output.
\newblock \emph{Computer Physics Communications}, 117\penalty0 (1--2):\penalty0
  35--43, 1999.
\newblock \doi{10.1016/S0010-4655(98)00154-4}.

\bibitem[Friedman(2001)]{friedman2001}
Jerome~H. Friedman.
\newblock Greedy function approximation: A gradient boosting machine.
\newblock \emph{The Annals of Statistics}, 29\penalty0 (5):\penalty0
  1189--1232, 2001.
\newblock \doi{10.1214/aos/1013203451}.

\bibitem[Owen(2014)]{owen2014}
Art~B. Owen.
\newblock {S}obol' indices and {S}hapley value.
\newblock \emph{SIAM/ASA Journal on Uncertainty Quantification}, 2\penalty0
  (1):\penalty0 245--251, 2014.
\newblock \doi{10.1137/130936233}.

\bibitem[Song et~al.(2016)Song, Nelson, and Staum]{song2016}
Eunhye Song, Barry~L. Nelson, and Jeremy Staum.
\newblock {S}hapley effects for global sensitivity analysis: Theory and
  computation.
\newblock \emph{SIAM/ASA Journal on Uncertainty Quantification}, 4\penalty0
  (1):\penalty0 1060--1083, 2016.
\newblock \doi{10.1137/15M1048070}.

\bibitem[Marrel et~al.(2012)Marrel, Iooss, Da~Veiga, and Ribatet]{marrel2012}
Amandine Marrel, Bertrand Iooss, S{\'e}bastien Da~Veiga, and Mathieu Ribatet.
\newblock Global sensitivity analysis of stochastic computer models with joint
  metamodels.
\newblock \emph{Statistics and Computing}, 22\penalty0 (3):\penalty0 833--847,
  2012.
\newblock \doi{10.1007/s11222-011-9274-8}.

\bibitem[Sarrazin et~al.(2016)Sarrazin, Pianosi, and Wagener]{sarrazin2016}
Fanny Sarrazin, Francesca Pianosi, and Thorsten Wagener.
\newblock Global sensitivity analysis of environmental models: Convergence and
  validation.
\newblock \emph{Environmental Modelling \& Software}, 79:\penalty0 135--152,
  2016.
\newblock \doi{10.1016/j.envsoft.2016.02.005}.

\bibitem[Lo~Piano(2026)]{LoPiano2026Pipeline}
Samuele Lo~Piano.
\newblock {HETUS} household electricity profiling pipeline.
\newblock Zenodo, 2026.
\newblock URL \url{https://doi.org/10.5281/zenodo.24983818}.
\newblock Software, version 1.1.0.

\bibitem[Broto et~al.(2020)Broto, Bachoc, and Depecker]{broto2020}
Baptiste Broto, Fran{\c{c}}ois Bachoc, and Marine Depecker.
\newblock Variance reduction for estimation of {S}hapley effects and adaptation
  to unknown input distribution.
\newblock \emph{SIAM/ASA Journal on Uncertainty Quantification}, 8\penalty0
  (2):\penalty0 693--716, 2020.
\newblock \doi{10.1137/18M1234631}.

\bibitem[Pfister et~al.(2013)Pfister, Schwarz, Janczyk, Dale, and
  Freeman]{pfister2013}
Roland Pfister, Katharina~A. Schwarz, Markus Janczyk, Rick Dale, and
  Jonathan~B. Freeman.
\newblock Good things peak in pairs: A note on the bimodality coefficient.
\newblock \emph{Frontiers in Psychology}, 4, art.~700, 2013.
\newblock \doi{10.3389/fpsyg.2013.00700}.

\bibitem[Irpino and Verde(2015)]{irpino2015}
Antonio Irpino and Rosanna Verde.
\newblock Basic statistics for distributional symbolic variables: A new
  metric-based approach.
\newblock \emph{Advances in Data Analysis and Classification}, 9\penalty0
  (2):\penalty0 143--175, 2015.
\newblock \doi{10.1007/s11634-014-0176-4}.

\bibitem[Iman and Conover(1987)]{iman1987}
Ronald~L. Iman and W.~J. Conover.
\newblock A measure of top-down correlation.
\newblock \emph{Technometrics}, 29\penalty0 (3):\penalty0 351--357, 1987.
\newblock \doi{10.1080/00401706.1987.10488244}.

\bibitem[Joe and Kuo(2008)]{joe2008sobol}
Stephen Joe and Frances~Y. Kuo.
\newblock Constructing {S}obol sequences with better two-dimensional
  projections.
\newblock \emph{SIAM Journal on Scientific Computing}, 30\penalty0
  (5):\penalty0 2635--2654, 2008.
\newblock \doi{10.1137/070709359}.

\bibitem[Owen(1995)]{owen1995}
Art~B. Owen.
\newblock Randomly permuted $(t,m,s)$-nets and $(t,s)$-sequences.
\newblock In \emph{Monte Carlo and Quasi-Monte Carlo Methods in Scientific
  Computing}, volume 106 of \emph{Lecture Notes in Statistics}, pages 299--317.
  Springer, New York, 1995.
\newblock \doi{10.1007/978-1-4612-2552-2_19}.

\bibitem[Iooss and Prieur(2019)]{iooss2019}
Bertrand Iooss and Cl{\'e}mentine Prieur.
\newblock {S}hapley effects for sensitivity analysis with correlated inputs:
  Comparisons with {S}obol' indices, numerical estimation and applications.
\newblock \emph{International Journal for Uncertainty Quantification},
  9\penalty0 (5):\penalty0 493--514, 2019.

\end{thebibliography}

\clearpage
\FloatBarrier
\begin{center}
{\Large\bfseries Supporting Information\par}
\vspace{6pt}
{\large
Activity-Associated Appliance-Load Profiles of European Households from
Time-Use Surveys: Multi-Level Clustering, Drivers and Robustness
\par}
\vspace{4pt}
{Samuele Lo Piano\par}
\end{center}

\setcounter{section}{0}\setcounter{figure}{0}\setcounter{table}{0}\setcounter{equation}{0}
\renewcommand{\thesection}{S\arabic{section}}
\renewcommand{\thetable}{S\arabic{table}}
\renewcommand{\thefigure}{S\arabic{figure}}
\renewcommand{\theequation}{S\arabic{equation}}
\renewcommand{\theHsection}{S\arabic{section}}
\renewcommand{\theHtable}{S\arabic{table}}
\renewcommand{\theHfigure}{S\arabic{figure}}
\renewcommand{\theHequation}{S\arabic{equation}}
\captionsetup{font=small, labelfont=bf, skip=4pt}
\captionsetup[figure]{position=top}
\captionsetup[table]{position=top}
\renewcommand{\arraystretch}{1.12}
\setlength{\LTcapwidth}{\textwidth}
\let\SIsection\section
\renewcommand{\section}{\FloatBarrier\SIsection}

This Supporting Information gives the mapping of activity codes to appliance
power (Section~\ref{SI-sec:mapping_si}), the comparison with the measured
profiles and the bands of energy and peak by day type
(Section~\ref{SI-sec:measured_si}), the design, results, convergence and
estimators of the global uncertainty and sensitivity analysis of Section 3.8
of the paper (Sections~\ref{SI-sec:design} to~\ref{SI-sec:relations}), the checks on
the microdata (Section~\ref{SI-sec:checks}), and additional figures
(Section~\ref{SI-sec:appendix}).
Sections, tables and figures without the prefix S refer to the paper, whose
terms are kept here.
The works cited here are listed, after those of the paper, in its reference
list.
The coincident peak is the sample-coincident peak of the paper, and the
predictable-peak share is output Y2, the share of household-days in clusters
with concentrated peak times.

\section{Mapping of activity codes to appliance power}\label{SI-sec:mapping_si}

The lookup table of the reconstruction links each of the 108 HETUS activity
codes to an appliance power (Section 2.6 of the paper).
It is published in full in the repository
(\path{data/HETUS_mapped_data.csv}), with the description of each code, the
flags of the activities that need light or water, and age-specific metabolic
rates, which the pipeline computes for a later coupling with a thermal model
and which no result of the paper uses.
Table~\ref{SI-tab:mapping} lists the 28 codes that draw power at the canonical
settings, with the factor of the uncertainty and sensitivity analysis that
varies their power
and its range (Table 3 of the paper).
The other 80 codes, sleep, eating, work, study, travel and the
activities away from home among them, draw no power, and an activity draws
power only when it is recorded at home.

{\footnotesize
\begin{longtable}{rp{7.2cm}rcr}
\caption{Activity codes with an appliance power at the canonical settings,
with the factor of the uncertainty and sensitivity analysis that varies their
power and its
range.}\label{SI-tab:mapping}\\
\toprule
Code & Activity & Power (W) & Factor & Range (W) \\
\midrule
\endfirsthead
\toprule
Code & Activity & Power (W) & Factor & Range (W) \\
\midrule
\endhead
\bottomrule
\endfoot
31 & Washing and dressing & 5 & X6 & 0 to 20 \\
39 & Other or unspecified personal care  & 5 & X6 & 0 to 20 \\
311 & Food preparation, baking and preserving  & 810 & X1 & 400 to 1{,}200 \\
321 & Cleaning dwelling & 620 & X3 & 300 to 1{,}000 \\
329 & Other or unspecified household upkeep  & 5 & X6 & 0 to 20 \\
331 & Laundry & 530 & X2 & 250 to 800 \\
332 & Ironing & 2{,}800 & X2 & 1{,}000 to 2{,}800 \\
333 & Handicraft and producing textiles & 5 & X6 & 0 to 20 \\
351 & House construction and renovation & 5 & X6 & 0 to 20 \\
352 & Repairs of dwelling & 5 & X6 & 0 to 20 \\
353 & Making, repairing and maintaining equipment  & 5 & X6 & 0 to 20 \\
359 & Other or unspecified construction and repairs  & 5 & X6 & 0 to 20 \\
363 & Personal services & 5 & X6 & 0 to 20 \\
371 & Household management & 70 & X6 & 20 to 150 \\
421 & Construction and repairs as help & 5 & X6 & 0 to 20 \\
513 & Celebrations & 5 & X6 & 0 to 20 \\
514 & Telephone conversation  & 5 & X6 & 0 to 20 \\
529 & Other or unspecified entertainment and culture  & 5 & X6 & 0 to 20 \\
619 & Other or unspecified sports or outdoor activities  & 5 & X6 & 0 to 20 \\
719 & Other or unspecified hobbies  & 5 & X6 & 0 to 20 \\
721 & Computing and programming  & 201 & X5 & 40 to 250 \\
722 & Information by computing  & 201 & X5 & 40 to 250 \\
723 & Communication by computing  & 201 & X5 & 40 to 250 \\
729 & Other or unspecified computing  & 201 & X5 & 40 to 250 \\
732 & Parlour games and play  & 5 & X6 & 0 to 20 \\
733 & Computer games & 210 & X5 & 40 to 250 \\
821 & Watching TV, video or DVD  & 71 & X4 & 50 to 200 \\
831 & Listening to radio or recordings  & 5 & X4 & 5 to 30 \\
\end{longtable}}

\section{Comparison with the measured profiles, and bands by day type}\label{SI-sec:measured_si}

The metrics are those of Section 2.9 of the paper, computed on the hourly
means of all days, without the days on which the clocks go forward, which
have 23 hours.
On the shapes with the minimum removed, the normalised RMSE would be 0.49 for
Belgium and 0.47 for France in the canonical run, and 0.30 and 0.33 at the
median of the runs (0.24 to 0.45 and 0.26 to 0.46), against 0.58, 0.60, 0.23
and 0.25 with the minimum kept, as reported.
Table 11 and Figure 6 of the paper give the agreement of the canonical run and
of the 4{,}096 runs in the metrics of the paper.

Output Y11, the ratio of the evening to the midday maximum, is computed for
France, whose sample is more than three times the Belgian one (18{,}359
against 5{,}414 household-days).
The same ratio for Belgium, computed from the mean profiles of the runs
(\path{tools/findings_over_runs.py}), has a median of 0.94 (0.81 to 1.46 in
nine runs out of ten), against 1.35 measured, and puts the evening maximum
above the midday one in 35\% of the runs, against 50\% for France, whose
measured ratio is 1.31.
Over the runs the two ratios have a rank correlation of 0.72 and the same
leading factors: lighting, with first-order indices of 0.29 for Belgium and
0.38 for France, television (0.17 and 0.08) and cooking (0.12 and 0.07).
Only the survey weights differ, with an index of 0.15 for France and none for
Belgium.

\begin{figure}[htbp]
\centering
\caption{OT index of each factor on the hourly mean of the pooled profile, all
days, at 4{,}096 runs. Blank where the index does not clear its dummy or stays
below 0.02. Factors without any such hour are not shown.}\label{SI-fig:hourly}
\includegraphics[width=\textwidth]{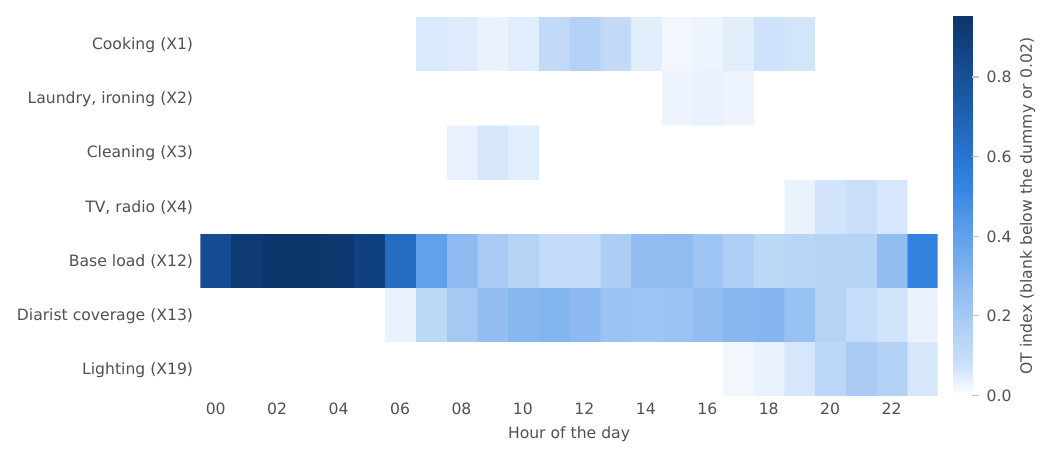}
\end{figure}

Figure~\ref{SI-fig:hourly} breaks the pooled profile of the runs down by hour.
The base load decides the night, where nothing else draws power, and still
holds an index of 0.1 to 0.4 in the daytime hours.
Diarist coverage matters from the morning to the late evening (OT index up to
0.30 around midday and 0.29 at 18:00), since counting every diarist adds the
appliance use of the other members of the household.
Cooking shows at breakfast, lunch and dinner, and lighting and television
between 20:00 and 22:00, where lighting reaches 0.19.
Lighting, which lies outside the activity-associated load, is thus the factor that shapes the
hours in which the reconstruction and the measured profiles part.

Table 7 of the paper gives the mean daily energy and the sample-coincident
peak per household of every country over all days, with their bands over the
runs.
Table~\ref{SI-tab:bands_daytype} gives them by day type.

{\footnotesize
\begin{longtable}{llrrrrrr}
\caption{Mean daily energy and sample-coincident peak per household by country
and day type: the canonical run, the activity-associated load alone, and the
median and 5th to 95th percentile of the 4{,}096 runs, which add lighting, a
base load and the run-on of washing machines and vary the other factors.}\label{SI-tab:bands_daytype}\\
\toprule
 & & \multicolumn{3}{c}{Mean daily energy (kWh)} & \multicolumn{3}{c}{Sample-coincident peak (W)} \\
\cmidrule(lr){3-5}\cmidrule(lr){6-8}
Country & Day type & Canonical & Median & 5th to 95th & Canonical & Median & 5th to 95th \\
\midrule
\endfirsthead
\toprule
Country & Day type & Canonical & Median & 5th to 95th & Canonical & Median & 5th to 95th \\
\midrule
\endhead
\bottomrule
\endfoot
BE & Working & 2.24 & 3.20 & 1.69 to 4.81 & 236 & 239 & 145 to 379 \\
 & Non-working & 2.45 & 3.26 & 1.70 to 4.97 & 290 & 250 & 146 to 420 \\
\addlinespace[2pt]
EE & Working & 2.22 & 3.02 & 1.52 to 4.66 & 202 & 217 & 127 to 338 \\
 & Non-working & 2.67 & 3.32 & 1.72 to 5.14 & 228 & 218 & 128 to 347 \\
\addlinespace[2pt]
EL & Working & 3.34 & 4.33 & 2.64 to 6.28 & 319 & 324 & 212 to 482 \\
 & Non-working & 3.41 & 4.32 & 2.60 to 6.28 & 378 & 368 & 231 to 559 \\
\addlinespace[2pt]
ES & Working & 2.53 & 3.42 & 1.78 to 5.31 & 276 & 264 & 156 to 441 \\
 & Non-working & 2.46 & 3.41 & 1.78 to 5.31 & 302 & 278 & 162 to 495 \\
\addlinespace[2pt]
FI & Working & 1.73 & 2.88 & 1.47 to 4.40 & 147 & 200 & 118 to 303 \\
 & Non-working & 2.07 & 3.19 & 1.73 to 4.85 & 182 & 209 & 126 to 316 \\
\addlinespace[2pt]
FR & Working & 2.11 & 3.08 & 1.74 to 4.60 & 243 & 256 & 160 to 399 \\
 & Non-working & 2.28 & 3.16 & 1.81 to 4.66 & 301 & 263 & 166 to 423 \\
\addlinespace[2pt]
HU & Working & 1.38 & 2.78 & 1.56 to 4.05 & 162 & 216 & 137 to 300 \\
 & Non-working & 1.83 & 3.19 & 1.89 to 4.56 & 278 & 294 & 195 to 445 \\
\addlinespace[2pt]
IT & Working & 3.62 & 3.63 & 1.62 to 6.33 & 359 & 294 & 154 to 574 \\
 & Non-working & 3.47 & 3.65 & 1.69 to 6.23 & 386 & 288 & 152 to 574 \\
\addlinespace[2pt]
LU & Working & 2.51 & 2.99 & 1.31 to 4.93 & 287 & 244 & 131 to 413 \\
 & Non-working & 2.87 & 3.28 & 1.56 to 5.33 & 349 & 259 & 142 to 497 \\
\addlinespace[2pt]
NL & Working & 0.94 & 2.45 & 1.28 to 3.64 & 128 & 194 & 121 to 276 \\
 & Non-working & 1.11 & 2.59 & 1.39 to 3.82 & 134 & 192 & 121 to 269 \\
\addlinespace[2pt]
NO & Working & 0.93 & 2.55 & 1.35 to 3.77 & 92 & 186 & 115 to 263 \\
 & Non-working & 1.34 & 2.82 & 1.58 to 4.12 & 109 & 183 & 115 to 255 \\
\addlinespace[2pt]
PL & Working & 2.21 & 3.29 & 1.86 to 4.86 & 226 & 243 & 150 to 359 \\
 & Non-working & 2.25 & 3.36 & 1.93 to 4.93 & 296 & 278 & 173 to 443 \\
\addlinespace[2pt]
RO & Working & 3.14 & 3.56 & 1.57 to 6.50 & 301 & 280 & 136 to 552 \\
 & Non-working & 2.86 & 3.57 & 1.61 to 6.40 & 312 & 273 & 137 to 564 \\
\addlinespace[2pt]
RS & Working & 2.78 & 3.80 & 2.15 to 5.70 & 238 & 267 & 165 to 404 \\
 & Non-working & 3.05 & 3.95 & 2.25 to 5.94 & 313 & 296 & 181 to 484 \\
\addlinespace[2pt]
UK & Working & 2.19 & 3.17 & 1.58 to 4.98 & 217 & 232 & 130 to 376 \\
 & Non-working & 2.55 & 3.43 & 1.80 to 5.34 & 236 & 236 & 137 to 382 \\
\addlinespace[2pt]
All countries & Working & 2.29 & 3.32 & 1.77 to 4.96 & 202 & 235 & 141 to 351 \\
 & Non-working & 2.48 & 3.41 & 1.89 to 5.03 & 273 & 253 & 155 to 396 \\
\end{longtable}}

\section{Design of the uncertainty and sensitivity analysis}\label{SI-sec:design}

\subsection{The sample}\label{SI-sec:sample}

Each run evaluates the model of \code{gsa/model.py} at one point of a
scrambled Sobol' sequence over 26 coordinates (seed 20261119): one for each of
the 21 factors of Table 3 of the paper and five matched dummies, which
enter the analysis but not the model.
The first 4{,}096 points were run on the microdata with 20 K-means starts
(median 40~s per run), in three steps of 1{,}024, 2{,}048 and 4{,}096 runs in
the same environment, each share holding the runs of the previous one
unchanged.
The model is deterministic: runs repeated at the same point gave the same
value of every output to the last digit.
The powers are log-uniform, since a power is uncertain by a factor rather than
by a fixed number of watts: every doubling of power within a range is equally
likely, where a law uniform in watts would put more of the mass at the upper
end (for 400 to 1{,}200~W, 63\% above the geometric midpoint of 693~W instead
of half).
To measure the share of the two seeds, the first 256 points were run again
with both seeds redrawn, and again with the seed of K-means alone redrawn
(Section~\ref{SI-sec:budget}).
Before the sample, \code{gsa.check} ran the model at the canonical settings
and reproduced the canonical run of the paper exactly: the same labels and
K in all 48 solutions, the same 681 published Cram\'er's $V$, the same
day-type changes and mean profiles, and circular SDs of peak time within
$3\times10^{-15}$~rad.
The canonical outputs given here are those of that check.
No run failed and no output is missing.
Every value that left the machine holding the microdata is an aggregate over
at least 50 household-days (shares and means of published groups, statistics
of published tests, mean profiles of countries and day types).

\subsection{The outputs}\label{SI-sec:outputs}

The twelve outputs are defined in Section 3.8 of the paper.
Y8, the agreement of the global partition of a run with the canonical one, is
the adjusted Rand index \citep{HubertArabie1985} of Section 3.5 of the paper, over
the household-days of the canonical run and without survey weights.
With $n_{ij}$ the number of household-days in cluster $i$ of one partition and
cluster $j$ of the other, and $a_i$ and $b_j$ the cluster sizes,
\begin{equation*}
\mathrm{ARI} = \frac{\sum_{ij} \binom{n_{ij}}{2}
  - \sum_i \binom{a_i}{2} \sum_j \binom{b_j}{2} \Big/ \binom{n}{2}}
 {\tfrac{1}{2} \left[ \sum_i \binom{a_i}{2} + \sum_j \binom{b_j}{2} \right]
  - \sum_i \binom{a_i}{2} \sum_j \binom{b_j}{2} \Big/ \binom{n}{2}},
\end{equation*}
which is one for identical partitions whatever the labels, zero on average for
random partitions with the same cluster sizes, and can be negative.
It allows different numbers of clusters in the two partitions.

\subsection{Estimators}\label{SI-sec:estimators}

The first-order index of factor $X_i$ and the optimal-transport (OT) index are
computed from the runs by classes,
\begin{equation*}
\hat S_i = \frac{1}{\widehat{\mathrm{Var}}\,Y}\sum_{c}\frac{n_c}{n}\left(\bar
y_c - \bar y\right)^2, \qquad
\hat\iota_i = \frac{1}{2\,\widehat{\mathrm{Var}}\,Y}\sum_{c}\frac{n_c}{n}\,
W_2^2\!\left(\hat F_c,\hat F\right),
\end{equation*}
with one class per level of a discrete factor and
$\min(25,\lfloor\sqrt n\rfloor)$ quantile classes of a continuous one (one
fewer when that is a power of two), where $W_2$ is the exact one-dimensional
Wasserstein distance between the outputs of the runs in class $c$ and those of
all runs \citep{borgonovo2025ot}.
Since $W_2^2$ is at least the squared difference of the means,
$\hat S_i/2\le\hat\iota_i$ in every sample, and the code checks it.
Both indices look at one factor at a time, which a fixed sample of runs
supports well.

Total indices, and the Shapley effects of Section~\ref{SI-sec:brackets}, look at
many factors at once: the total index $T_i$ is the expected variance left when
every factor but $X_i$ is fixed.
From a fixed sample this needs either neighbours in the space of the other
factors or a function fitted to the runs.
Nearest-neighbour estimators \citep{broto2020} are unreliable on this sample,
since seven of the fifteen players are discrete and their ties leave the
choice of neighbours to the order of the runs.
A design run on the model itself, with pick-freeze samples, would avoid both,
but it needs $N(k+2)$ runs, some 9{,}700 for 512 base points and 17 groups of
factors.
The total indices are therefore those of a surrogate: a gradient-boosting
regression \citep{friedman2001} of each output on the 19 factors other than
the seeds and on the continuous dummy, fitted to the runs (500 iterations,
learning rate 0.05, 15 leaves, at least 10 runs per leaf, categorical splits
for the factors with levels).
On it, the first-order and total indices follow from the pick-freeze
estimators of \citet{saltelli2010} and \citet{jansen1999} on $2^{15}$ pairs of
independent points, as shares of the variance of the output of the model.
They cover what the surrogate reproduces, which its five-fold cross-validated
$R^2$ and the share of the variance it reproduces measure.

The two seeds, X8 for the draw of the country multipliers and X21 for K-means,
are factors of the sample like the others, but their values carry no order
that a class or a surrogate could use: neighbouring values of a seed give
unrelated draws.
The class-based estimators therefore give them indices near zero whatever
their effect, and the surrogate leaves them out, so that it estimates the mean
of each output over the seeds, as a function of the other 19 factors.
The seeds are treated instead as the uncontrollable inputs of a stochastic
model \citep{marrel2012}.
Their total index, which holds their first-order effect and all their
interactions, is measured on the model itself from the reruns of the first
256 points with the seeds redrawn, by the estimator of \citet{jansen1999},
$T = \mathrm{E}[(y - y')^2] / (2\,\mathrm{Var}\,Y)$ over the pairs of runs.
Since $(y - y')^2/2$ estimates without bias the variance that the seeds leave
at that point, its mean within the classes of a factor says whether the
factor modulates their effect.
The variance of every output then splits exactly into the part of the 19
factors, the variance of the mean over the seeds, and the part of the seeds,
the mean of the variance they leave.
The total indices of the surrogate hold only terms without a seed, so a
factor that acts with a seed, as the spread of the multipliers X7 does with
their draw X8, has its interaction counted with the seed.

The first-order and OT indices come with 500 bootstrap resamples of the runs
and the total indices of the surrogate with 50 refits on resampled runs.
Resampling repeats runs, which raises the bias of a class-based estimator, so
the resampled indices sit above the point estimate, by up to a few hundredths
for the OT index, and the intervals reported are the percentile intervals
shifted by that bias.
An index reads as non-zero when the 2.5th percentile of its resamples lies
above the 95th percentile of those of its matched dummy (the dummy with the
same number of levels, or the continuous one), and above zero.
Convergence is judged at 4{,}096 runs with the statistics of
\citet{sarrazin2016}: the 95th percentile over the resamples of the adjusted
rank difference (converged below 1), the widest interval among the factors
read as zero and among those read as non-zero (below 0.05), and the largest
change of an index over the last doubling of the nested designs, from 2{,}048
to 4{,}096 runs (below 0.02).

\section{Uncertainty of the outputs}\label{SI-sec:ua}

\begin{figure}[htbp]
\centering
\caption{Distribution of every output over the 4{,}096 runs, stacked by
diarist coverage, with the canonical value as a dashed line and its percentile
among the runs. A bar that holds more than a fifth of the runs is cut and
labelled.}\label{SI-fig:distributions}
\includegraphics[width=\textwidth]{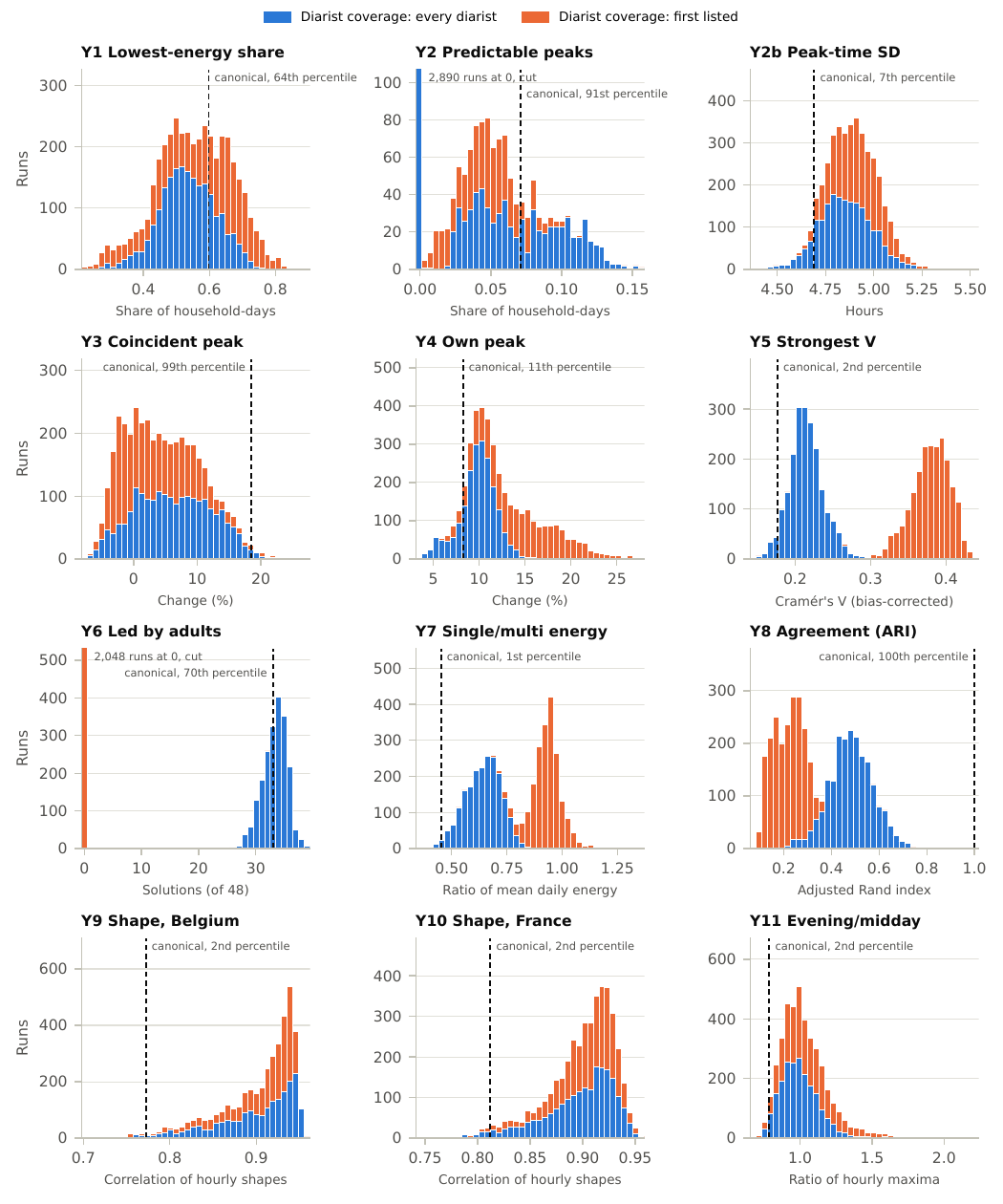}
\end{figure}

Table 10 of the paper gives the median and the 5th to 95th percentile of every
output over the 4{,}096 runs, and Table~\ref{SI-tab:distributions} and
Figure~\ref{SI-fig:distributions} the shape of their distributions.

Section 4.5 of the paper names the main features: two modes set by diarist
coverage in the results on drivers, the runs in which the predictable-peak
share (Y2) is zero, and the long tails of the comparisons with the measured
profiles.
The modes of the strongest association (Y5) lie at 0.21 with every diarist and
0.38 with the first-listed diarist alone, and those of the number of solutions
led by the number of adults (Y6) at 34 and 0.
The bimodality coefficient of Y5 to Y8 is 0.55 to 0.97, close to or above the
value of 0.555 that separates unimodal from bimodal distributions
\citep{pfister2013}.
The largest change of the own peak between day types (Y4) is a mixture of the
same kind with overlapping components, the first-listed one twice as wide
(standard deviations of 2.0 and 4.2 points).
The correlations with the measured shapes of Belgium and France (Y9, Y10) lie
mostly between 0.85 and 0.95, with tails down to 0.70 and 0.75, and the tail
of the French ratio of evening to midday maximum (Y11) reaches 2.2.
The share in the lowest-energy group (Y1), the dispersion of peak times (Y2b)
and the change of the coincident peak (Y3) are unimodal and close to
symmetric.

The take-home message is that the outputs are skewed, zero-inflated or
bimodal, and that the modes come mostly from one modelling choice, diarist
coverage.
A summary by the variance alone misses part of this, which is what the OT
indices are there for.

\begin{table}[htbp]
\centering
\caption{Uncertainty analysis: moments and shape of every output over the runs of the sample. Table 10 of the paper gives the canonical value, its percentile among the runs, the median and the 5th to 95th percentile. Skewness and excess kurtosis bias-corrected. BC is the bimodality coefficient of Pfister et al. (2013), above 0.555 for a bimodal or strongly skewed distribution. Spike: share of the runs at one value, where it exceeds a fifth.}\label{SI-tab:distributions}
\footnotesize
\begin{tabular}{lrrrrrl}
\toprule
Output & Mean & SD & Skewness & Excess kurtosis & BC & Spike \\
\midrule
Y1 Lowest-energy share & 0.552 & 0.113 & $-$0.20 & $-$0.27 & 0.38 &  \\
Y2 Predictable-peak share & 0.018 & 0.032 & 1.77 & 2.20 & 0.79 & 71\% at 0 \\
Y2b Peak-time SD (h) & 4.88 & 0.13 & 0.03 & 0.16 & 0.32 &  \\
Y3 Coincident peak (\%) & 4.71 & 5.95 & 0.37 & $-$0.58 & 0.47 &  \\
Y4 Own peak (\%) & 12.19 & 4.07 & 0.87 & 0.53 & 0.50 &  \\
Y5 Strongest $V$ & 0.297 & 0.086 & 0.03 & $-$1.73 & 0.79 &  \\
Y6 Solutions led by adults & 17 & 16.7 & 0.02 & $-$1.97 & 0.97 & 50\% at 0 \\
Y7 Single/multi energy & 0.782 & 0.162 & $-$0.11 & $-$1.16 & 0.55 &  \\
Y8 Agreement (ARI) & 0.348 & 0.154 & 0.24 & $-$1.10 & 0.56 &  \\
Y9 Shape, Belgium & 0.901 & 0.046 & $-$1.29 & 1.19 & 0.64 &  \\
Y10 Shape, France & 0.899 & 0.033 & $-$1.15 & 1.26 & 0.54 &  \\
Y11 Evening/midday, France & 1.026 & 0.166 & 1.41 & 4.15 & 0.42 &  \\
\bottomrule
\end{tabular}
\end{table}

\section{What drives the outputs}\label{SI-sec:drivers}

\subsection{Total and first-order indices}\label{SI-sec:totals}

\begin{figure}[htbp]
\centering
\caption{First-order and OT indices of the runs and total indices of the
surrogate at 4{,}096 runs, with 95\% intervals, for the factors read as
non-zero and of at least 0.02 in at least one family, the appliance powers one
by one.}\label{SI-fig:indices}
\includegraphics[width=\textwidth]{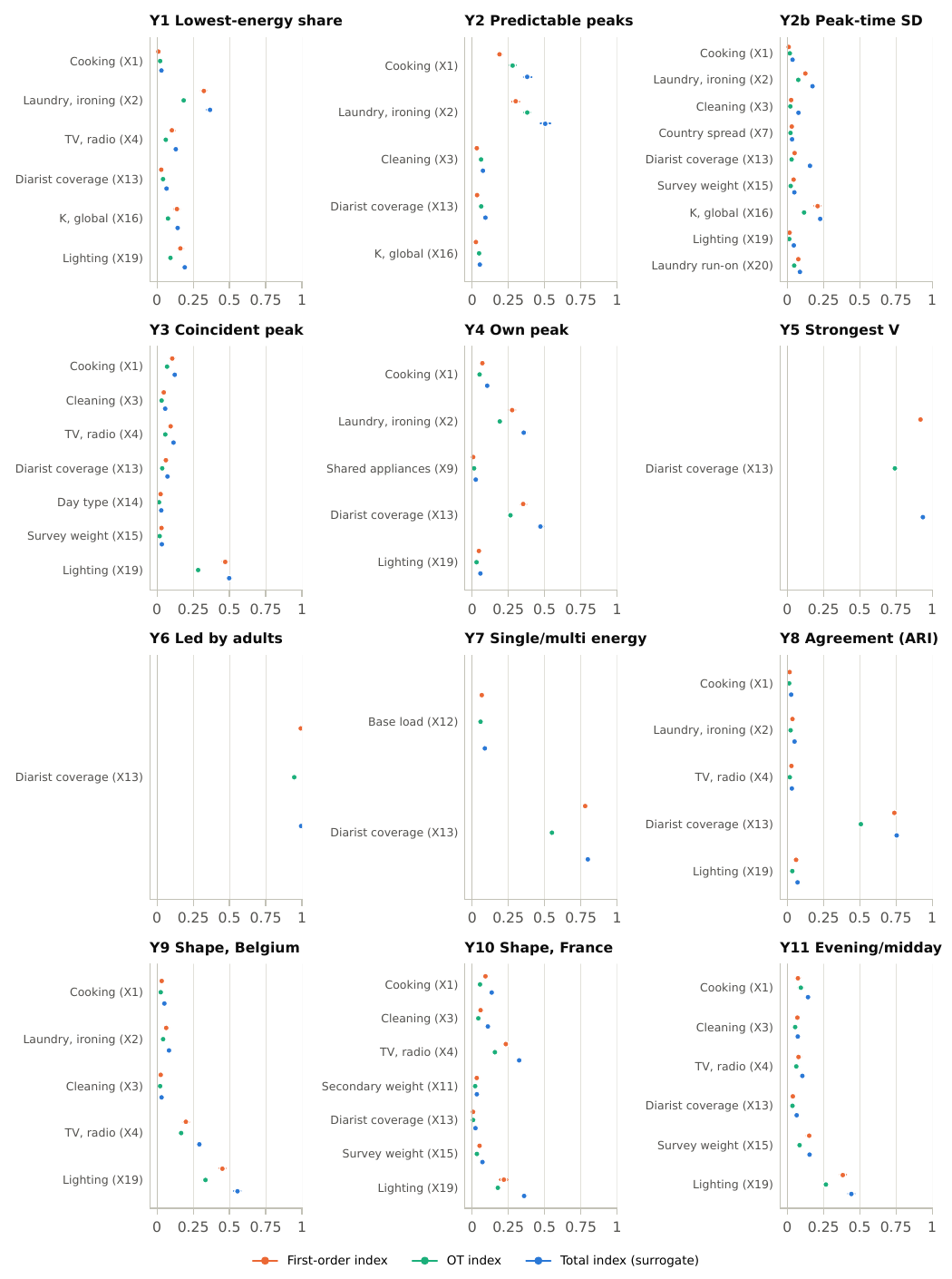}
\end{figure}

Figure 4 of the paper gives the total and first-order indices of every factor
whose total index reaches 0.02 on some output, Section 4.5 of the paper
describes them, and Figure 5 of the paper shows the outputs against their
leading factors.
Table~\ref{SI-tab:totals} gives the indices of
every factor with their intervals and the OT indices, and
Figure~\ref{SI-fig:indices} draws the three families side by side.
Three points complement the paper.
First, the surrogate reproduces 0.73 (Y2b) to 0.996 (Y6) of the variance of
the outputs, with cross-validated $R^2$ from 0.79 to 1.00, its total indices
lie within the bounds $S_i \le T_i \le S_i + I$ that the first-order indices
and the interactions give without it (Section~\ref{SI-sec:budget}), and the total
indices of the continuous dummy are 0.001 or less, so total indices below 0.01
are read as negligible.
Second, among the factors with little effect the largest total indices are
0.033 for the spread of the country multipliers by itself (X7) and for the
weight of secondary activities (X11), 0.029 for the definition of the day type
(X14), 0.025 for the shared-appliance rule (X9), 0.004 or less for the powers
of computing (X5) and of household management and the 5-W activities (X6),
0.002 for ownership (X10), and 0.001 or less for the number of clusters of the
stratified solutions (X17) and the share of variance kept by PCA (X18).
Third, besides naming the same leading factor for 11 of the 12 outputs, the
total and first-order indices order the 19 factors alike, with top-down
correlations of 0.90 to 0.99.
The exception is the French shape (Y10), where the first-order index puts
television first (0.23 against 0.22 for lighting) and the total and OT
indices put lighting first (0.36 and 0.18), because lighting acts more through
interactions and on the spread of the output.

{\small
\begin{longtable}{lrrrrr}
\caption{Indices at 4,096 runs for the factors read as non-zero in at least one family: total index $T_i$ of the surrogate as a share of Var $Y$, with the 95\% interval of 50 bootstrap refits, and the first-order ($S_i$) and OT ($\iota_i$) indices computed from the runs. $^{\circ}$: not read as non-zero in that family. The seeds: total index on the model from the reruns of 256 points with the seeds redrawn, with a bootstrap interval over the points. $S_i + I$: the upper end of the bracket $S_i \le T_i \le S_i + I$ that the runs and the reruns give without a surrogate, $I$ being the share of all the interactions among the factors in Table~\ref{SI-tab:budget}.}\label{SI-tab:totals}\\
\toprule
Output and factor & $T_i$ & 95\% interval & $S_i$ & $\iota_i$ & $S_i + I$ \\
\midrule
\endfirsthead
\toprule
Output and factor & $T_i$ & 95\% interval & $S_i$ & $\iota_i$ & $S_i + I$ \\
\midrule
\endhead
\bottomrule
\endfoot
\multicolumn{6}{l}{Y1 Share in the lowest-energy group} \\
\multicolumn{6}{l}{\quad surrogate reproduces 0.85 of the variance; interactions among the factors $I$ = 0.141} \\
\quad Cooking (X1) & 0.030 & 0.027 to 0.033 & 0.009$^{\circ}$ & 0.022 & 0.150 \\
\quad Laundry, ironing (X2) & 0.366 & 0.342 to 0.378 & 0.323 & 0.184 & 0.464 \\
\quad TV, radio (X4) & 0.130 & 0.123 to 0.138 & 0.103 & 0.061 & 0.244 \\
\quad Diarist coverage (X13) & 0.066 & 0.062 to 0.070 & 0.029 & 0.042 & 0.170 \\
\quad K, global (X16) & 0.142 & 0.136 to 0.152 & 0.138 & 0.076 & 0.279 \\
\quad Lighting (X19) & 0.191 & 0.182 to 0.200 & 0.161 & 0.093 & 0.302 \\
\quad Laundry run-on (X20) & 0.010 & 0.009 to 0.012 & 0.012 & 0.010$^{\circ}$ & 0.153 \\
\quad K-means seed (X21), reruns & 0.018 & 0.009 to 0.030 & -- & -- & -- \\
\quad Seeds together, reruns & 0.067 & 0.045 to 0.093 & -- & -- & -- \\
\addlinespace
\multicolumn{6}{l}{Y2 Share in predictable-peak groups} \\
\multicolumn{6}{l}{\quad surrogate reproduces 0.82 of the variance; interactions among the factors $I$ = 0.374} \\
\quad Cooking (X1) & 0.380 & 0.357 to 0.411 & 0.189 & 0.279 & 0.563 \\
\quad Laundry, ironing (X2) & 0.504 & 0.471 to 0.540 & 0.301 & 0.380 & 0.674 \\
\quad Cleaning (X3) & 0.075 & 0.064 to 0.084 & 0.032 & 0.062 & 0.406 \\
\quad Diarist coverage (X13) & 0.092 & 0.083 to 0.103 & 0.034 & 0.063 & 0.408 \\
\quad K, global (X16) & 0.053 & 0.044 to 0.062 & 0.026 & 0.048 & 0.400 \\
\quad K-means seed (X21), reruns & 0.029 & 0.012 to 0.052 & -- & -- & -- \\
\quad Seeds together, reruns & 0.041 & 0.025 to 0.058 & -- & -- & -- \\
\addlinespace
\multicolumn{6}{l}{Y2b Mean SD of peak time} \\
\multicolumn{6}{l}{\quad surrogate reproduces 0.73 of the variance; interactions among the factors $I$ = 0.308} \\
\quad Cooking (X1) & 0.037 & 0.032 to 0.042 & 0.010$^{\circ}$ & 0.018 & 0.318 \\
\quad Laundry, ironing (X2) & 0.174 & 0.163 to 0.185 & 0.125 & 0.076 & 0.433 \\
\quad Cleaning (X3) & 0.078 & 0.070 to 0.084 & 0.027 & 0.022 & 0.335 \\
\quad TV, radio (X4) & 0.013 & 0.011 to 0.017 & 0.010$^{\circ}$ & 0.012$^{\circ}$ & 0.318 \\
\quad Country spread (X7) & 0.033 & 0.030 to 0.037 & 0.031 & 0.023 & 0.339 \\
\quad Diarist coverage (X13) & 0.157 & 0.148 to 0.168 & 0.051 & 0.030 & 0.358 \\
\quad Survey weight (X15) & 0.049 & 0.045 to 0.055 & 0.044 & 0.024 & 0.352 \\
\quad K, global (X16) & 0.227 & 0.214 to 0.243 & 0.210 & 0.116 & 0.517 \\
\quad Lighting (X19) & 0.046 & 0.040 to 0.053 & 0.016 & 0.014$^{\circ}$ & 0.324 \\
\quad Laundry run-on (X20) & 0.088 & 0.082 to 0.097 & 0.076 & 0.048 & 0.384 \\
\quad K-means seed (X21), reruns & 0.017 & 0.010 to 0.026 & -- & -- & -- \\
\quad Seeds together, reruns & 0.084 & 0.063 to 0.109 & -- & -- & -- \\
\addlinespace
\multicolumn{6}{l}{Y3 Change in coincident peak} \\
\multicolumn{6}{l}{\quad surrogate reproduces 0.89 of the variance; interactions among the factors $I$ = 0.116} \\
\quad Cooking (X1) & 0.122 & 0.117 to 0.128 & 0.105 & 0.069 & 0.221 \\
\quad Cleaning (X3) & 0.057 & 0.053 to 0.061 & 0.047 & 0.032 & 0.163 \\
\quad TV, radio (X4) & 0.114 & 0.108 to 0.120 & 0.094 & 0.057 & 0.210 \\
\quad Shared appliances (X9) & 0.007$^{\circ}$ & 0.006 to 0.008 & 0.004$^{\circ}$ & 0.003 & 0.120 \\
\quad Base load (X12) & 0.017 & 0.015 to 0.020 & 0.010$^{\circ}$ & 0.015 & 0.126 \\
\quad Diarist coverage (X13) & 0.072 & 0.066 to 0.078 & 0.061 & 0.036 & 0.177 \\
\quad Day type (X14) & 0.029 & 0.027 to 0.032 & 0.025 & 0.014 & 0.141 \\
\quad Survey weight (X15) & 0.033 & 0.031 to 0.037 & 0.031 & 0.018 & 0.147 \\
\quad Lighting (X19) & 0.498 & 0.483 to 0.513 & 0.471 & 0.284 & 0.587 \\
\quad K-means seed (X21), reruns & 0.000 & -- & -- & -- & -- \\
\quad Seeds together, reruns & 0.020 & 0.014 to 0.029 & -- & -- & -- \\
\addlinespace
\multicolumn{6}{l}{Y4 Largest change in own peak} \\
\multicolumn{6}{l}{\quad surrogate reproduces 0.92 of the variance; interactions among the factors $I$ = 0.191} \\
\quad Cooking (X1) & 0.104 & 0.100 to 0.109 & 0.071 & 0.051 & 0.262 \\
\quad Laundry, ironing (X2) & 0.356 & 0.342 to 0.374 & 0.276 & 0.191 & 0.467 \\
\quad TV, radio (X4) & 0.010 & 0.009 to 0.011 & 0.008$^{\circ}$ & 0.009$^{\circ}$ & 0.199 \\
\quad Shared appliances (X9) & 0.025 & 0.023 to 0.027 & 0.007 & 0.014 & 0.199 \\
\quad Base load (X12) & 0.014 & 0.013 to 0.015 & 0.013 & 0.013 & 0.204 \\
\quad Diarist coverage (X13) & 0.471 & 0.454 to 0.492 & 0.352 & 0.264 & 0.544 \\
\quad Day type (X14) & 0.014 & 0.012 to 0.016 & 0.003$^{\circ}$ & 0.004$^{\circ}$ & 0.194 \\
\quad Survey weight (X15) & 0.016 & 0.015 to 0.018 & 0.009 & 0.008 & 0.200 \\
\quad Lighting (X19) & 0.057 & 0.054 to 0.061 & 0.047 & 0.031 & 0.238 \\
\quad K-means seed (X21), reruns & 0.000 & -- & -- & -- & -- \\
\quad Seeds together, reruns & 0.015 & 0.010 to 0.022 & -- & -- & -- \\
\addlinespace
\multicolumn{6}{l}{Y5 Strongest association (V)} \\
\multicolumn{6}{l}{\quad surrogate reproduces 0.97 of the variance; interactions among the factors $I$ = 0.041} \\
\quad Cooking (X1) & 0.014 & 0.013 to 0.015 & 0.010 & 0.008$^{\circ}$ & 0.051 \\
\quad Shared appliances (X9) & 0.010 & 0.010 to 0.011 & 0.005$^{\circ}$ & 0.005 & 0.046 \\
\quad Diarist coverage (X13) & 0.936 & 0.924 to 0.947 & 0.919 & 0.743 & 0.961 \\
\quad K-means seed (X21), reruns & 0.001 & 0.001 to 0.002 & -- & -- & -- \\
\quad Seeds together, reruns & 0.017 & 0.011 to 0.023 & -- & -- & -- \\
\addlinespace
\multicolumn{6}{l}{Y6 Solutions led by adults} \\
\multicolumn{6}{l}{\quad surrogate reproduces 1.00 of the variance; interactions among the factors $I$ = 0.014} \\
\quad Diarist coverage (X13) & 0.994 & 0.991 to 0.998 & 0.992 & 0.947 & 1.006 \\
\quad K-means seed (X21), reruns & 0.000 & 0.000 to 0.001 & -- & -- & -- \\
\quad Seeds together, reruns & 0.001 & 0.001 to 0.001 & -- & -- & -- \\
\addlinespace
\multicolumn{6}{l}{Y7 Single- to multi-diarist energy} \\
\multicolumn{6}{l}{\quad surrogate reproduces 0.89 of the variance; interactions among the factors $I$ = 0.052} \\
\quad Cooking (X1) & 0.012 & 0.010 to 0.013 & 0.011 & 0.009$^{\circ}$ & 0.063 \\
\quad Base load (X12) & 0.088 & 0.084 to 0.094 & 0.067 & 0.058 & 0.119 \\
\quad Diarist coverage (X13) & 0.798 & 0.781 to 0.811 & 0.780 & 0.551 & 0.832 \\
\quad K-means seed (X21), reruns & 0.000 & -- & -- & -- & -- \\
\quad Seeds together, reruns & 0.081 & 0.063 to 0.102 & -- & -- & -- \\
\addlinespace
\multicolumn{6}{l}{Y8 Agreement with canonical partition} \\
\multicolumn{6}{l}{\quad surrogate reproduces 0.93 of the variance; interactions among the factors $I$ = 0.073} \\
\quad Cooking (X1) & 0.027 & 0.025 to 0.029 & 0.017 & 0.013 & 0.089 \\
\quad Laundry, ironing (X2) & 0.051 & 0.048 to 0.053 & 0.036 & 0.023 & 0.109 \\
\quad TV, radio (X4) & 0.032 & 0.029 to 0.036 & 0.029 & 0.018 & 0.102 \\
\quad Diarist coverage (X13) & 0.755 & 0.740 to 0.770 & 0.739 & 0.508 & 0.812 \\
\quad K, global (X16) & 0.009$^{\circ}$ & 0.007 to 0.010 & 0.006 & 0.007 & 0.079 \\
\quad Lighting (X19) & 0.071 & 0.067 to 0.076 & 0.061 & 0.035 & 0.134 \\
\quad Laundry run-on (X20) & 0.013 & 0.012 to 0.015 & 0.006$^{\circ}$ & 0.007$^{\circ}$ & 0.079 \\
\quad K-means seed (X21), reruns & 0.007 & 0.004 to 0.010 & -- & -- & -- \\
\quad Seeds together, reruns & 0.034 & 0.023 to 0.046 & -- & -- & -- \\
\addlinespace
\multicolumn{6}{l}{Y9 Shape correlation, Belgium} \\
\multicolumn{6}{l}{\quad surrogate reproduces 0.90 of the variance; interactions among the factors $I$ = 0.181} \\
\quad Cooking (X1) & 0.051 & 0.048 to 0.055 & 0.032 & 0.026 & 0.213 \\
\quad Laundry, ironing (X2) & 0.083 & 0.078 to 0.088 & 0.063 & 0.042 & 0.244 \\
\quad Cleaning (X3) & 0.031 & 0.028 to 0.034 & 0.025 & 0.021 & 0.206 \\
\quad TV, radio (X4) & 0.292 & 0.279 to 0.306 & 0.199 & 0.166 & 0.380 \\
\quad Shared appliances (X9) & 0.020 & 0.018 to 0.022 & 0.010 & 0.008 & 0.191 \\
\quad Diarist coverage (X13) & 0.017 & 0.015 to 0.019 & 0.002$^{\circ}$ & 0.004 & 0.183 \\
\quad Lighting (X19) & 0.555 & 0.530 to 0.578 & 0.451 & 0.334 & 0.632 \\
\quad K-means seed (X21), reruns & 0.000 & -- & -- & -- & -- \\
\quad Seeds together, reruns & 0.030 & 0.021 to 0.040 & -- & -- & -- \\
\addlinespace
\multicolumn{6}{l}{Y10 Shape correlation, France} \\
\multicolumn{6}{l}{\quad surrogate reproduces 0.87 of the variance; interactions among the factors $I$ = 0.263} \\
\quad Cooking (X1) & 0.135 & 0.127 to 0.145 & 0.092 & 0.055 & 0.355 \\
\quad Cleaning (X3) & 0.109 & 0.102 to 0.116 & 0.058 & 0.043 & 0.321 \\
\quad TV, radio (X4) & 0.324 & 0.310 to 0.342 & 0.232 & 0.157 & 0.495 \\
\quad Secondary weight (X11) & 0.033 & 0.030 to 0.036 & 0.032 & 0.021 & 0.295 \\
\quad Diarist coverage (X13) & 0.023 & 0.020 to 0.027 & 0.006 & 0.007 & 0.269 \\
\quad Survey weight (X15) & 0.071 & 0.065 to 0.078 & 0.051 & 0.033 & 0.314 \\
\quad Lighting (X19) & 0.359 & 0.345 to 0.378 & 0.219 & 0.177 & 0.482 \\
\quad K-means seed (X21), reruns & 0.000 & -- & -- & -- & -- \\
\quad Seeds together, reruns & 0.033 & 0.018 to 0.055 & -- & -- & -- \\
\addlinespace
\multicolumn{6}{l}{Y11 Evening to midday, France} \\
\multicolumn{6}{l}{\quad surrogate reproduces 0.88 of the variance; interactions among the factors $I$ = 0.131} \\
\quad Cooking (X1) & 0.143 & 0.134 to 0.156 & 0.074 & 0.094 & 0.205 \\
\quad Laundry, ironing (X2) & 0.011 & 0.009 to 0.013 & 0.009$^{\circ}$ & 0.022$^{\circ}$ & 0.140 \\
\quad Cleaning (X3) & 0.073 & 0.066 to 0.080 & 0.070 & 0.055 & 0.201 \\
\quad TV, radio (X4) & 0.104 & 0.095 to 0.116 & 0.078 & 0.063 & 0.209 \\
\quad Diarist coverage (X13) & 0.065 & 0.058 to 0.074 & 0.039 & 0.036 & 0.170 \\
\quad Survey weight (X15) & 0.154 & 0.144 to 0.165 & 0.152 & 0.085 & 0.282 \\
\quad Lighting (X19) & 0.443 & 0.420 to 0.465 & 0.383 & 0.267 & 0.514 \\
\quad K-means seed (X21), reruns & 0.000 & -- & -- & -- & -- \\
\quad Seeds together, reruns & 0.049 & 0.033 to 0.067 & -- & -- & -- \\
\addlinespace
\end{longtable}}

\subsection{The seeds}\label{SI-sec:seeds}

Section~\ref{SI-sec:estimators} explains why the total index of the two seeds
comes from the reruns rather than from the runs.
Three points run again unchanged gave the same value of every output to the
last digit, so the differences between the pairs of runs come from the seeds
alone.
As they should, the outputs that no clustering enters (Y3, Y4, Y7, Y9, Y10,
Y11) did not move when only the seed of K-means was redrawn.
Table~\ref{SI-tab:seeds} gives the total indices.

The seed of K-means matters little.
Its total index is 0.029 on the predictable-peak share (Y2), 0.018 on the
lowest-energy share (Y1), 0.017 on the dispersion of peak times (Y2b), 0.007 on
the agreement with the canonical partition (Y8) and 0.001 or less on Y5 and Y6,
so twenty restarts of K-means make the partitions all but independent of the
initialisation.
Its effect grows with the number of clusters: on Y1 its total index is 0.008
for K of 6 or 7, 0.017 for 8 or 9 and 0.026 for 10 to 12, and the rank
correlation between the dispersion $(y - y')^2/2$ of a pair and K is 0.19 on
Y1, 0.33 on Y2b and 0.29 on Y8 (permutation $p \le 0.002$).
More clusters leave more local optima among which the restarts choose.

The draw of the country multipliers matters more.
Its total index, that of the two seeds less that of the seed of K-means, is
0.081 on the ratio of single- to multi-diarist energy (Y7), 0.067 on Y2b, 0.049
on Y1 and on the French evening ratio (Y11), 0.027 to 0.033 on Y8, Y9 and Y10,
and 0.020 or less on the others.
It acts through the spread X7, which sets how far the multipliers lie from
one: on Y7 its total index is 0.010 with a spread below 0.1, 0.063 between 0.1
and 0.2 and 0.171 above 0.2, and on the French shape (Y10) 0.002, 0.012 and
0.085.
The rank correlation between the dispersion of a pair and the spread is 0.37
to 0.57 on every output but Y2 and Y6 ($p < 0.001$).
With a spread of the multipliers above zero, which country happens to get the
higher powers moves these outputs, and the effect vanishes as the spread goes
to zero.
Two other factors modulate the seeds.
On Y2 the dispersion follows the power of laundry and ironing (rank
correlation 0.54): a seed can decide whether a group of predictable peaks
forms only where the laundry load is large enough for one to form at all.
On Y6 it follows diarist coverage ($-0.59$), since with the first-listed
diarist alone no solution is led by the number of adults whatever the seeds.

Together the two seeds account for 0.1\% (Y6) to 8.4\% (Y2b) of the variance.
The total index is the right measure for them.
It is what fixing a seed would remove, the question of factor fixing, and it
counts the interaction of the draw with the spread in full, where a Shapley
effect would give half of that interaction to the spread.
The paper reports the spread and the draw of the multipliers as one factor,
the country multipliers of the power values, with the
total index of the spread from the surrogate and that of the draw from the
reruns, and the seed of K-means as a factor of its own.
The two parts do not overlap, since the surrogate counts no term with a seed.
Together they carry 0.100 of the variance of Y2b, 0.085 of Y7, 0.057 of Y1 and
0.050 of Y11, and 0.034 or less of the others, most of it through the draw
(the spread alone 0.033 or less).

\begin{table}[htbp]
\centering
\caption{Total indices of the seeds on the model, from the reruns of the first 256 points with the seeds redrawn (estimator of Jansen 1999, 95\% bootstrap interval over the points). The draw of the country multipliers is the difference between the two seeds together and the seed of K-means. The last columns give the total index of the two seeds within three bands of the spread X7 of the multipliers (85, 85, 86 points). Outputs without clustering do not depend on the seed of K-means.}\label{SI-tab:seeds}
\footnotesize
\resizebox{\textwidth}{!}{%
\begin{tabular}{lrrrrrrrr}
\toprule
 & \multicolumn{2}{c}{Seed of K-means (X21)} & \multicolumn{2}{c}{Both seeds} & Draw of the & \multicolumn{3}{c}{Both seeds, by spread X7} \\
\cmidrule(lr){2-3}\cmidrule(lr){4-5}\cmidrule(lr){7-9}
Output & $T$ & 95\% interval & $T$ & 95\% interval & multipliers (X8) & 0.0 to 0.1 & 0.1 to 0.2 & 0.2 to 0.3 \\
\midrule
Y1 Share in the lowest-energy group & 0.018 & 0.009 to 0.030 & 0.067 & 0.045 to 0.093 & 0.049 & 0.065 & 0.029 & 0.108 \\
Y2 Share in predictable-peak groups & 0.029 & 0.012 to 0.052 & 0.041 & 0.025 to 0.058 & 0.011 & 0.026 & 0.040 & 0.055 \\
Y2b Mean SD of peak time & 0.017 & 0.010 to 0.026 & 0.084 & 0.063 to 0.109 & 0.067 & 0.036 & 0.042 & 0.174 \\
Y3 Change in coincident peak & 0.000 & -- & 0.020 & 0.014 to 0.029 & 0.020 & 0.003 & 0.015 & 0.043 \\
Y4 Largest change in own peak & 0.000 & -- & 0.015 & 0.010 to 0.022 & 0.015 & 0.001 & 0.012 & 0.033 \\
Y5 Strongest association (V) & 0.001 & 0.001 to 0.002 & 0.017 & 0.011 to 0.023 & 0.016 & 0.005 & 0.006 & 0.039 \\
Y6 Solutions led by adults & 0.000 & 0.000 to 0.001 & 0.001 & 0.001 to 0.001 & 0.000 & 0.000 & 0.001 & 0.001 \\
Y7 Single- to multi-diarist energy & 0.000 & -- & 0.081 & 0.063 to 0.102 & 0.081 & 0.010 & 0.063 & 0.171 \\
Y8 Agreement with canonical partition & 0.007 & 0.004 to 0.010 & 0.034 & 0.023 to 0.046 & 0.027 & 0.021 & 0.028 & 0.052 \\
Y9 Shape correlation, Belgium & 0.000 & -- & 0.030 & 0.021 to 0.040 & 0.030 & 0.003 & 0.024 & 0.063 \\
Y10 Shape correlation, France & 0.000 & -- & 0.033 & 0.018 to 0.055 & 0.033 & 0.002 & 0.012 & 0.085 \\
Y11 Evening to midday, France & 0.000 & -- & 0.049 & 0.033 to 0.067 & 0.049 & 0.002 & 0.034 & 0.109 \\
\bottomrule
\end{tabular}}
\end{table}

\section{OT and first-order indices}\label{SI-sec:ot}

The OT index of a factor is the expected squared Wasserstein distance between
the distribution of the output given the factor and its unconditional
distribution, divided by $2\,\mathrm{Var}\,Y$ \citep{borgonovo2025ot}.
In one dimension the squared distance between two distributions splits into
three parts \citep{irpino2015},
\begin{equation*}
W_2^2(P_c, P) = (m_c - m)^2 + (s_c - s)^2 + 2\, s_c\, s\, (1 - r_c),
\end{equation*}
the difference of the means, the difference of the standard deviations, and a
shape term, where $r_c$ is the correlation between the quantile functions of
the two distributions.
Averaged over the classes of a factor and divided by $2\,\mathrm{Var}\,Y$,
the first part is half the first-order index, which is why $\iota \ge S/2$
holds in every sample (the code checks it).
The second part measures the effect of the factor on the spread of the output
and the third its effect on the shape.
A factor that only shifts a Gaussian output leaves the shape unchanged and
narrows the conditional distribution by $\sqrt{1 - S}$, so that its OT index
is $\iota = (S + (1 - \sqrt{1 - S})^2)/2$, an increasing function of $S$.
If every factor acted on the mean alone, the two rankings would therefore
coincide, and they can differ only through effects on the spread and the
shape.

Table~\ref{SI-tab:ot_agreement} compares the two rankings of the 21 factors.
The leading factor is the same for 11 of the 12 outputs, the top four are the
same and in the same order for seven, and the top-down correlation
\citep{iman1987}, which weighs agreement on the leading factors most, is 0.91
to 0.99 for eleven outputs.
The exception is the number of solutions led by the number of adults (Y6),
where diarist coverage takes 0.99 of the variance and the other twenty factors
sit at the noise floor, so that their order is noise (top-down correlation
0.68).
Where the top four differ otherwise, the change is small or explained below.
On Y5 and Y7 the third and fourth places change among indices of 0.011 or
less.
On Y11 cooking moves from fourth to second place (OT index 0.094 against
0.085 for survey weight, first-order index 0.074 against 0.152).
On Y10 the two leading factors swap, lighting and television (OT indices 0.18
and 0.16, first-order indices 0.22 and 0.23).

\begin{figure}[htbp]
\centering
\caption{OT index against first-order index of every factor (dots)
for every output at 4{,}096 runs, with the lower bound $S/2$ (solid) and the
OT index of a factor that only shifts a Gaussian output (dashed). Right: the
detail, with the factors more than 0.04 above the dashed curve named, which
change the spread or the shape of the output.}\label{SI-fig:ot_s}
\includegraphics[width=\textwidth]{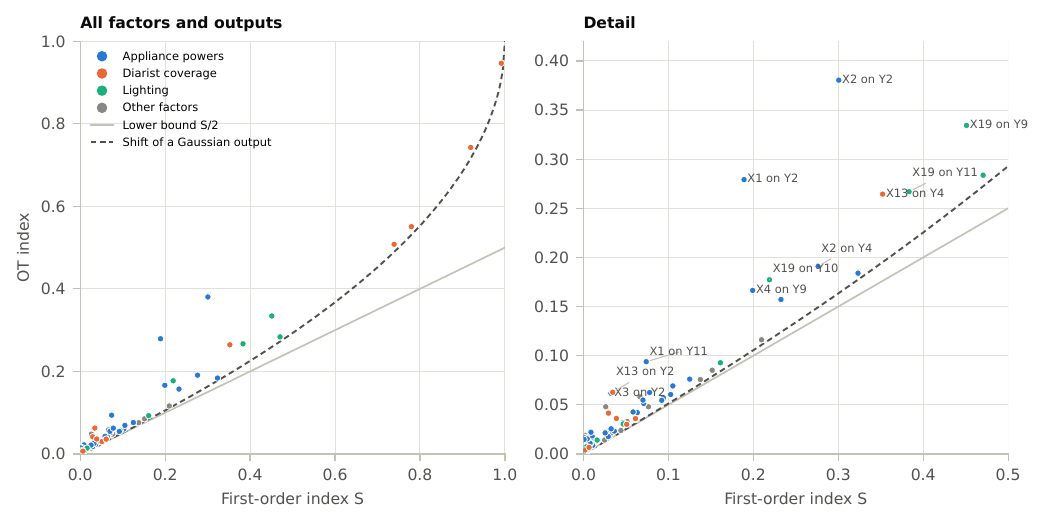}
\end{figure}

Figure~\ref{SI-fig:ot_s} sets the OT index of every factor and output against its
first-order index, and Table~\ref{SI-tab:ot_excess} lists the eleven cases in
which the OT index exceeds its value for a pure shift by more than 0.04, with
the three parts.
Three mechanisms lie behind them.
On the predictable-peak share (Y2), the powers of cooking and of laundry and
ironing decide whether any group qualifies at all: the share of runs with
Y2~=~0 rises from 43 to 96\% across the quintiles of the cooking power and
falls from 99 to 31\% across those of laundry and ironing.
Their OT indices (0.28 and 0.38) are close to three times their values for a
shift (0.10 and 0.16), and the spread and shape parts exceed the mean part.
A variance-based index sees only the shift of the mean of this zero-inflated
output and so understates both factors, although it ranks them the same.
On the agreement with the measured shapes (Y9, Y10) and on the French ratio
(Y11), lighting changes the spread as well as the level: from the lowest to
the highest quintile of lighting, the standard deviation of Y9 falls from 0.052
to 0.016 and that of Y11 rises from 0.08 to 0.19.
Television does the same for Y9.
Cooking narrows the French ratio (standard deviation from 0.23 to 0.10 across
its quintiles) while hardly moving its median (1.06 to 0.97), which is why it
ranks second on Y11 by the OT index and fourth by the first-order index.
On the own-peak change (Y4), first-listed coverage doubles the spread, as
Section~\ref{SI-sec:ua} shows.

The take-home message is that the OT and first-order rankings are compatible.
Where they differ, the OT index registers effects on the spread or the shape
of the output that the first-order index cannot see, and these occur where
the uncertainty analysis shows outputs far from Gaussian.
For the paper, the two families confirm each other's ranking, and the OT
index adds two findings: the appliance powers act on the zero spike of the
predictable-peak share, and lighting on the dispersion of the comparisons with
measured profiles.

\begin{table}[htbp]
\centering
\caption{Rankings of the 21 factors by the first-order and OT indices at the largest size. The top-down correlation (Iman and Conover 1987) weighs the leading factors most.}\label{SI-tab:ot_agreement}
\footnotesize
\resizebox{\textwidth}{!}{%
\begin{tabular}{lrrllc}
\toprule
Output & Spearman & Top-down & Leading by S & Leading by OT & Top four \\
 & correlation & correlation & & & in the same order \\
\midrule
Y1 Lowest-energy share & 0.95 & 0.98 & Laundry, ironing (X2) & Laundry, ironing (X2) & yes \\
Y2 Predictable-peak share & 0.92 & 0.97 & Laundry, ironing (X2) & Laundry, ironing (X2) & yes \\
Y2b Peak-time SD (h) & 0.96 & 0.99 & K, global (X16) & K, global (X16) & yes \\
Y3 Coincident peak (\%) & 0.95 & 0.99 & Lighting (X19) & Lighting (X19) & yes \\
Y4 Own peak (\%) & 0.94 & 0.97 & Diarist coverage (X13) & Diarist coverage (X13) & yes \\
Y5 Strongest $V$ & 0.88 & 0.91 & Diarist coverage (X13) & Diarist coverage (X13) & no \\
Y6 Solutions led by adults & 0.50 & 0.68 & Diarist coverage (X13) & Diarist coverage (X13) & no \\
Y7 Single/multi energy & 0.90 & 0.94 & Diarist coverage (X13) & Diarist coverage (X13) & no \\
Y8 Agreement (ARI) & 0.93 & 0.98 & Diarist coverage (X13) & Diarist coverage (X13) & yes \\
Y9 Shape, Belgium & 0.93 & 0.98 & Lighting (X19) & Lighting (X19) & yes \\
Y10 Shape, France & 0.91 & 0.91 & TV, radio (X4) & Lighting (X19) & no \\
Y11 Evening/midday, France & 0.92 & 0.95 & Lighting (X19) & Lighting (X19) & no \\
\bottomrule
\end{tabular}}
\end{table}

\begin{table}[htbp]
\centering
\caption{Factors whose OT index exceeds by more than 0.04 the OT index of a factor that only shifts a Gaussian output with the same first-order index, $(S + (1 - \sqrt{1 - S})^2)/2$. The parts follow from $W_2^2 = (m_c - m)^2 + (s_c - s)^2 + 2 s_c s (1 - r_c)$ for the mean $m$, standard deviation $s$ and correlation $r_c$ of the quantile functions of a class and of the whole sample, each averaged over the classes and divided by $2\,\mathrm{Var}\,Y$. The mean part is $S/2$.}\label{SI-tab:ot_excess}
\footnotesize
\begin{tabular}{llrrrrrr}
\toprule
Output & Factor & S & OT & OT of & \multicolumn{3}{c}{Parts of the OT index} \\
\cmidrule(lr){6-8}
 & & & & a shift & Mean & Spread & Shape \\
\midrule
Y2 & Laundry, ironing (X2) & 0.301 & 0.380 & 0.164 & 0.150 & 0.139 & 0.091 \\
Y2 & Cooking (X1) & 0.189 & 0.279 & 0.099 & 0.095 & 0.108 & 0.077 \\
Y2 & Diarist coverage (X13) & 0.034 & 0.063 & 0.017 & 0.017 & 0.029 & 0.016 \\
Y2 & Cleaning (X3) & 0.032 & 0.062 & 0.016 & 0.016 & 0.013 & 0.033 \\
Y4 & Diarist coverage (X13) & 0.352 & 0.264 & 0.195 & 0.176 & 0.064 & 0.024 \\
Y4 & Laundry, ironing (X2) & 0.276 & 0.191 & 0.149 & 0.138 & 0.037 & 0.015 \\
Y9 & Lighting (X19) & 0.451 & 0.334 & 0.259 & 0.225 & 0.088 & 0.021 \\
Y9 & TV, radio (X4) & 0.199 & 0.166 & 0.105 & 0.100 & 0.055 & 0.012 \\
Y10 & Lighting (X19) & 0.219 & 0.177 & 0.116 & 0.109 & 0.051 & 0.016 \\
Y11 & Lighting (X19) & 0.383 & 0.267 & 0.215 & 0.192 & 0.061 & 0.014 \\
Y11 & Cooking (X1) & 0.074 & 0.094 & 0.038 & 0.037 & 0.038 & 0.019 \\
\bottomrule
\end{tabular}
\end{table}

\section{Convergence and stability}\label{SI-sec:convergence}

\subsection{Convergence}

\begin{figure}[htbp]
\centering
\caption{Total indices of the surrogate of all 19 factors of each output
against the number of runs, on a square-root scale so that the indices near
zero stay apart, with the 95\% bootstrap interval at 4{,}096 runs. The
factors whose index reaches 0.05 at 4{,}096 runs are labelled and coloured
(appliance powers in blue, diarist coverage in orange, lighting in aqua,
other factors in dark grey), the others are in light grey.}\label{SI-fig:convergence}
\includegraphics[width=\textwidth]{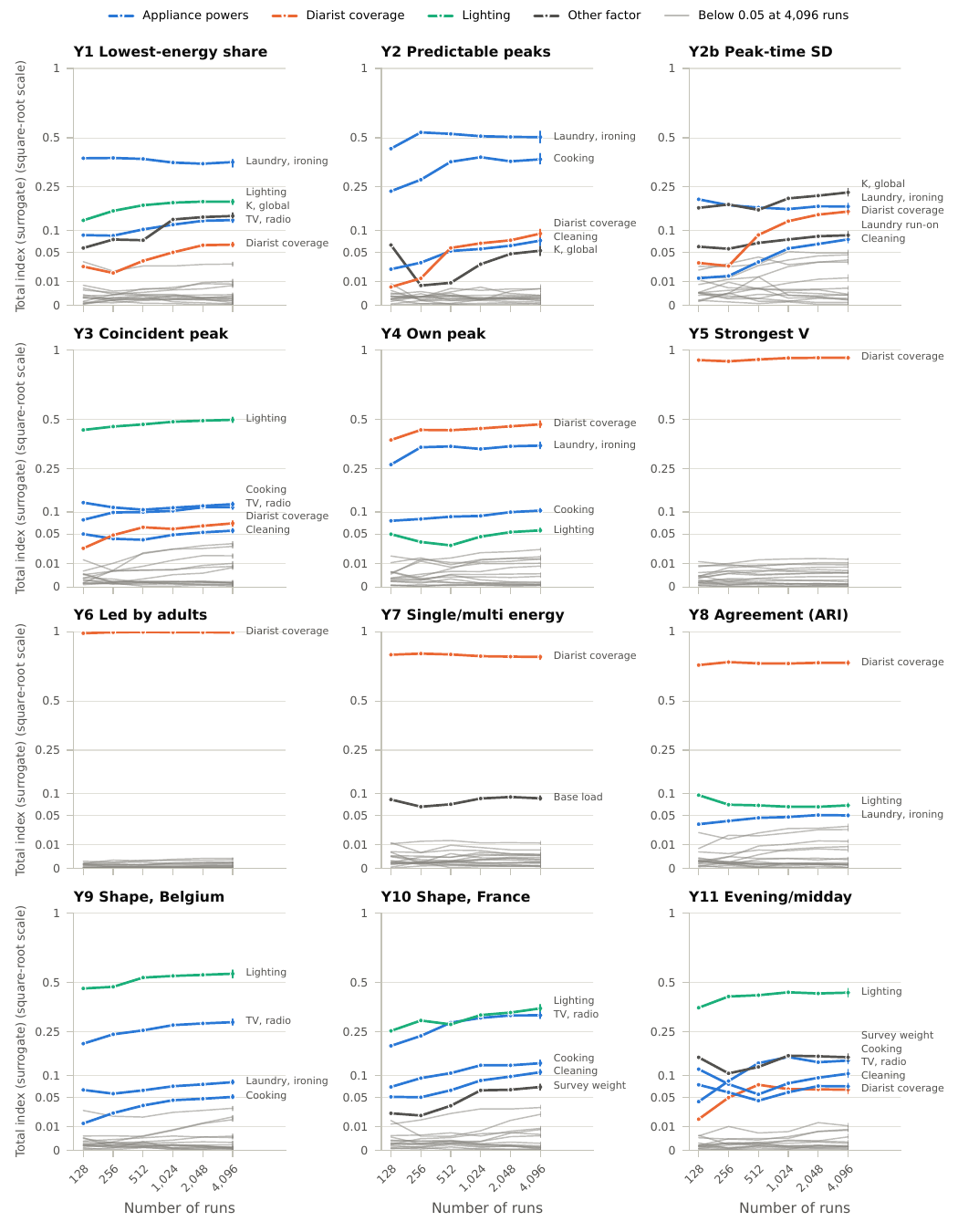}
\end{figure}

\begin{figure}[htbp]
\centering
\caption{First-order indices of all 21 factors of each output against the
number of runs, on a square-root scale, with the 95\% bootstrap interval at
4{,}096 runs, as in Figure~\ref{SI-fig:convergence}. The two seeds are among the
factors in light grey.}\label{SI-fig:convergence_s}
\includegraphics[width=\textwidth]{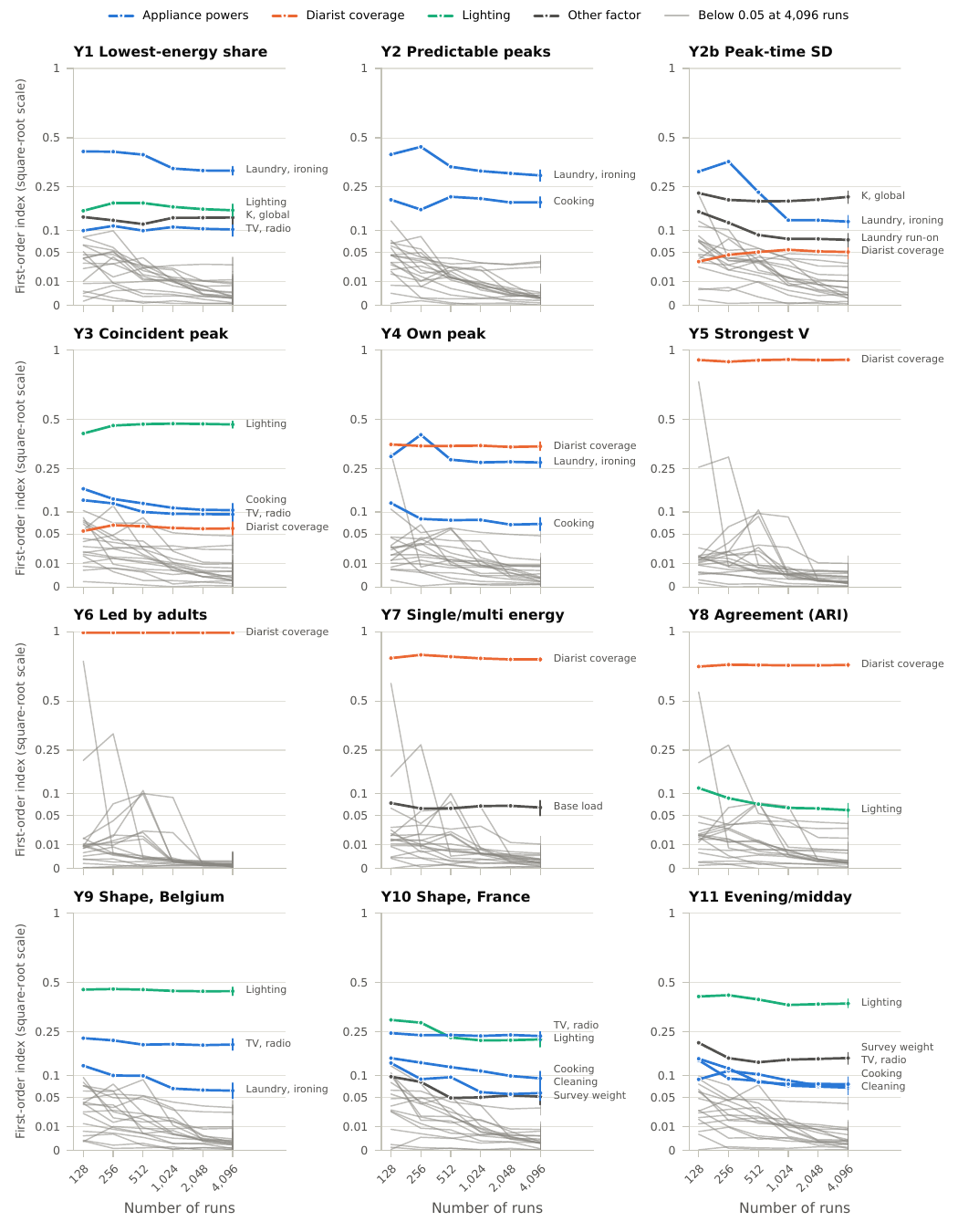}
\end{figure}

\begin{figure}[htbp]
\centering
\caption{OT indices of all 21 factors of each output against the number of
runs, as in Figure~\ref{SI-fig:convergence_s}. The indices of the factors
without effect fall with the upward bias of the estimator, and at 128 and 256
runs some take on the effect of diarist coverage through the dependence
between the columns of the sample.}\label{SI-fig:convergence_ot}
\includegraphics[width=\textwidth]{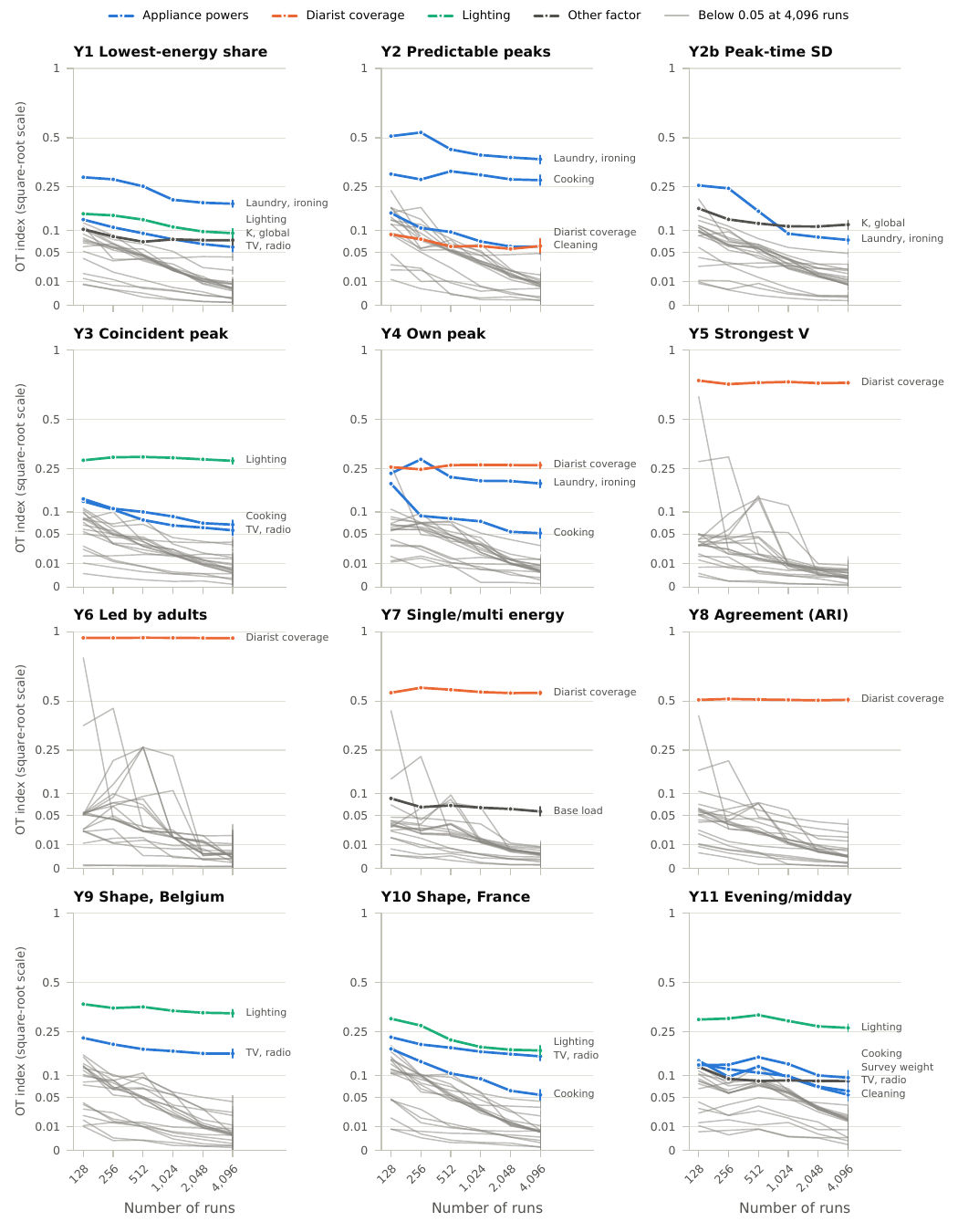}
\end{figure}

Table~\ref{SI-tab:convergence} gives the statistics of
Section~\ref{SI-sec:estimators} for the three families at 4{,}096 runs, with the
change of the indices measured over the last doubling, from 2{,}048 to
4{,}096 runs.
The figures follow the indices over every nested size from 128 runs, and
Table~\ref{SI-tab:stability} adds the doubling before, from 1{,}024 to 2{,}048
runs, to show how much more the indices moved then.
The first-order indices meet the ranking, screening and change criteria for
all twelve outputs: the ranking statistic is 0.88 for the French shape (Y10)
and 0.21 or less elsewhere, the widest interval of a factor read as zero is
0.015, and no index changes by more than 0.010.
They meet the interval criterion for ten outputs, and for Y2 and Y10 the
widest intervals, of laundry and ironing and of lighting, are 0.050 and 0.053
wide, against 0.05.
The OT indices meet the ranking, screening and interval criteria for every
output (ranking statistic 0.54 or less, widest intervals 0.032 and 0.036) and
miss only the change criterion, for Y9 (0.026) and Y10 (0.022).
Both misses are the index of the seed of the country multipliers (X8), which
falls from 0.031 and 0.029 at 2{,}048 runs to 0.005 and 0.007 at 4{,}096.
A seed has no order for the classes to follow, so its index is the upward bias
of the estimator, which shrinks as the classes fill, and Section~\ref{SI-sec:seeds}
measures the seeds by reruns instead.
Apart from the two seeds, no OT index changes by more than 0.018.
The total indices of the surrogate meet the ranking and screening criteria for
every output (ranking statistic 0.05 or less), and the interval criterion for
all but Y2, where the intervals of laundry and ironing and of cooking are 0.069
and 0.054 wide: these are the two largest total indices of the analysis (0.50
and 0.38), on the output whose response to them has a threshold.
No total index changes by more than 0.016 from 2{,}048 to 4{,}096 runs, but for
lighting on the French shape (Y10), from 0.338 to 0.359.
Figure~\ref{SI-fig:convergence} shows the total indices of all 19 factors
settling, the influential ones on their values and the others towards zero,
and Figures~\ref{SI-fig:convergence_s} and~\ref{SI-fig:convergence_ot} do the same
for the first-order and OT indices of all 21 factors.
The latter show the upward bias of the class-based estimators shrinking as
the classes fill: for the factors without effect (the powers of computing and
household management, ownership, the K of the stratified solutions and the
share kept by PCA) the median OT index falls from 0.057 at 128 runs to 0.003
at 4{,}096, and the median first-order index from 0.021 to 0.001.

The smaller designs show why the sample had to grow.
At 1{,}024 runs some pairs of columns of the Sobol' sample were far from
balanced at the scale of the classes, a property of the generator matrices of
the sequence \citep{joe2008sobol} that scrambling keeps \citep{owen1995}: each
class of the cleaning power held 22 to 78\% of runs with the first-listed
diarist, so that its indices took on part of the effect of diarist coverage
on Y5 to Y8 (first-order indices 0.07 to 0.09, OT indices up to 0.23, for an
effect that is nil, 0.006 or less from 2{,}048 runs on).
The dependence fades as the sample grows.
At 4{,}096 runs the largest first-order index of one column of the sample on
another is 0.024, against 0.006 for independent columns, the first-order
indices of the runs agree with those of the surrogate on independent points
within 0.015 for every factor and output, and the last doubling moved no
first-order index by more than 0.010.
The classes never number a power of two, since classes of $2^m$ points would
coincide with the dyadic intervals at which the columns are least balanced.

\begin{table}[htbp]
\centering
\caption{Convergence at 4,096 runs. Ranking is the 95th percentile of the adjusted rank difference over the bootstrap resamples (criterion below 1). Screening and indices are the widest 95\% intervals among the factors read as zero and as non-zero (below 0.05). Change is the largest change of an index from 2,048 to 4,096 runs (below 0.02). First-order and OT indices from 500 resamples of the runs, total indices from 50 refits of the surrogate. $^{*}$: criterion not met.}\label{SI-tab:convergence}
\footnotesize
\resizebox{\textwidth}{!}{%
\begin{tabular}{lrrrrrrrrrrrr}
\toprule
 & \multicolumn{4}{c}{First-order index $S_i$} & \multicolumn{4}{c}{OT index $\iota_i$} & \multicolumn{4}{c}{Total index $T_i$ (surrogate)} \\
\cmidrule(lr){2-5}\cmidrule(lr){6-9}\cmidrule(lr){10-13}
Output & Rank. & Screen. & Indices & Change & Rank. & Screen. & Indices & Change & Rank. & Screen. & Indices & Change \\
\midrule
Y1 & 0.211 & 0.015 & 0.040 & 0.006 & 0.229 & 0.008 & 0.024 & 0.011 & 0.001 & 0.001 & 0.037 & 0.008 \\
Y2 & 0.057 & 0.009 & 0.050$^{*}$ & 0.010 & 0.147 & 0.016 & 0.046 & 0.016 & 0.000 & 0.002 & 0.069$^{*}$ & 0.016 \\
Y2b & 0.134 & 0.014 & 0.046 & 0.010 & 0.535 & 0.011 & 0.026 & 0.008 & 0.051 & 0.002 & 0.029 & 0.013 \\
Y3 & 0.114 & 0.013 & 0.039 & 0.003 & 0.106 & 0.008 & 0.028 & 0.008 & 0.004 & 0.000 & 0.030 & 0.006 \\
Y4 & 0.022 & 0.013 & 0.043 & 0.005 & 0.087 & 0.009 & 0.029 & 0.010 & 0.002 & 0.000 & 0.038 & 0.011 \\
Y5 & 0.006 & 0.010 & 0.013 & 0.002 & 0.044 & 0.014 & 0.015 & 0.004 & 0.000 & 0.000 & 0.023 & 0.001 \\
Y6 & 0.005 & 0.007 & 0.001 & 0.001 & 0.243 & 0.032 & 0.006 & 0.018 & 0.000 & 0.000 & 0.007 & 0.001 \\
Y7 & 0.006 & 0.010 & 0.032 & 0.004 & 0.025 & 0.009 & 0.023 & 0.005 & 0.000 & 0.001 & 0.031 & 0.004 \\
Y8 & 0.009 & 0.012 & 0.028 & 0.003 & 0.018 & 0.007 & 0.022 & 0.007 & 0.000 & 0.001 & 0.030 & 0.003 \\
Y9 & 0.018 & 0.013 & 0.045 & 0.003 & 0.057 & 0.011 & 0.036 & 0.026$^{*}$ & 0.000 & 0.000 & 0.047 & 0.007 \\
Y10 & 0.884 & 0.012 & 0.053$^{*}$ & 0.006 & 0.182 & 0.010 & 0.036 & 0.022$^{*}$ & 0.001 & 0.001 & 0.033 & 0.021$^{*}$ \\
Y11 & 0.147 & 0.013 & 0.043 & 0.007 & 0.432 & 0.022 & 0.036 & 0.018 & 0.036 & 0.001 & 0.045 & 0.011 \\
\bottomrule
\end{tabular}}
\end{table}

\subsection{Screening and ranking from one size to the next}

Table~\ref{SI-tab:stability} follows the screening at 0.05 and the ranking
through the last two doublings of the sample, from 1{,}024 to 2{,}048 and from
2{,}048 to 4{,}096 runs, of which only the second enters the convergence
criteria.
From 2{,}048 to 4{,}096 runs no first-order index crosses 0.05 in either
direction, and one OT index falls below it (laundry run-on on Y2b, from 0.053
to 0.048).
Two total indices rise to it, the K of the global solution on Y2 (0.047 to
0.053) and cooking on Y9 (0.047 to 0.051), and none falls below it.
The total indices keep the order of the factors above 0.05 and the two leading
factors for every output, and the top five for eleven (on Y7 the fifth place
changes among indices of 0.004).
The first-order indices keep the order of the factors above 0.05 and the two
leading factors for every output, and the top five for ten, the other two
(Y5 and Y6) swapping indices of 0.005 or less.
The OT indices keep the order above 0.05 for eleven outputs and the top five
for five: every change of order is a swap between indices of 0.063 or less
that differ by 0.006 or less, besides the fall of the seed X8 on Y9 and the
second place on Y6, where diarist coverage takes 0.95 and no other factor
reaches 0.02.
The previous doubling had moved far more: seven first-order indices crossed
0.05 (six of them downwards) and 26 OT indices fell below it, and the top five
were kept for four and one outputs.

\begin{table}[htbp]
\centering
\caption{Screening at 0.05 and ranking from one nested size to the next. First-order and OT indices on the 21 factors one by one, total indices of the surrogate on its 19 factors (the seeds apart). Counts of indices over the twelve outputs, then the number of outputs whose order is kept.}\label{SI-tab:stability}
\footnotesize
\begin{tabular}{lrrrrrr}
\toprule
 & \multicolumn{3}{c}{1,024 to 2,048 runs} & \multicolumn{3}{c}{2,048 to 4,096 runs} \\
\cmidrule(lr){2-4}\cmidrule(lr){5-7}
 & First-order & OT & Total & First-order & OT & Total \\
\midrule
Below 0.05, then at or above it & 1 & 0 & 3 & 0 & 0 & 2 \\
At or above 0.05, then below it & 6 & 26 & 1 & 0 & 1 & 0 \\
Order above 0.05 kept (outputs) & 11 & 10 & 11 & 12 & 11 & 12 \\
Top two kept (outputs) & 9 & 8 & 12 & 12 & 11 & 12 \\
Top five kept (outputs) & 4 & 1 & 10 & 10 & 5 & 11 \\
\bottomrule
\end{tabular}
\end{table}

\section{Relations between the indices and the variance budget}\label{SI-sec:relations}

\subsection{First-order index, Shapley effect and total index}\label{SI-sec:brackets}

For independent inputs the variance of the output splits into the terms $V_u$
of its ANOVA decomposition, one for every set $u$ of factors, and
\begin{equation*}
S_i = \frac{V_{\{i\}}}{\mathrm{Var}\,Y}, \qquad
\mathrm{Sh}_i = \sum_{u \ni i} \frac{V_u}{|u|\,\mathrm{Var}\,Y}, \qquad
T_i = \sum_{u \ni i} \frac{V_u}{\mathrm{Var}\,Y}.
\end{equation*}
The Shapley effect gives each factor its own term and an equal share of every
interaction it takes part in \citep{owen2014}, the total index every
interaction in full.
Hence $S_i \le \mathrm{Sh}_i \le T_i$ for every factor, with equality where
the factor takes part in no interaction, and $T_i - S_i$ measures all the
interactions of the factor.
The Shapley effects add up to one, the first-order indices to at most one and
the total indices to at least one.
The bounds can fail when the inputs are dependent \citep{iooss2019}, which is
not the case here: the factors are independent by design, and the indices of
the surrogate are computed on independent points.

\begin{figure}[htbp]
\centering
\caption{First-order index to total index (line) and Shapley effect (dot) of
the surrogate for the factors whose total index reaches 0.02, at most seven
per output, the appliance powers one by one, as shares of Var Y. The share of
Var Y that the surrogate reproduces is in brackets. The rest belongs to the
seeds and to first-order effects and interactions of the factors that the
surrogate compresses or does not fit (Section~\ref{SI-sec:budget}).}\label{SI-fig:brackets}
\includegraphics[width=\textwidth]{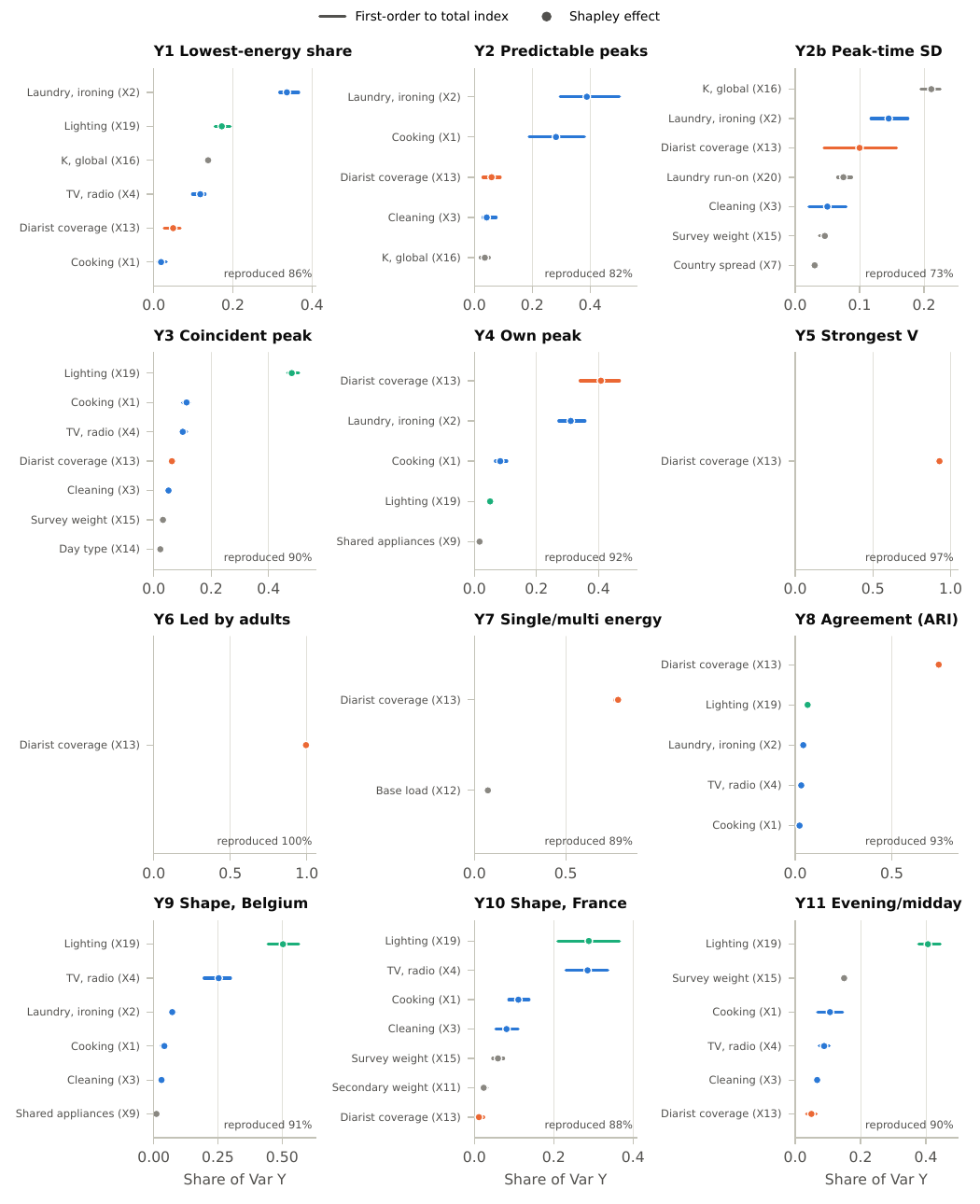}
\end{figure}

Table~\ref{SI-tab:brackets} gives the three indices of the surrogate, the
first-order and total indices on $2^{16}$ pairs of independent points and the
Shapley effects from ten independent runs of the permutation estimator of
\citet{song2016} with 10{,}000 permutations each, 100{,}000 in all.
The spread of the ten runs puts the Monte Carlo error of a Shapley effect at
0.002 in the median and at most 0.005, and that of the first-order and total
indices at 0.004 or less.
The bounds hold (Figure~\ref{SI-fig:brackets}).
For the 46 pairs of factor and output in which the Shapley effect or the total
index reaches 0.05, the first-order index never exceeds the Shapley effect,
and the Shapley effect exceeds the total index once, for diarist coverage on
Y6 (0.994 against 0.990), where the three indices agree within 0.01 and the
difference lies within the Monte Carlo error.
Below 0.02 the estimates scatter around zero by their Monte Carlo error, so
the order of the three indices of a factor without effect cannot be read.
The first-order indices of the runs lie within 0.015 of those of the
surrogate for every factor and output, but above them for almost every factor
that matters (Section~\ref{SI-sec:budget}), and the Shapley effects fall below
them in 4 of the 46 pairs, by at most 0.003, for the same reason: the
surrogate compresses the effects it fits.

The gap between the total and the first-order index locates the interactions.
Summed over the factors as the share that the surrogate reproduces less the
sum of its first-order indices, they make up 0.26 of the variance of the
predictable-peak share (Y2), 0.21 of the French shape (Y10), 0.19 of the
dispersion of peak times (Y2b), 0.15 of the Belgian shape (Y9), 0.14 of the
own-peak change (Y4), 0.10 and 0.11 of Y1 and Y11, 0.06 of Y3, and 0.035 or
less of Y5 to Y8.
Section 4.5 of the paper names the factors most involved.

The appliance powers also form a group, the closed indices of which say how
the powers act together.
On Y2 the closed first-order index of the six powers, 0.68, exceeds the sum of
their first-order indices, 0.52: cooking and laundry decide jointly whether a
group of predictable peaks forms.
The Shapley effect of the group agrees with the sum of the six individual
Shapley effects within the Monte Carlo error on every output (largest
difference 0.014, on Y9), so the powers interact little with the other
factors as a group.
The total indices of the powers one by one, in the next section, give the finer
picture.

The take-home message is that the three indices of the surrogate are ordered
as the theory requires, that the first-order indices of the runs agree with
those of the surrogate factor by factor, the surrogate's being slightly lower,
and that interactions take up to a quarter of the variance that the surrogate
reproduces for the outputs with thresholds (Y2, Y2b) and for the French shape,
and more on the model itself (Section~\ref{SI-sec:budget}).

{\footnotesize
\begin{longtable}{llrrrr}
\caption{First-order index S, Shapley effect and total index T of the surrogate on independent points, as shares of Var Y, for the players with an effect or total index of at least 0.05, the appliance powers one by one, with the first-order index of the given-data estimator beside them. For the six powers together: the sums of their indices, and the closed indices and Shapley effect of the group as one player. For independent inputs $S \le \mathrm{Sh} \le T$.}\label{SI-tab:brackets}\\
\toprule
Output & Player & S, given & S & Shapley & T \\
 & & data & & effect & \\
\midrule
\endfirsthead
\toprule
Output & Player & S, given & S & Shapley & T \\
 & & data & & effect & \\
\midrule
\endhead
Y1 & Laundry, ironing (X2) & 0.323 & 0.319 & 0.336 & 0.366 \\
 & Lighting (X19) & 0.161 & 0.155 & 0.172 & 0.193 \\
 & K, global (X16) & 0.138 & 0.130 & 0.137 & 0.142 \\
 & TV, radio (X4) & 0.103 & 0.098 & 0.117 & 0.129 \\
 & Diarist coverage (X13) & 0.029 & 0.026 & 0.049 & 0.067 \\
 & Powers, sum of the six & 0.448 & 0.430 & 0.482 & 0.537 \\
 & Powers as one player & -- & 0.453 & 0.481 & 0.507 \\
 & Reproduced by the surrogate & & & 0.856 & \\
\midrule
Y2 & Laundry, ironing (X2) & 0.301 & 0.297 & 0.389 & 0.501 \\
 & Cooking (X1) & 0.189 & 0.189 & 0.282 & 0.380 \\
 & Diarist coverage (X13) & 0.034 & 0.029 & 0.059 & 0.089 \\
 & Cleaning (X3) & 0.032 & 0.030 & 0.042 & 0.075 \\
 & K, global (X16) & 0.026 & 0.020 & 0.036 & 0.051 \\
 & Powers, sum of the six & 0.525 & 0.515 & 0.715 & 0.960 \\
 & Powers as one player & -- & 0.681 & 0.723 & 0.762 \\
 & Reproduced by the surrogate & & & 0.824 & \\
\midrule
Y2b & K, global (X16) & 0.210 & 0.195 & 0.211 & 0.225 \\
 & Laundry, ironing (X2) & 0.125 & 0.118 & 0.145 & 0.175 \\
 & Diarist coverage (X13) & 0.051 & 0.045 & 0.100 & 0.157 \\
 & Laundry run-on (X20) & 0.076 & 0.066 & 0.075 & 0.087 \\
 & Cleaning (X3) & 0.027 & 0.021 & 0.050 & 0.079 \\
 & Powers, sum of the six & 0.180 & 0.155 & 0.233 & 0.309 \\
 & Powers as one player & -- & 0.176 & 0.229 & 0.280 \\
 & Reproduced by the surrogate & & & 0.732 & \\
\midrule
Y3 & Lighting (X19) & 0.471 & 0.467 & 0.481 & 0.505 \\
 & Cooking (X1) & 0.105 & 0.100 & 0.114 & 0.124 \\
 & TV, radio (X4) & 0.094 & 0.092 & 0.101 & 0.115 \\
 & Diarist coverage (X13) & 0.061 & 0.058 & 0.063 & 0.072 \\
 & Cleaning (X3) & 0.047 & 0.044 & 0.051 & 0.056 \\
 & Powers, sum of the six & 0.257 & 0.242 & 0.268 & 0.303 \\
 & Powers as one player & -- & 0.251 & 0.267 & 0.288 \\
 & Reproduced by the surrogate & & & 0.898 & \\
\midrule
Y4 & Diarist coverage (X13) & 0.352 & 0.341 & 0.408 & 0.467 \\
 & Laundry, ironing (X2) & 0.276 & 0.272 & 0.310 & 0.356 \\
 & Cooking (X1) & 0.071 & 0.067 & 0.083 & 0.104 \\
 & Lighting (X19) & 0.047 & 0.046 & 0.050 & 0.058 \\
 & Powers, sum of the six & 0.358 & 0.348 & 0.398 & 0.473 \\
 & Powers as one player & -- & 0.354 & 0.409 & 0.464 \\
 & Reproduced by the surrogate & & & 0.917 & \\
\midrule
Y5 & Diarist coverage (X13) & 0.919 & 0.912 & 0.928 & 0.933 \\
 & Powers, sum of the six & 0.016 & 0.013 & 0.022 & 0.031 \\
 & Powers as one player & -- & 0.014 & 0.023 & 0.030 \\
 & Reproduced by the surrogate & & & 0.969 & \\
\midrule
Y6 & Diarist coverage (X13) & 0.992 & 0.987 & 0.994 & 0.990 \\
 & Powers, sum of the six & 0.002 & 0.001 & 0.001 & 0.003 \\
 & Powers as one player & -- & 0.001 & 0.003 & 0.003 \\
 & Reproduced by the surrogate & & & 0.996 & \\
\midrule
Y7 & Diarist coverage (X13) & 0.780 & 0.769 & 0.787 & 0.794 \\
 & Base load (X12) & 0.067 & 0.066 & 0.073 & 0.087 \\
 & Powers, sum of the six & 0.018 & 0.013 & 0.015 & 0.020 \\
 & Powers as one player & -- & 0.014 & 0.017 & 0.019 \\
 & Reproduced by the surrogate & & & 0.890 & \\
\midrule
Y8 & Diarist coverage (X13) & 0.739 & 0.736 & 0.743 & 0.750 \\
 & Lighting (X19) & 0.061 & 0.059 & 0.064 & 0.072 \\
 & Laundry, ironing (X2) & 0.036 & 0.036 & 0.042 & 0.051 \\
 & Powers, sum of the six & 0.085 & 0.081 & 0.099 & 0.113 \\
 & Powers as one player & -- & 0.085 & 0.095 & 0.107 \\
 & Reproduced by the surrogate & & & 0.926 & \\
\midrule
Y9 & Lighting (X19) & 0.451 & 0.445 & 0.503 & 0.564 \\
 & TV, radio (X4) & 0.199 & 0.196 & 0.253 & 0.299 \\
 & Laundry, ironing (X2) & 0.063 & 0.064 & 0.072 & 0.083 \\
 & Cooking (X1) & 0.032 & 0.028 & 0.041 & 0.052 \\
 & Powers, sum of the six & 0.330 & 0.314 & 0.402 & 0.469 \\
 & Powers as one player & -- & 0.332 & 0.388 & 0.444 \\
 & Reproduced by the surrogate & & & 0.913 & \\
\midrule
Y10 & Lighting (X19) & 0.219 & 0.210 & 0.288 & 0.365 \\
 & TV, radio (X4) & 0.232 & 0.231 & 0.285 & 0.336 \\
 & Cooking (X1) & 0.092 & 0.087 & 0.111 & 0.137 \\
 & Cleaning (X3) & 0.058 & 0.054 & 0.081 & 0.110 \\
 & Survey weight (X15) & 0.051 & 0.046 & 0.059 & 0.073 \\
 & Powers, sum of the six & 0.394 & 0.375 & 0.486 & 0.596 \\
 & Powers as one player & -- & 0.404 & 0.483 & 0.559 \\
 & Reproduced by the surrogate & & & 0.877 & \\
\midrule
Y11 & Lighting (X19) & 0.383 & 0.378 & 0.406 & 0.444 \\
 & Survey weight (X15) & 0.152 & 0.143 & 0.150 & 0.156 \\
 & Cooking (X1) & 0.074 & 0.069 & 0.106 & 0.145 \\
 & TV, radio (X4) & 0.078 & 0.074 & 0.088 & 0.104 \\
 & Cleaning (X3) & 0.070 & 0.063 & 0.067 & 0.072 \\
 & Diarist coverage (X13) & 0.039 & 0.035 & 0.049 & 0.064 \\
 & Powers, sum of the six & 0.235 & 0.214 & 0.274 & 0.333 \\
 & Powers as one player & -- & 0.239 & 0.264 & 0.301 \\
 & Reproduced by the surrogate & & & 0.897 & \\
\bottomrule
\end{longtable}}

\subsection{The variance budget}\label{SI-sec:budget}

\begin{figure}[htbp]
\centering
\caption{Variance budget of every output from the model alone: the
first-order effects of the factors (from the runs), their interactions (by
difference), split into the part that the surrogate apportions among the
factors and the rest, and the seed of K-means and the draw of the country
multipliers (reruns of the model). The parts add up to
one.}\label{SI-fig:budget}
\includegraphics[width=\textwidth]{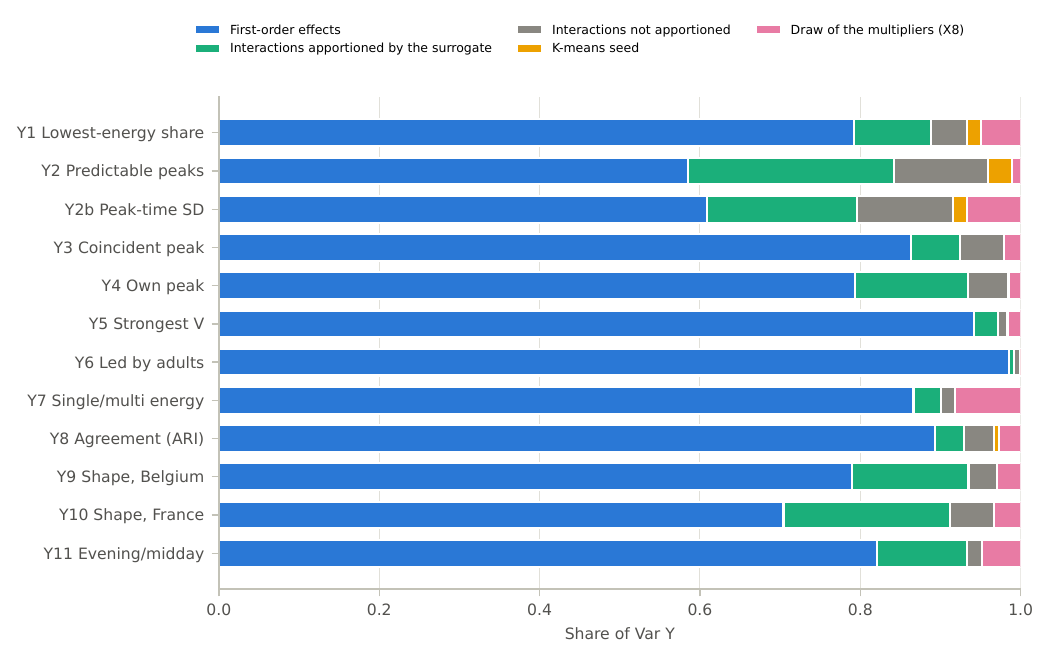}
\end{figure}

The variance of every output splits into three parts that the runs and the
reruns measure on the model itself, without the surrogate
(Table~\ref{SI-tab:budget}, Figure~\ref{SI-fig:budget}).
The seeds take their total index from the reruns, 0.1 to 8.4\%
(Section~\ref{SI-sec:seeds}).
The first-order effects of the 19 other factors take the sum of their
first-order indices computed from the runs, less the floor of the class-based
estimator, which the dummies put at about 0.001 per factor on these points
(0.010 to 0.011 in all): 58.5\% (Y2) to 98.5\% (Y6).
The interactions among the 19 factors take the rest by difference, 1.4\% (Y6)
to 37.4\% (Y2), with a standard error of about 0.02 from those of the two
other parts.
For the dispersion of peak times (Y2b),
\begin{equation*}
\underbrace{0.608}_{\text{first-order effects}}
+ \underbrace{0.308}_{\text{interactions}}
+ \underbrace{0.084}_{\text{seeds}} = 1 .
\end{equation*}
The residual dependence of the design adds at most 0.008 more to the sum of
the first-order indices (X6 and X5 take on small parts of the effects of the
number of clusters and of lighting), so the interactions may be larger by as
much.

The surrogate is needed only to apportion the interactions among the factors,
which the first-order indices cannot do.
It reproduces 48\% of the interactions of Y8 and 52\% of those of Y3, 61 to
74\% of those of Y1, Y2, Y2b, Y4, Y5 and Y7, and 79 to 86\% of those of Y9 to
Y11, and 47\% of the small interactions of Y6.
The share in brackets in Figure~\ref{SI-fig:brackets}, the share of the variance
that the surrogate reproduces, falls short of the factors' part for two
reasons.
The first is first-order variance that the surrogate compresses.
Its first-order indices lie within 0.015 of those of the runs for every factor
but below them for 61 of the 64 factor and output pairs that the screening
reads as non-zero, by 6\% at the median where they exceed 0.02, and summed
over the factors the shortfall reaches 0.065 (Y2b), 0.034 to 0.038 for Y1,
Y10 and Y11, and 0.003 or less for Y5, Y6 and Y8.
It follows the shrinkage of gradient boosting, whose predictions vary less
than the runs along the same direction: the shortfall grows with the slope of
the runs on the out-of-fold predictions, 1.00 to 1.01 for Y5, Y6 and Y8 and
1.06 for Y2b (rank correlation 0.78 over the twelve outputs).
The second is interactions that the surrogate does not fit: 0.120 of Y2b,
0.117 of Y2, 0.050 to 0.055 of Y3, Y4 and Y10, 0.044 of Y1, and 0.038 or less
of the others.
For Y2b the two parts are 0.065 and 0.120 of the 0.185 that lies outside the
brackets and does not belong to the seeds, in line with cross-validation,
whose out-of-fold predictions reproduce 0.79 of the variance against the
factors' 0.916, a fit that misses about 13 points, while the shrinkage accounts
for the other 5.5.
The interactions not fitted come mostly from the two outputs that respond to
the factors through thresholds (Y2 and Y2b): a group of household-days counts
as having predictable peaks or not, and the dispersion of peak times follows
the membership of the groups.

The first-order indices and the interactions bound every total index without a
surrogate.
For the model averaged over the seeds, $T_i$ adds to $S_i$ only the interaction
terms that hold factor $i$, and these cannot exceed all the interactions, so
\begin{equation*}
S_i \le T_i \le S_i + I ,
\end{equation*}
with $I$ the share of the interactions in Table~\ref{SI-tab:budget}.
The total indices of the surrogate lie within these bounds.
None exceeds $S_i + I$ (Table~\ref{SI-tab:totals} gives it beside them).
They fall below the first-order index of the runs in 89 of the 228 pairs of
factor and output, all but one of them factors that the screening reads as
inert, by at most 0.006, the floor of the estimator together with the leak of
the design (on Y2b, X6 holds 0.0053 of the effect of the number of clusters,
nearly all of its first-order index of 0.0054).
The one factor read as non-zero is laundry run-on on Y1, at 0.0117 (0.005 to
0.020) against a total index of 0.0102 (0.009 to 0.012).
Since the surrogate compresses its effects and fits the interactions in part,
its total indices are lower estimates within these bounds.
Where the interactions are small (Y5 to Y8, $I$ of 0.073 or less) the bounds
alone fix every total index within a few points.
Where they are large the bounds are wide, and the surrogate is what
apportions them.
The leading factor is certain without the surrogate, its first-order index
above the upper bound of every other factor, for eight of the twelve outputs
(Y1, Y3, Y5 to Y9, Y11).
On Y2, Y2b, Y4 and Y10 the order of the leading factors rests on the
surrogate.

The take-home message is that the model itself accounts for the whole
variance: first-order effects 58.5 to 98.5\%, interactions among the factors
1.4 to 37.4\%, seeds 0.1 to 8.4\%.
The surrogate apportions 47 to 86\% of the interactions among the factors.
Its total indices are lower estimates that the first-order indices and the
interactions bound from both sides, and only on four outputs does the order of
the leading factors rest on them.

\begin{table}[htbp]
\centering
\caption{Variance budget of every output from the model alone, as shares of Var $Y$. First-order effects: the sum of the first-order indices of the factors other than the seeds, computed from the runs, less the floor of the estimator measured on the dummies (0.010 to 0.011). Interactions among those factors: one less the first-order effects and the total index of the seeds, with a 95\% interval from the standard errors of both. Seeds: their total index from the reruns with the seeds redrawn (Jansen's estimator, 95\% bootstrap interval). Each row adds up to one without the surrogate. Last column: the share of the interactions that the surrogate reproduces and so apportions among the factors through its total indices (imprecise where the interactions are small, as for Y5 to Y8).}\label{SI-tab:budget}
\footnotesize
\resizebox{\textwidth}{!}{%
\begin{tabular}{lrrrrrr}
\toprule
 & \multicolumn{2}{c}{Factors other than the seeds} & \multicolumn{3}{c}{Seeds (reruns of the model)} & Surrogate \\
\cmidrule(lr){2-3}\cmidrule(lr){4-6}\cmidrule(lr){7-7}
Output & First-order & Interactions & K-means & Draw of the & Together & Share of the \\
 & effects & (by difference) & seed & multipliers & & interactions \\
\midrule
Y1 Lowest-energy share & 0.792 & 0.141 (0.095 to 0.187) & 0.018 & 0.049 & 0.067 (0.045 to 0.093) & 0.69 \\
Y2 Predictable-peak share & 0.585 & 0.374 (0.335 to 0.413) & 0.029 & 0.011 & 0.041 (0.025 to 0.058) & 0.69 \\
Y2b Peak-time SD (h) & 0.608 & 0.308 (0.261 to 0.354) & 0.017 & 0.067 & 0.084 (0.063 to 0.109) & 0.61 \\
Y3 Coincident peak (\%) & 0.864 & 0.116 (0.080 to 0.152) & 0.000 & 0.020 & 0.020 (0.014 to 0.029) & 0.52 \\
Y4 Own peak (\%) & 0.793 & 0.191 (0.153 to 0.229) & 0.000 & 0.015 & 0.015 (0.010 to 0.022) & 0.74 \\
Y5 Strongest $V$ & 0.942 & 0.041 (0.023 to 0.059) & 0.001 & 0.016 & 0.017 (0.011 to 0.023) & 0.72 \\
Y6 Solutions led by adults & 0.985 & 0.014 (0.002 to 0.027) & 0.000 & 0.000 & 0.001 (0.001 to 0.001) & 0.47 \\
Y7 Single/multi energy & 0.866 & 0.052 (0.022 to 0.082) & 0.000 & 0.081 & 0.081 (0.063 to 0.102) & 0.65 \\
Y8 Agreement (ARI) & 0.894 & 0.073 (0.042 to 0.103) & 0.007 & 0.027 & 0.034 (0.023 to 0.046) & 0.48 \\
Y9 Shape, Belgium & 0.789 & 0.181 (0.143 to 0.219) & 0.000 & 0.030 & 0.030 (0.021 to 0.040) & 0.81 \\
Y10 Shape, France & 0.704 & 0.263 (0.217 to 0.309) & 0.000 & 0.033 & 0.033 (0.018 to 0.055) & 0.79 \\
Y11 Evening/midday, France & 0.820 & 0.131 (0.091 to 0.171) & 0.000 & 0.049 & 0.049 (0.033 to 0.067) & 0.86 \\
\bottomrule
\end{tabular}}
\end{table}

\section{Checks on the microdata}\label{SI-sec:checks}

Three checks that the uncertainty and sensitivity analysis cannot make ran on
the processed
folder of the canonical run, in one command
(\code{tools/microdata_checks.py}), and their tables passed the publication
rules of \code{pipeline/disclosure.py} before they left the machine.
They found the 191{,}740 household-days and the 48 solutions of the canonical
run, and the comparison of all household-days reproduces the values that
Stage 06 published for it.

\subsection{The same households on both day types}\label{SI-sec:paired}

\begin{figure}[htbp]
\centering
\caption{Change from working to non-working days of the coincident peak per
household (left) and of the mean daily peak of the households (right), among
all household-days as in Stage 06 (grey) and among the same households, with
95\% intervals from resampling them (blue), for the countries with at least 50
paired households and for the twelve together. Day types of Stage 06.
Canonical run, figure of \code{tools/paired_day_types.py}.}\label{SI-fig:paired}
\includegraphics[width=0.85\textwidth]{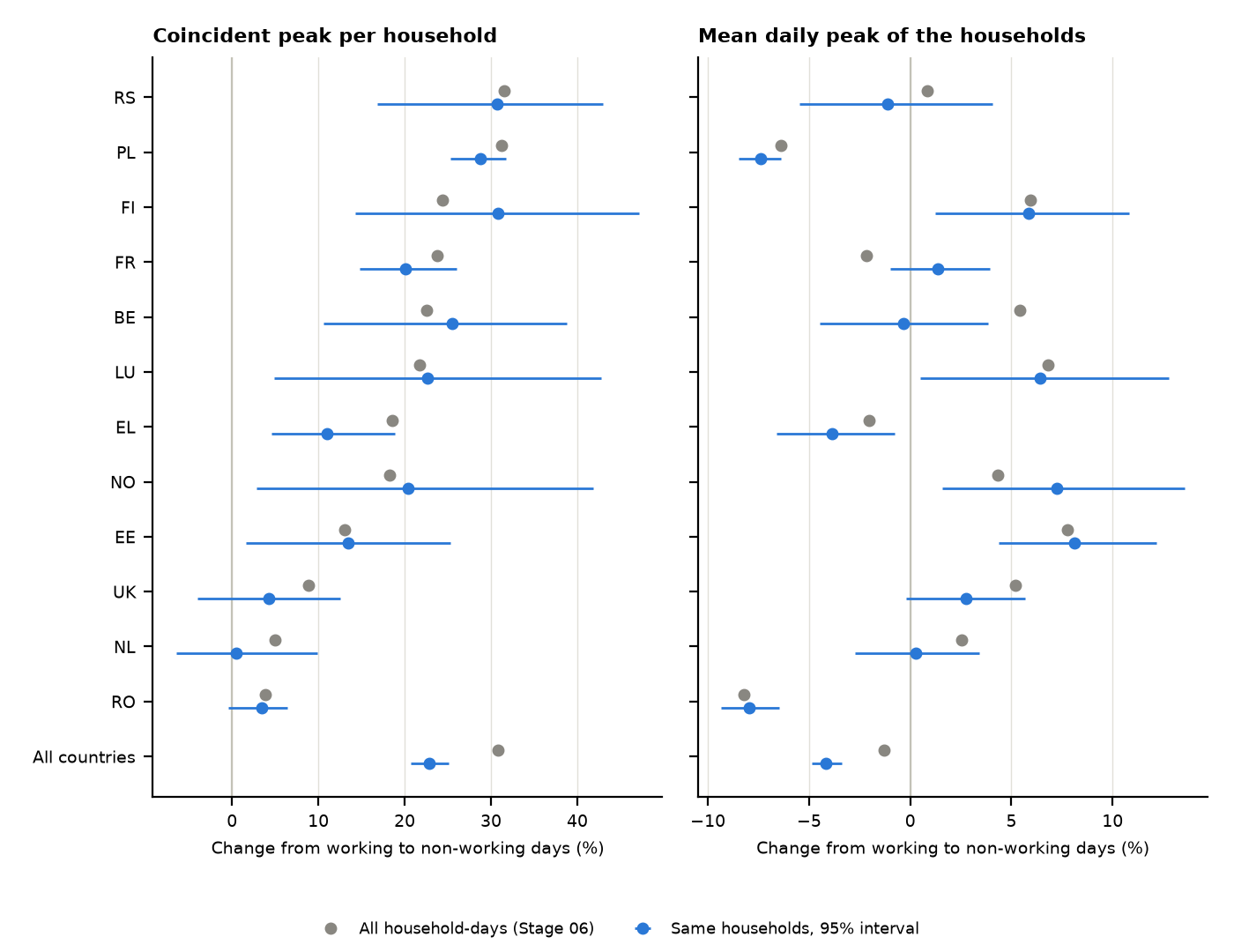}
\end{figure}

Section 4.2 of the paper reports the comparison of the working and
non-working days of the same households, and Table~\ref{SI-tab:paired} and
Figure~\ref{SI-fig:paired} give it by country.
Two results complement the paper.
Pooled over the twelve countries, the mean daily peak of the same households
changes by $-4.2$\%.
With the weekday rule for every country the pooled paired rise of the
coincident peak is 20.7\% (18.5 to 22.9\%), and the Netherlands turn negative
($-11.1$\%, $-18.2$ to $-4.0$\%), while the change among all household-days
again lies within the paired interval in every country.

\begin{table}[htbp]
\centering
\caption{Change from working to non-working days among all household-days, as in Stage 06 (whose published values the script reproduces), and among the households that kept diaries on both day types, with 95\% intervals from resampling the paired households: the coincident peak per household (the maximum of the mean profile) and the mean daily peak of the households, with the clock time of the coincident peak of the paired households on each day type. Day types of Stage 06; countries with at least 50 paired households, their number rounded to ten. Spain, Italy and Hungary have none: each person kept a single diary day.}\label{SI-tab:paired}
\footnotesize
\resizebox{\textwidth}{!}{%
\begin{tabular}{lrrrrr}
\toprule
 & Paired & \multicolumn{2}{c}{Coincident peak per household (\%)} & Mean daily peak (\%) & Coincident peak \\
\cmidrule(lr){3-4}\cmidrule(lr){5-5}\cmidrule(lr){6-6}
Country & households & All household-days & Same households & Same households & working, non-working \\
\midrule
Belgium & 2,050 & 22.5 & 25.5 (10.6 to 38.8) & $-$0.3 ($-$4.5 to 3.9) & 17:40, 11:40 \\
Estonia & 1,910 & 13.0 & 13.4 (1.6 to 25.3) & 8.1 (4.4 to 12.2) & 17:30, 12:20 \\
Greece & 2,920 & 18.5 & 11.0 (4.5 to 18.9) & $-$3.9 ($-$6.6 to $-$0.8) & 11:50, 12:40 \\
Finland & 1,390 & 24.4 & 30.8 (14.3 to 47.2) & 5.8 (1.2 to 10.8) & 16:40, 11:20 \\
France & 5,840 & 23.7 & 20.1 (14.8 to 26.0) & 1.4 ($-$1.0 to 3.9) & 11:40, 11:50 \\
Luxembourg & 900 & 21.8 & 22.6 (4.9 to 42.7) & 6.4 (0.5 to 12.8) & 18:20, 11:30 \\
Netherlands & 1,840 & 5.0 & 0.5 ($-$6.5 to 9.9) & 0.3 ($-$2.7 to 3.4) & 17:20, 17:40 \\
Norway & 960 & 18.3 & 20.4 (2.8 to 41.8) & 7.3 (1.6 to 13.5) & 17:10, 15:00 \\
Poland & 22,470 & 31.3 & 28.8 (25.3 to 31.7) & $-$7.4 ($-$8.5 to $-$6.4) & 12:30, 12:40 \\
Romania & 12,830 & 3.9 & 3.4 ($-$0.4 to 6.4) & $-$7.9 ($-$9.3 to $-$6.5) & 11:40, 11:50 \\
Serbia & 1,420 & 31.6 & 30.7 (16.9 to 43.0) & $-$1.1 ($-$5.5 to 4.1) & 12:00, 12:10 \\
United Kingdom & 3,350 & 8.8 & 4.3 ($-$4.0 to 12.5) & 2.8 ($-$0.2 to 5.7) & 17:00, 17:10 \\
\addlinespace
All twelve & 57,850 & 30.8 & 22.8 (20.7 to 25.1) & $-$4.2 ($-$4.9 to $-$3.4) & 11:40, 11:50 \\
\bottomrule
\end{tabular}}
\end{table}

\subsection{The drivers with households resampled}\label{SI-sec:drivers_checks}

Section 4.4 and Table 8 of the paper report the checks on the drivers of the
global solution and their summary over the 48 solutions, and
Table~\ref{SI-tab:drivers_checks} gives them for every solution.
Three details complement the paper.
The answer on home ownership, whose $V$ rises when missing answers form a
category of their own, is missing for 37.6\% of the household-days.
The number of adults loses most of its association with the clusters within
each number of diarists in every solution with households of several
diarists, not only in the global one: over these 39 solutions the association within the
numbers of diarists has a median of 0.037 and is at most 0.090, against a
median of 0.204 overall.
The number of adults leads 33 of these 39 solutions, and none of the nine
solutions of the three single-diarist countries, which sex or employment
status leads.

\begin{table}[htbp]
\centering
\caption{Association of the household characteristics with the global partition (191,740 household-days): Cram\'er's $V$ as Stage 07 computes it, with the bias correction of \citet{bergsma2013}, its 95\% interval from resampling households (their days together), its mean over 50 draws of one household-day per household, and with missing answers as a category of their own; characteristics in the order of the corrected $V$. The number of diarists of the household-day is entered as a characteristic of its own, and the persons aged 18 or over are tested again within each number of diarists (size-weighted mean of the three as pooled). $^{\dagger}$: item non-response above 20\%, flagged.}\label{SI-tab:drivers_checks}
\footnotesize
\resizebox{\textwidth}{!}{%
\begin{tabular}{lrrrrrr}
\toprule
 & \multicolumn{2}{c}{Cram\'er's $V$} & 95\% interval, & One day per & Missing as & Item non- \\
\cmidrule(lr){2-3}
Characteristic & Stage 07 & Corrected & households & household & a category & response (\%) \\
\midrule
Persons aged 18+ (HHC5) & 0.177 & 0.177 & 0.172 to 0.181 & 0.195 & -- & 0.0 \\
Employed or student (DDV6) & 0.167 & 0.167 & 0.161 to 0.172 & 0.166 & 0.124 & 6.5 \\
Home ownership (HHQ5)$^{\dagger}$ & 0.099 & 0.099 & 0.092 to 0.107 & 0.078 & 0.111 & 37.6 \\
Self-employed or employee (IND6\_1) & 0.094 & 0.094 & 0.086 to 0.101 & 0.084 & 0.067 & 0.5 \\
Household size (HHC1) & 0.089 & 0.089 & 0.087 to 0.092 & 0.100 & -- & 0.0 \\
Main activity (INC4\_1) & 0.085 & 0.085 & 0.084 to 0.087 & 0.076 & 0.085 & 2.3 \\
Education (IND22\_1) & 0.078 & 0.078 & 0.077 to 0.080 & 0.078 & 0.104 & 8.3 \\
Age (INC2) & 0.070 & 0.070 & 0.068 to 0.072 & 0.070 & -- & 0.0 \\
Sex (INC1) & 0.049 & 0.048 & 0.043 to 0.054 & 0.046 & -- & 0.0 \\
Day of the week (DDV1) & 0.048 & 0.047 & 0.046 to 0.049 & 0.046 & 0.044 & 0.0 \\
Household income (HHQ9\_1)$^{\dagger}$ & 0.045 & 0.044 & 0.042 to 0.048 & 0.045 & 0.035 & 34.1 \\
Contract type (IND44) & 0.039 & 0.038 & 0.032 to 0.046 & 0.038 & 0.116 & 10.5 \\
Persons aged 7--17 (HHC4) & 0.036 & 0.035 & 0.032 to 0.040 & 0.042 & -- & 0.0 \\
Persons aged under 7 (HHC3) & 0.022 & 0.021 & 0.019 to 0.028 & 0.022 & -- & 0.0 \\
Quarter (DDV3) & 0.015 & 0.013 & 0.012 to 0.018 & 0.012 & 0.011 & 0.0 \\
Country & 0.139 & 0.139 & 0.137 to 0.141 & 0.130 & -- & 0.0 \\
Number of diarists & 0.261 & 0.261 & 0.258 to 0.264 & 0.258 & -- & 0.0 \\
\addlinespace
\multicolumn{7}{l}{Persons aged 18+ within each number of diarists} \\
\quad one diarist (107,330 household-days) & 0.022 & 0.021 & 0.014 to 0.028 & 0.011 & -- & -- \\
\quad two diarists (60,150 household-days) & 0.036 & 0.034 & 0.026 to 0.043 & 0.033 & -- & -- \\
\quad three or more (24,260 household-days) & 0.026 & 0.020 & 0.005 to 0.039 & 0.009 & -- & -- \\
\quad pooled & -- & 0.025 & -- & -- & -- & -- \\
\bottomrule
\end{tabular}}
\end{table}

\subsection{Stability of the stratified solutions and other methods}\label{SI-sec:clustering_checks}

Section 4.1 of the paper reports the stability of the global and the
stratified solutions and the comparison with other methods, and
Table~\ref{SI-tab:clustering_checks} gives the stability of every solution.
The Gaussian mixture, which hardly reproduces the global partition, also has a
negative silhouette width.

\begin{table}[htbp]
\centering
\caption{Stability of the partitions and other methods. Half-samples: mean adjusted Rand index between K-means refitted on a random half and the solution restricted to it, over ten halves; stable and dissolved clusters: mean Jaccard similarity with their best match of 0.75 or more and below 0.5 \citep{Hennig2007}. Other methods: one choice of the canonical run changed at a time (the PCA step or the algorithm, which the sensitivity analysis keeps fixed), on the same standardised profiles and PCA scores, against the K-means partition. Stratified solutions: median and range over the solutions.}\label{SI-tab:clustering_checks}
\footnotesize
\resizebox{\textwidth}{!}{%
\begin{tabular}{lrrrrr}
\toprule
Solution and method & Solutions & Adjusted Rand index & Silhouette & Stable & Dissolved \\
 & & & width & clusters & clusters \\
\midrule
\multicolumn{6}{l}{Global solution, $K = 8$} \\
\quad K-means, ten half-samples & 1 & 0.82 (lowest 0.67) & 0.16 & 3 of 8 & 1 of 8 \\
\quad K-means without PCA, against K-means & 1 & 0.90 & 0.14 & -- & -- \\
\quad Ward on 8,000 household-days, against K-means & 1 & 0.40 & 0.09 & -- & -- \\
\quad Gaussian mixture, against K-means & 1 & 0.04 & $-$0.18 & -- & -- \\
\addlinespace
\multicolumn{6}{l}{Stratified solutions, K-means on ten half-samples} \\
\quad By day type & 2 & 0.85 (0.74 to 0.95) & 0.23 (0.21 to 0.26) & 4 of 9 & 4 of 9 \\
\quad By country & 15 & 0.84 (0.70 to 0.92) & 0.18 (0.11 to 0.41) & 36 of 76 & 11 of 76 \\
\quad By country and day type & 30 & 0.80 (0.60 to 0.92) & 0.20 (0.06 to 0.44) & 60 of 148 & 31 of 148 \\
\bottomrule
\end{tabular}}
\end{table}

\subsection{The number of clusters of every solution}\label{SI-sec:k_si}

Table~\ref{SI-tab:k_si} gives the number of clusters of every solution and
whether the knee of the elbow curve was detected or the fallback value used
(Section 3.3 of the paper).

\begin{table}[htbp]
\centering
\caption{Number of clusters $K$ of the 48 solutions of the canonical run, with
the household-days of each country. $^{\dagger}$: no knee detected, fallback
value.}\label{SI-tab:k_si}
\footnotesize
\begin{tabular}{lrccc}
\toprule
Country & Household-days & All days & Working days & Non-working days \\
\midrule
BE & 5{,}414 & 5 & 4$^{\dagger}$ & 5 \\
EE & 4{,}756 & 7 & 8 & 4 \\
EL & 6{,}692 & 6 & 6 & 4$^{\dagger}$ \\
ES & 9{,}414 & 4$^{\dagger}$ & 4$^{\dagger}$ & 4$^{\dagger}$ \\
FI & 3{,}710 & 4 & 4 & 5 \\
FR & 18{,}359 & 5 & 5 & 5 \\
HU & 8{,}342 & 4 & 4 & 6 \\
IT & 17{,}377 & 4$^{\dagger}$ & 4$^{\dagger}$ & 4$^{\dagger}$ \\
LU & 1{,}836 & 6 & 6 & 4$^{\dagger}$ \\
NL & 13{,}786 & 4$^{\dagger}$ & 4$^{\dagger}$ & 4$^{\dagger}$ \\
NO & 7{,}491 & 7 & 5 & 6 \\
PL & 53{,}383 & 6 & 6 & 6 \\
RO & 29{,}243 & 5 & 7 & 5 \\
RS & 3{,}708 & 4$^{\dagger}$ & 4$^{\dagger}$ & 4$^{\dagger}$ \\
UK & 8{,}229 & 5 & 6 & 5 \\
\addlinespace
All countries & 191{,}740 & 8 (global) & 4$^{\dagger}$ & 5 \\
\bottomrule
\end{tabular}
\end{table}

\section{Additional figures}\label{SI-sec:appendix}

\begin{figure}[htbp]
\centering
\caption{Within-cluster sum of squares (WCSS) as a function of $K$ for the
global dataset. The vertical dashed line marks the knee detected
automatically at $K = 8$.}\label{SI-fig:elbow}
\includegraphics[width=0.75\textwidth]{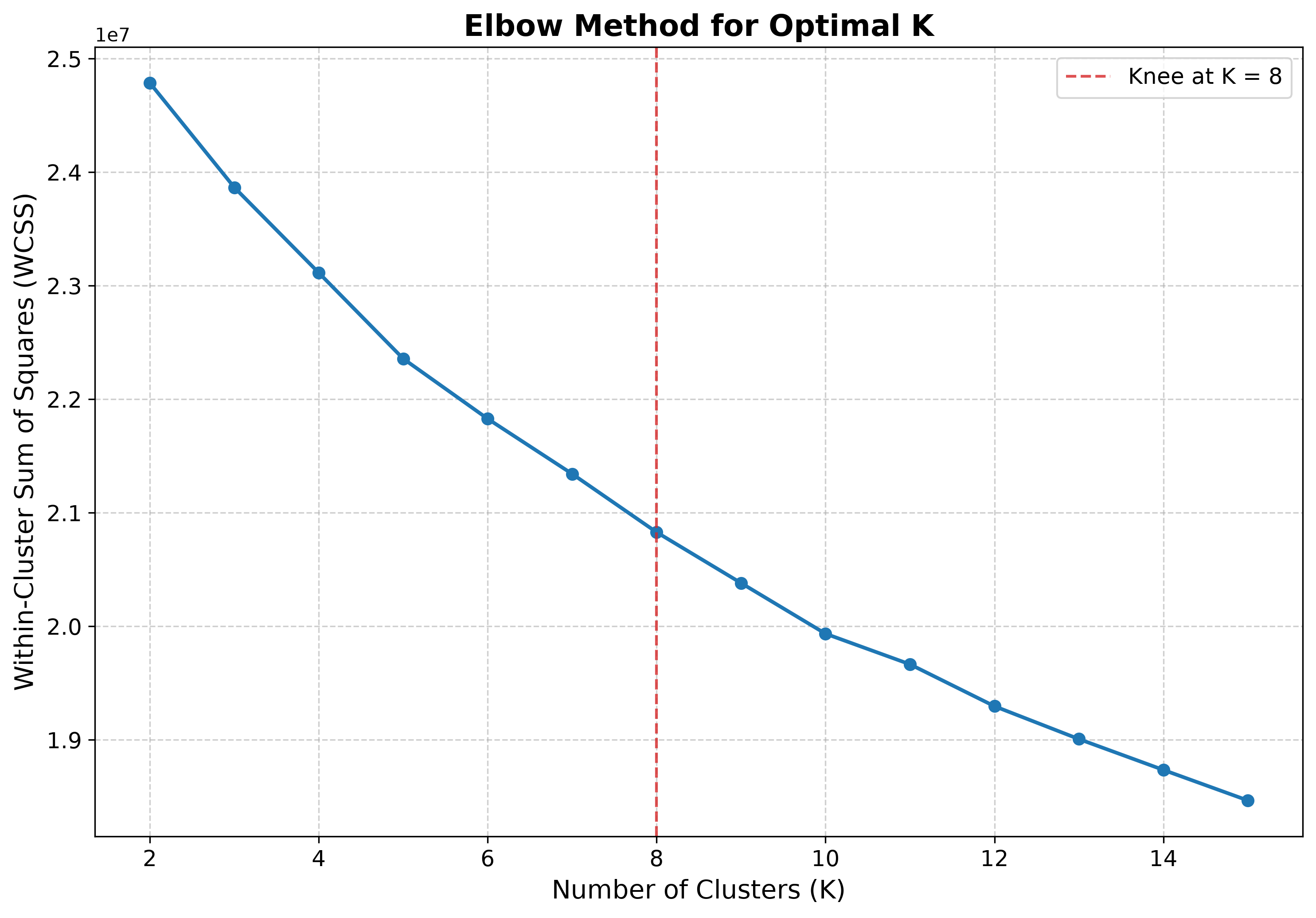}
\end{figure}

\begin{figure}[htbp]
\centering
\caption{Comparison of countries and day types: number of household-days
in each combination of country and day type, mean daily energy, mean daily
peak power and number of clusters, for working and non-working days in each
country.}\label{SI-fig:country_daytype}
\includegraphics[width=0.9\textwidth]{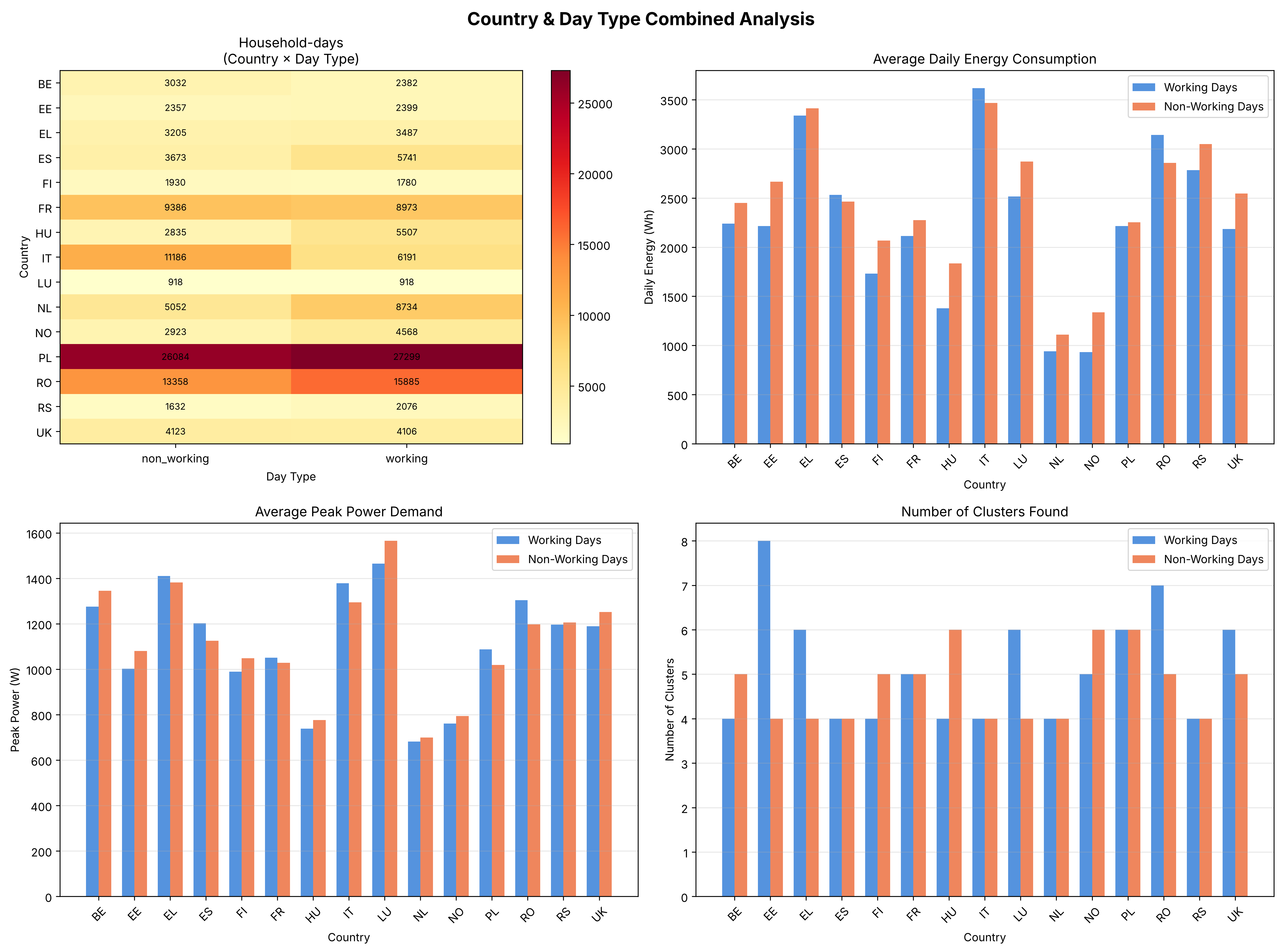}
\end{figure}

\begin{figure}[htbp]
\centering
\caption{Mean profiles of the clusters found in each country, coloured by
their size rank within the country, so that the same colour marks the same
rank in every panel rather than the same kind of profile. Each panel has its
own vertical scale, and its title gives the number of clusters $K$ and of
household-days $n$. Following Eurostat's publication rules (Section 3.4 of
the paper), the 11 clusters with fewer than 50 household-days, one each in
Belgium, Finland, France, Hungary, Luxembourg, Poland and Romania and two each
in Estonia and Norway, are not drawn, their household-days being included in
the largest cluster of their country.}\label{SI-fig:country_cluster_profiles}
\includegraphics[width=0.95\textwidth]{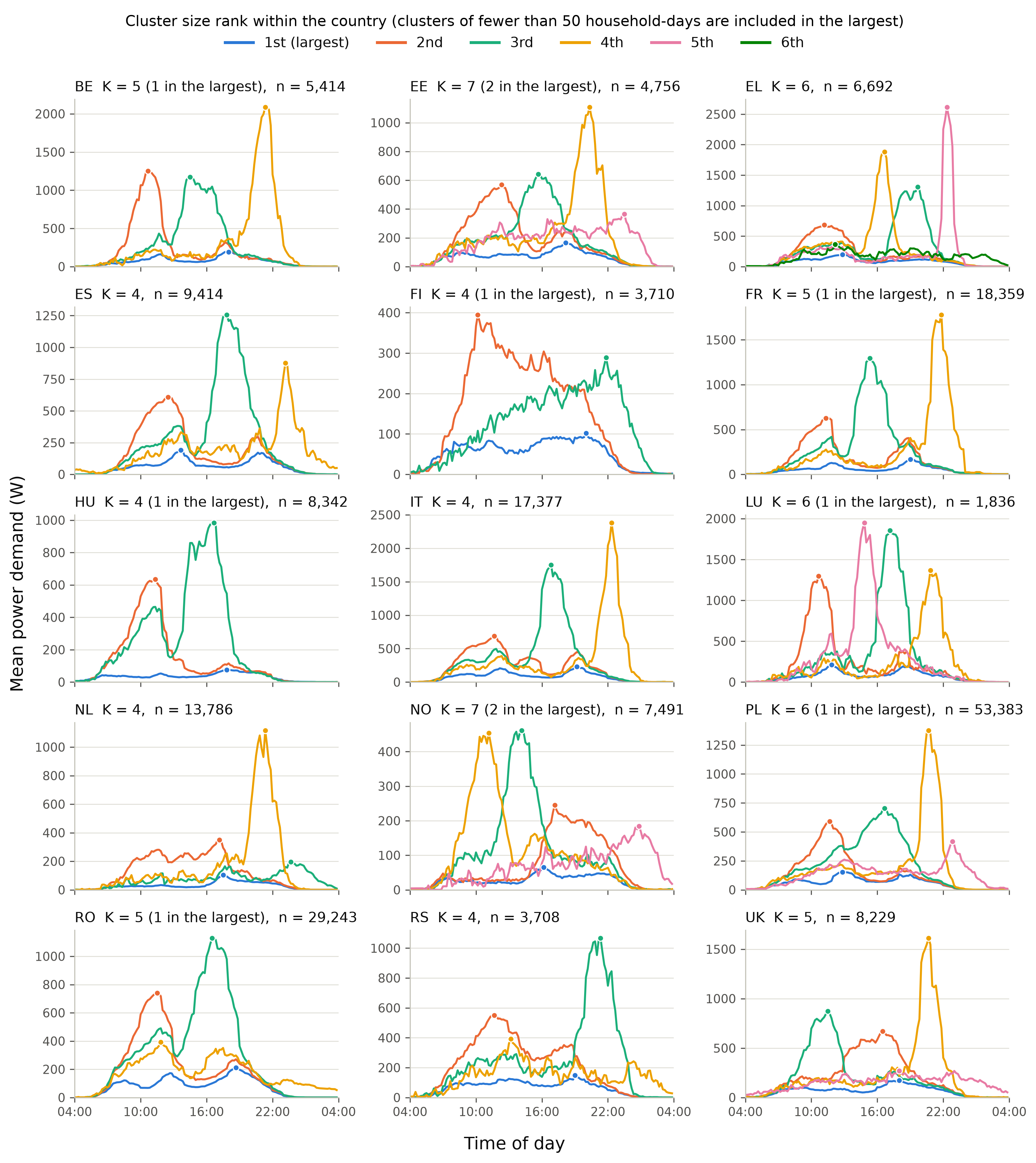}
\end{figure}

The full results of the statistical validation of Section 3.5 of the paper,
for the 15 country solutions and the 30 combinations of country and day type,
are in two files of the \path{outputs} folder of the repository,
\path{pipeline/consolidated_chi2_stats.csv} and
\path{pipeline/consolidated_anova_stats.csv}, which follow the publication
rules of Section 3.4 of the paper.
Figure~\ref{SI-fig:elbow} gives the elbow curve of the global solution
(Section 4.1 of the paper), Figure~\ref{SI-fig:country_daytype} compares daily
energy and peak power between working and non-working days in each country
(Section 4.2 of the paper), and Figure~\ref{SI-fig:country_cluster_profiles}
shows the mean profiles of the clusters found in each country (Sections 4.3
and 5.1 of the paper).

\FloatBarrier

\end{document}